\documentclass[aps,prl,reprint,superscriptaddress,nofootinbib,longbibliography,floatfix]{revtex4-2}
\usepackage{amsmath,amssymb,mathtools,bm}
\usepackage{graphicx,booktabs}
\usepackage[dvipsnames]{xcolor}
\usepackage[colorlinks=true,linkcolor=MidnightBlue,citecolor=MidnightBlue,urlcolor=MidnightBlue]{hyperref}
\newcommand{\ket}[1]{\lvert #1\rangle}
\newcommand{\bra}[1]{\langle #1\rvert}
\newcommand{\braket}[2]{\langle #1\vert #2\rangle}
\newcommand{\proj}[1]{\lvert #1\rangle\!\langle #1\rvert}
\newcommand{\Twc}{T^{\mathrm{wc}}}
\newcommand{\Tav}{T^{\mathrm{av}}}
\newcommand{\Fstab}{F_{\mathrm{stab}}}
\newcommand{\Stab}{\mathrm{Stab}}
\newcommand{\Pn}{\mathcal{P}_n}
\DeclareMathOperator{\Tr}{Tr}

\usepackage{orcidlink}

\definecolor{THc}{rgb}{0.7,0.3,0.4}

\definecolor{edo}{rgb}{0.5,0,0.5}

\definecolor{ANNA}{rgb}{0.3,0.3,0.8}
 
\usepackage[normalem]{ulem}   %

\newcommand{\tii}{Quantum Research Center, Technology Innovation Institute (TII), Abu Dhabi}

\newcommand{\SM}{SM}

\begin{document}
\title{Stabilizer Rényi entropies for approximate state preparation cost}

\author{Edoardo Alessandroni~\orcidlink{0009-0001-5843-4763}}
\affiliation{\tii}
\affiliation{SISSA — Scuola Internazionale Superiore di Studi Avanzati, Trieste, Italy}

\author{Annarita Scocco~\orcidlink{0000-0002-6920-5843}}
\affiliation{ICTP — International Center for Theoretical Physics, Strada Costiera 11, 34151 Trieste, Italy}

\author{Tobias Haug~\orcidlink{0000-0003-2707-9962}}
\affiliation{\tii}

\begin{abstract}
Stabilizer R\'enyi entropies (SREs) quantify the magic of quantum states.  
Here, we use SREs to bound the worst-case and average numbers of $T$-gates required to approximately prepare pure states.
Surprisingly, the bounds depend non-monotonically on the R\'enyi order $\alpha$ of the SRE, where we can gain a exponential improvement by letting $\alpha$ grow with the qubit number $n$. 
In particular, for half-filled Dicke states and $\eta$-pairing eigenstates of the Hubbard model at fixed state preparation fidelity, the bound for fixed $\alpha$ is logarithmic, whereas for $\alpha\sim n/\log n$ it is extensive. 
We obtain even larger gaps for a translation-invariant ground state of the Majumdar--Ghosh chain, for which fixed orders yield only a constant bound while $\alpha\sim n/2$ gives an extensive one.
In contrast, for the critical Ising ground state and for Dicke states away from half-filling, fixed orders already give an extensive bound, but only growing orders reach the optimal prefactor.
Our results connect many-body magic to approximate state preparation and show that the R\'enyi order must sometimes grow with the system size to obtain strong bounds.
\end{abstract}
\maketitle

 \let\oldaddcontentsline\addcontentsline%
\renewcommand{\addcontentsline}[3]{}%

\emph{Introduction.}---
Magic is a resource that characterizes the cost of preparing quantum states on fault-tolerant quantum computers~\cite{bravyi2005universal,veitch2014resource}.
Stabilizer R\'enyi entropies (SREs) are widely used to quantify magic of many-body states~\cite{leone2022stabilizer,oliviero2022magicTFI,haug2023quantifying,passarelli2024nonstabilizerness,turkeshi2025pauli,odavic2023complexity}.
SREs are defined as $\alpha$th-order R\'enyi entropy of the distribution of Pauli expectation values 
and are amenable to analytical and numerical methods, with efficient techniques available for matrix product states~\cite{haug2023quantifying,tarabunga2024nonstabilizerness,haug2023stabilizer,lami2023nonstabilizerness}, free-fermionic states~\cite{collura2026nonstabilizerness}, and quantum computers~\cite{haug2024efficient}, as well as practical methods for arbitrary states with relatively large system sizes~\cite{efficient2025tarabunga,sierant2026computing,huang2026fast,xiao2026exponentially}.

On fault-tolerant quantum computers, states are prepared as a sequence of easily implementable Clifford operations and costly magic gates, such as $T$-gates. 
An important application of SREs has been to lower bound the number of $T$-gates needed to prepare a state exactly~\cite{leone2022stabilizer,gu2024pseudomagic,leone2024stabilizer}.
However, for practical applications, exact state preparation is unrealistic, as reaching unit fidelity requires infinitely many $T$-gates for most states. In practice, it is sufficient to just prepare states within some finite fidelity~\cite{brett2013exact}.
In this case, the actual $T$-gate cost strongly depends on how accurately the state is to be prepared~\cite{ross2016optimal,gosset2024state}.
Computing such $T$-cost bounds has been an analytically and numerically challenging problem~\cite{liu2019oneshot,beverland2020lower,luo2026sparse}, where bounds are often known only for specific classes of states~\cite{gosset2024state,grewal2024improved,luo2026sparse,gosset2025toffoli}. Recently, Ref.~\cite{liu2026extensive} proposed a robust nullity to quantify $T$-cost, which can be related to a stabilizer-projected version of the infinite-order filtered SRE~\cite{turkeshi2025pauli}. As the usual SREs have widespread application and are relatively easy to compute, they would be ideal to quantify the cost of approximate state preparation.

Here, we use SREs to derive lower bounds on the $T$-gate cost for approximately preparing a pure state.
Our bounds apply to arbitrary adaptive protocols involving Clifford operations and $T$-gates, where we give bounds on both the largest $T$-gate count over all branches of the adaptive protocol as well as the average count per branch. 
As we show, our bounds depend non-monotonically on the R\'enyi order $\alpha$ of the SRE, and the order that gives the tightest bound can grow with the number of qubits $n$.
For example, we find many-body states where growing $\alpha$ strengthens the bounds exponentially, or more.

In particular, for half-filled Dicke and $\eta$-pairing states, fixed orders yield a $\Theta(\log n)$ bound, whereas $\alpha\sim n/\log n$ gives a linear one. For a translation-invariant Majumdar--Ghosh ground state, fixed orders give $O(1)$ bound, while $\alpha\sim n/2$ implies linear $T$-gate cost for fidelities above $1/2$.
In contrast, for the critical Ising chain, a fixed order is already sufficient for an asymptotically linear bound, while optimal prefactors require orders that grow with $n$. 
At the other extreme, for a multi-controlled phase state, 
whose magic is erased by an infidelity of order $2^{-n}$, 
fixed orders give exponentially small bounds, whereas $\alpha\sim n2^n$ captures its linear cost at exponentially high fidelity.
We fully characterize these states (Table~\ref{tab:overview}), where in some cases our bounds are asymptotically close to the best known state preparation protocols (Table~\ref{tab:fidelity}). 
Our work demonstrates the power of SRE to characterize the cost of approximate state preparation and highlights the importance of studying SREs beyond constant R\'enyi order.

\begin{figure*}
\centering
\includegraphics[width=\textwidth]{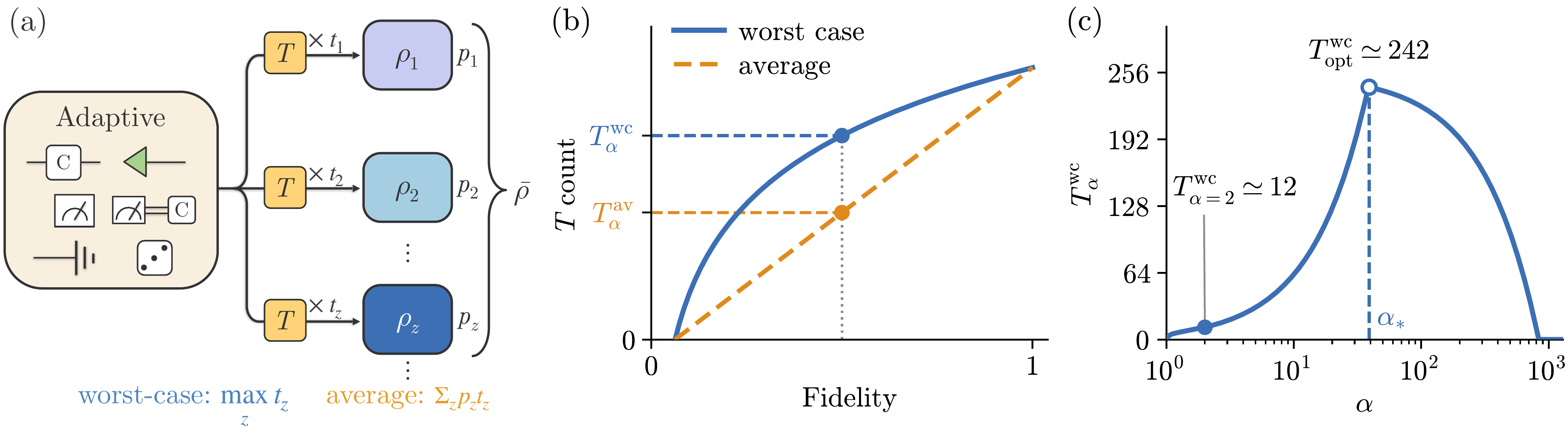}
\caption{Adaptive protocols and two lower bounds.
(a)~A state-preparation protocol combines free operations with $T$-gates. The free operations are, left to right and top to bottom: Clifford gates, stabilizer ancillas, Pauli measurements, feed-forward of measurement outcomes, discarding qubits and classical randomness. Each run $z$ (one branch) occurs with probability $p_z$, uses $t_z$ $T$-gates and outputs $\rho_z$. The protocol's output is $\bar\rho = \sum_z p_z \rho_z$. The worst-case and average $T$ counts over the runs are $\max_z t_z$ and $\sum_z p_z t_z$.
(b)~Lower bound on worst-case $T$ count $\Twc_\alpha$ (blue curve) versus the fidelity $F$ of the output $\bar\rho$; it also bounds each run that reaches $F$.
The lower bound on average-case $T$ count $\Tav_\alpha$ (orange) is given by 
the chord of the blue curve between its zero and $F=1$: a protocol that mixes runs averages their fidelities and $T$ counts, so its average count  must be above this chord.
Both bounds are calculated via the stabilizer R\'enyi entropy (SRE) of order $\alpha$.
(c)~Worst-case lower bound $\Twc_\alpha$ versus $\alpha$ for the half-filled Dicke state with $n=256$ and $F=0.9$. Order two gives $\Twc_{\alpha=2}\simeq12$ (filled circle), whereas the optimal order $\alpha_*^{\mathrm{wc}}\simeq39$ gives the stronger bound $\Twc_{\mathrm{opt}}\simeq242$ (empty circle).
}
\label{fig:protocol}
\end{figure*}

\emph{Preparation bounds.}---\label{sec:bounds}
Our goal is to quantify the number of $T$-gates needed to approximately prepare a given quantum state $\ket{\psi}$. We consider adaptive protocols in which Clifford operations, i.e.~Clifford gates, stabilizer ancillas, Pauli measurements, classical randomness, postselection, feed-forward, and discarding qubits are assumed to be free, while $T$-gates $T=\text{diag}(1,e^{i\pi/4})$ are costly. As shown in Fig.~\ref{fig:protocol}a, a run $z$ of a protocol occurs with probability $p_z$, uses $t_z$ $T$-gates and outputs a (mixed) state $\rho_z$.
The resulting mixed state $\bar\rho = \sum_zp_z\rho_z$ averaged over all runs has a fidelity  $\mathcal F(\psi,\bar\rho)=\bra\psi\bar\rho\ket\psi$ with the pure target state $\ket\psi$. We demand that the protocol must produce a state that has at least fidelity $F$ 
\begin{equation}
\mathcal F(\psi,\bar\rho)\ge F.\label{eq:accuracy}
\end{equation}
We now ask what is the minimal number of $T$-gates needed for any state preparation protocol for $\ket{\psi}$. 
As the protocol is adaptive, each branch $z$ of a given protocol can have a different $T$-gate count. 
Thus, we consider two different types of minimal $T$-gate costs (see Fig.~\ref{fig:protocol}a and \SM{}~\ref{app:protocol}): the minimal worst-case $T$-gate cost $\Twc(\psi,F)$ and the minimal average-case cost $\Tav(\psi,F)$ over all branches, where the averaged output state must have at least fidelity $F$.
We allow postselection, as long as failed runs are counted either in both the fidelity and the $T$ count, or in neither (\SM{}~\ref{app:protocol}).

In general, finding the exact $\Twc(\psi,F)$ and $\Tav(\psi,F)$ is challenging, and as such we use SRE to approximate them. 
For an $n$-qubit pure state, the SRE of R\'enyi order $\alpha$ is given by~\cite{leone2022stabilizer}
\begin{equation}
M_\alpha(\psi)=\frac{1}{1-\alpha}\log\!\left(2^{-n}\sum_{P\in\Pn}|\bra\psi P\ket\psi|^{2\alpha}\right).
\label{eq:moments}
\end{equation}
Here $\Pn=\{I,X,Y,Z\}^{\otimes n}$ is the set of unsigned Pauli operators and all logarithms are base two unless written as $\ln$. We call the collection of $r_P=\bra\psi P\ket\psi$ the Pauli spectrum of $\psi$. The SRE vanishes for stabilizer states and is unchanged by Clifford unitaries or appending stabilizer ancillas. In the limit of large $\alpha$, $(\alpha-1)M_\alpha$ converges to the stabilizer nullity $\nu$, which is the number of qubits minus the number of independent Pauli stabilizers~\cite{beverland2020lower}.

We find that SREs yield the following worst-case lower bounds $\Twc_\alpha$ on number of $T$-gates $\Twc$, which holds for every R\'enyi order $\alpha>1$:
\begin{equation}
\Twc(\psi,F)\ge\Twc_\alpha(\psi,F):=(\alpha-1)M_\alpha(\psi)+2\alpha\log F.
\label{eq:wc}
\end{equation}
At $F=1$, it recovers the bound via nullity~\cite{beverland2020lower}, since $\Twc(\psi,1)\ge \sup_\alpha(\alpha-1)M_\alpha(\psi) = \nu(\psi)$. 
At $F<1$, the term $2\alpha\log F$ is negative and grows in magnitude with $\alpha$, thereby counteracting the growth of $(\alpha-1)M_\alpha(\psi)$.
We also optimize over $\alpha$ to get the optimal order $\alpha_*^{\mathrm{wc}}$ at which the maximal bound $\Twc_{\mathrm{opt}}(\psi,F)=\Twc_{\alpha_*^{\mathrm{wc}}}(\psi,F)$ is attained (Fig.~\ref{fig:protocol}c).

\begin{table*}[t]
\footnotesize
\setlength{\tabcolsep}{2.8pt}
\begin{ruledtabular}
\begin{tabular}{lccccc}
State & Bound at & $\alpha_*^{\mathrm{wc}}$& $\alpha_*^{\mathrm{av}}$& Worst-case & Average\\
 & fixed $\alpha$ &  &  & $T$ count & $T$ count \\
\hline
$\ket T^{\otimes n}$ & $\Theta(n)^\dagger$ & $\sim \log n$ & $\sim \sqrt {n/2}$ & $n-\Theta(\log n)$ & $Fn-O(1/n)$ \\
Dicke, half filling ($\eta$-pairing) & $\Theta(\log n)$ &  \multicolumn{2}{c}{$\sim n/\log n$} & $n-\Theta(n/\log n)$ & $Fn-O(\sqrt n\log n)$\\
Dicke, non-half filling ($\eta$-pairing) & $\Theta(n)^\dagger$ & $\Theta(\log n)$ & $\Theta(\sqrt n)$ & $n-\Theta(\log n)$ & $F(n-1)-O(1/n)$\\
Majumdar--Ghosh ground state & $O(1)$ & \multicolumn{2}{c}{$ \sim n/2 $} & $(1+\log F)n-O(1)$ & $(2F-1)n-O(1)$ \\
Critical Ising ground state & $\Theta(n)^\dagger$ & $\Theta(\log n)$ & $\Theta(\sqrt n)$ &  $n-\Theta(\log n)$ & $F(n-1)-O(1/n)$\\
Multi-controlled phase state & $\Theta(2^{-n})$ & \multicolumn{2}{c}{$ \sim \frac{\ln 2}{8}n2^n$} & $\frac34n-O(1)$ & $\frac34n-O(1)$ \\
\end{tabular}
\end{ruledtabular}
\caption{
Asymptotic lower bounds on the $T$ count at fixed fidelity $0<F<1$. Exceptions are the Majumdar--Ghosh state with $1/2<F<1$, and the phase state with $F=1-2^{-n}$.
The second column gives the scaling in qubit number $n$ of both bounds at a fixed order; the symbol $\dagger$ marks extensive but sub-optimal fixed-order bounds $\sim cn$, where prefactor $c<1$ in the worst case and $c<F$ on average.
The third and fourth columns give the optimal R\'enyi orders $\alpha_*^{\mathrm{wc}}$ and $\alpha_*^{\mathrm{av}}$ of the worst-case and average bounds. %
The fifth and sixth columns give the resulting lower bounds on the worst-case and average $T$ counts. 
$n$ is the number of qubits, except for $\eta$-pairing state where we have $2n$ qubits (\SM{}~\ref{app:eta}).
While here we assume constant $F$, in \SM{} we provide Table~\ref{tab:fidelity} with bounds for an arbitrary, potentially $n$-dependent choice of $F$. The optimized bounds as functions of $F$ are shown in Fig.~\ref{fig:fidelity}.
}
\label{tab:overview}
\end{table*}

The key step to derive Eq.~\eqref{eq:wc} is an overlap bound. 
A pure state $\ket{\phi}$ prepared in a protocol branch with \(t\) \(T\)-gates has nullity at most \(t\)~\cite{beverland2020lower}. This means that at least \(n-t\) independent Pauli operators stabilize \(\ket{\phi}\). Their common \(+1\) eigenspace contains \(\ket{\phi}\) and defines a stabilizer code with at most \(t\) logical qubits. 
The overlap of the target state \(\ket{\psi}\) with this space is at least the overlap with \(\ket{\phi}\). 
Writing \(\Pi\) for the projector onto the code space, we therefore have \(|\braket{\psi}{\phi}|^2\leq\bra{\psi}\Pi\ket{\psi}\).
The projector $\Pi$ is a sum of Pauli operators, and applying the power-mean inequality to this sum gives (\SM{}~\ref{app:bounds})
\begin{equation}
|\braket\psi\phi|^2\le2^{[t-(\alpha-1)M_\alpha(\psi)]/(2\alpha)}.
\label{eq:overlap}
\end{equation}
At $t=0$ it reduces to the known SRE bound on the stabilizer fidelity~\cite{haug2023stabilizer}.
Each protocol run that outputs a mixed state can be refined into pure-state outcomes with the same \(T\) count, preserving the fidelity of the average output (\SM{}~\ref{app:unravel}). Applying Eq.~\eqref{eq:overlap} to the refined outcomes then yields the worst-case bound in Eq.~\eqref{eq:wc}.

For the average cost, a linear upper bound on the right-hand side of Eq.~\eqref{eq:overlap}, gives, for every $\alpha>1$,
\begin{align}
\Tav(\psi,F)&\ge\Tav_\alpha(\psi,F):=(\alpha-1)M_\alpha(\psi)\,
\frac{F-b_\alpha}{1-b_\alpha},\label{eq:av}\\
b_\alpha&=2^{-(\alpha-1)M_\alpha(\psi)/(2\alpha)}.\nonumber
\end{align}
The maximum over $\alpha$ is attained at the optimal order of the average bound, $\alpha_*^{\mathrm{av}}$, and we write $\Tav_{\mathrm{opt}}(\psi,F)=\Tav_{\alpha_*^{\mathrm{av}}}(\psi,F)$. The two optimal orders generally differ, and both depend on the state and on $F$.
Both bounds are also nonpositive whenever a stabilizer state $\ket{s}$ already meets the fidelity requirement $|\braket{s}{\psi}|^2 \ge F$, correctly giving trivial bounds (\SM{}~\ref{sec:wcav}).

Figure~\ref{fig:protocol}b depicts this scenario schematically: no run with fewer than $\Twc_\alpha(\psi,F)$ $T$-gates reaches fidelity $F$, while the average $T$ count can be smaller, by mixing cheap runs of low fidelity with costly runs of high fidelity, but not smaller than $\Tav_\alpha(\psi,F)$.

\begin{figure}
    \centering
    \includegraphics[width=\columnwidth]{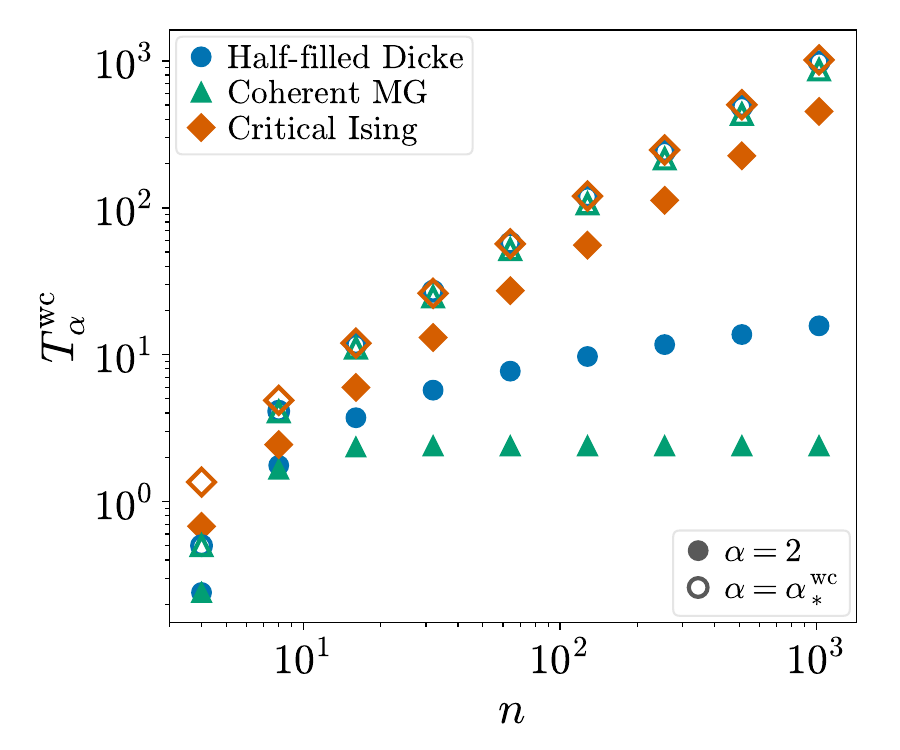}
    \caption{Bounds for fixed versus optimal R\'enyi order. 
    We show the worst-case bound $\Twc_\alpha$ at $F=0.9$ versus $n$, at fixed order $\alpha=2$ (filled markers) and at the optimal order $\alpha_*^{\mathrm{wc}}$ (empty markers), for the half-filled Dicke, the coherent Majumdar--Ghosh (MG) and the critical Ising ground states.
    At $\alpha=2$ the bound saturates at $3+4\log F\simeq2.4$ for the MG state, grows logarithmically for the Dicke state, and already grows linearly, as about $0.44n$, for the Ising state. The optimal order gives a stronger bound, linear for all three, with coefficient $1+\log F\simeq0.85$ for the MG state and one for the others, Eqs.~\eqref{eq:mgcost}, \eqref{eq:dickecost} and~\eqref{eq:tficost}.
    For the critical Ising chain, the empty markers are lower bounds on the optimized bound (\SM{}~\ref{app:numerics}).
    }
    \label{fig:fixedvsopt}
\end{figure}

\emph{$T$-states preparation.}---\label{sec:Tstates}
As a warm-up example, we consider $\ket T^{\otimes n}$ with $\ket T=T\ket+$, whose minimal costs we derive exactly (\SM{}~\ref{app:product}). With $p=\cos^2(\pi/8)$, i.e. the fidelity of $\ket T$ with its closest stabilizer state $\ket+$,
\begin{equation}
\Twc(T^{\otimes n},F)=n-\Bigl\lfloor\frac{\ln F}{\ln p}\Bigr\rfloor,\quad\Tav(T^{\otimes n},F)=n\,\frac{F-p^n}{1-p^n}
\label{eq:Tcost}
\end{equation}
for $F>p^n$, whereas both costs vanish for $F\le p^n$, where $\ket+^{\otimes n}$ already reaches the required fidelity. At fixed $F$, the costs are thus $n-O(1)$ and $Fn-o(1)$.
We now compare them with our bounds. The single-qubit Pauli spectrum of $\ket T$ is $r_I=1$, $r_X=r_Y=2^{-1/2}$, $r_Z=0$, so additivity gives $(\alpha-1)M_\alpha(T^{\otimes n})=c_\alpha n$ with $c_\alpha=1-\log(1+2^{1-\alpha})<1$: a fixed order recovers only a fraction $c_\alpha$ of the cost. 
The worst-case bound of Eq.~\eqref{eq:wc} is concave in $\alpha$ and maximized at $\alpha_*^{\mathrm{wc}}=\Theta(\log n)$, giving $\Twc_{\mathrm{opt}}=n-\Theta(\log n)$, while the average bound of Eq.~\eqref{eq:av} is maximized at the larger order $\alpha_*^{\mathrm{av}}=\Theta(\sqrt n)$, giving $\Tav_{\mathrm{opt}}=Fn-o(1)$.
The optimized bounds thus reproduce the exact costs to leading order: the average one is tight up to $o(1)$, and the worst-case one falls short only by a subleading term $\Theta(\log n)$. They are accurate already at finite size: for $n=256$ and $F=0.9$, $\Twc_{\mathrm{opt}}=252.3$ against $\Twc=256$, and $\Tav_{\mathrm{opt}}=230.3$ against $\Tav=230.4$. 
Figure~\ref{fig:fidelity} shows both optimized bounds versus fidelity, for this state and the many-body states below.
Moreover, even for this simple product state, both optimal orders grow with $n$; we will see below that this also holds for non-trivial many-body states.
Figure~\ref{fig:fixedvsopt} compares, for three of them, the worst-case bound at order two with the optimized one as $n$ grows, at fixed fidelity.

\emph{Dicke states and Hubbard $\eta$-pairing states.}---\label{sec:dicke}
Next, we consider the Dicke state with $r$ excitations, $0\le r\le n$, which is the uniform superposition of bit strings with Hamming weight $r$
\begin{equation}
\ket{D_r^n}=\binom nr^{-1/2}\sum_{|x|=r}\ket x.
\label{eq:dicke}
\end{equation}
It is the unique ground state of the ferromagnetic Heisenberg chain within the sector of fixed magnetization $\sum_jZ_j=n-2r$ \cite{auerbach1994interacting} and it
exhibits only logarithmic bipartite entanglement entropy \cite{popkov2005logarithmic}. 
Nevertheless, exact preparation requires a linear number of $T$-gates~\cite{kwan2026magic}; we show that this holds at any fixed fidelity, for every fixed filling $0<\kappa<1$, with $r=\lfloor\kappa n\rfloor$.

At half filling, $r=n/2$, every fixed-order SRE grows only logarithmically with $n$ (\SM{}~\ref{app:dicke}), so the bounds at fixed order miss an extensive cost.
The reason lies in the Pauli spectrum: four expectation values have unit magnitude, giving nullity $n-2$, while about $2^n$ are of order $n^{-1/2}$. The latter dominate the sum in Eq.~\eqref{eq:moments} at fixed order, giving $M_\alpha=O(\log n)$, and their total contribution falls to that of the four stabilizers only at orders $\alpha\simeq n/\log n$, where $(\alpha-1)M_\alpha$ becomes linear in $n$. At the order $\alpha\simeq n/\log(\pi n/8)$, which we show to be optimal for both bounds to leading order (\SM{}~\ref{app:dicke}), Eqs.~\eqref{eq:wc} and~\eqref{eq:av} give, at every fixed $0<F<1$,
\begin{align}
\Twc_{\mathrm{opt}}(D_{n/2}^n,F)&=n-\Theta(n/\log n),\nonumber\\
\Tav_{\mathrm{opt}}(D_{n/2}^n,F)&=Fn-O(\sqrt n\log n).
\label{eq:dickecost}
\end{align}
Thus, the same SREs that give only logarithmic bounds at fixed order yield a worst-case bound linear number of $T$-gates when $\alpha$ grows with $n$, shown in Fig.~\ref{fig:fixedvsopt}. %

Away from half filling, the optimal orders are smaller. 
For fixed $0<\kappa<1/2$, 
at $\alpha_*^{\mathrm{wc}}=\Theta(\log n)$ and $\alpha_*^{\mathrm{av}}=\Theta(\sqrt n)$, respectively, Eqs.~\eqref{eq:wc} and~\eqref{eq:av} give, at every fixed $0<F<1$,
\begin{align}
\Twc_{\mathrm{opt}}(D_r^n,F)&=n-\Theta(\log n),\nonumber\\
\Tav_{\mathrm{opt}}(D_r^n,F)&=F(n-1)-O(1/n).
\label{eq:fillcost}
\end{align}
At any fixed order, instead, Eq.~\eqref{eq:wc} yields an extensive bound with a coefficient smaller than one (\SM{}~\ref{app:filling}). Fillings $\kappa > 1/2$ follow from $\ket{D_{n-r}^n}=X^{\otimes n}\ket{D_r^n}$, since Pauli gates change neither the costs nor the SREs.

These results also apply to the $\eta$-pairing eigenstates of the Hubbard model on a bipartite lattice of $n$ sites~\cite{yang1989eta}, $\ket{\eta_r}\propto(\sum_{j=1}^n\epsilon_jc^\dagger_{j\uparrow}c^\dagger_{j\downarrow})^r\ket{\mathrm{vac}}$, where the signs $\epsilon_j=\pm1$ alternate between the two sublattices, for example $\epsilon_j=(-1)^j$ on a chain. They have off-diagonal long-range order at finite pair density~\cite{yang1989eta}, and in extended Hubbard models they form towers of many-body scars~\cite{mark2020eta,moudgalya2020eta}. Encoded in $2n$ qubits by the Jordan--Wigner transformation~\cite{jordan1928paulische}, $\ket{\eta_r}$ is Clifford equivalent to $\ket{D_r^n}\otimes\ket0^{\otimes n}$ (\SM{}~\ref{app:eta}), so it has the same SREs as $\ket{D_r^n}$ and the same preparation costs at every fidelity.

\emph{Majumdar–Ghosh ground state.}---\label{sec:cats}
We now turn to the Majumdar--Ghosh chain of $n$ spins, with even $n$ and periodic boundaries, and Hamiltonian $H_{\mathrm{MG}}=J\sum_{j=1}^n\left(\bm\sigma_j\cdot\bm\sigma_{j+1}+\tfrac12\bm\sigma_j\cdot\bm\sigma_{j+2}\right)$,
where $\bm\sigma_j=(X_j,Y_j,Z_j)$ and $J>0$. The two ways of covering the ring with nearest-neighbor singlets, on the bonds $(2k-1,2k)$ or on the bonds $(2k,2k+1)$, give product states $\ket{D_0}$ and $\ket{D_1}$ that are exact ground states~\cite{majumdar1969next}. As products of singlets they are stabilizer states. 
Each breaks the translation symmetry of the chain, which exchanges them up to a sign.
We study their coherent superposition $\ket{\Psi_+}\propto\ket{D_0}+\ket{D_1}$, with the sign of $\ket{D_1}$ chosen so that $\braket{D_0}{D_1}>0$; it is a ground state and also a translation eigenstate.
Such translation eigenstates are the ground states reached by preparation methods that respect the symmetry, for example adiabatic evolution along a translation-invariant path or projection onto a momentum sector. Yet either covering, and any incoherent mixture of the two, has fidelity only $(1+2^{1-n/2})/2$ with $\ket{\Psi_+}$, so the magic of $\ket{\Psi_+}$ comes entirely from the coherence between two free states (\SM{}~\ref{app:cats}).

For some Clifford unitary $C$, $C\ket{\Psi_+}\propto\ket{0}^{\otimes 2}\bigl(\ket0^{\otimes\nu}+\ket+^{\otimes\nu}\bigr)$, where $\nu=n-2$ is its nullity, so that its Pauli expectation values, and hence its SREs, can be evaluated exactly (\SM{}~\ref{app:cats}). Two groups of terms compete in the sum of Eq.~\eqref{eq:moments}: the four Pauli stabilizers of $\ket{\Psi_+}$, and about $2^{n+1}$ expectation values of magnitude close to $1/2$. At fixed order the latter dominate, and every SRE tends to the constant $(2\alpha-1)/(\alpha-1)$ as $n\to\infty$; in particular, $M_2\to3$. The two groups become comparable at $\alpha\simeq n/2$, where $(\alpha-1)M_\alpha$ becomes linear in $n$, giving, for fixed ${1/2<F<1}$,
\begin{align}
\Twc_{\mathrm{opt}}(\Psi_+,F)&=(1+\log F)n-O(1),\nonumber\\
\Tav_{\mathrm{opt}}(\Psi_+,F)&=(2F-1)n-O(1).
\label{eq:mgcost}
\end{align}
No $T$ gate is needed below the fidelity of a dimer covering, which tends to $1/2$. In contrast, for every fixed $F>1/2$ and for large $n$, preparing the coherent superposition $\ket{\Psi_+}$ requires an extensive $T$ count, despite bounded SREs at every fixed order.

\SM{}~\ref{app:cats} extends the result to equal-weight superpositions of two orthogonal stabilizer states, with arbitrary relative phase, including the controlled superpositions $\ket\psi\propto\ket0\ket s+\ket1\ket t$ of arbitrary stabilizer states $\ket s$ and $\ket t$, for which Eq.~\eqref{eq:mgcost} holds with $n$ replaced by the nullity $\nu(\psi)$.

\emph{Critical Ising ground state.}---\label{sec:tfi}
Consider now the unique ground state $\ket{\psi_n}$ of the periodic critical chain $H_{\mathrm{TFI}}=-\sum_{j=1}^n(Z_jZ_{j+1}+X_j)$ for even $n$. Its SREs are extensive at fixed order~\cite{oliviero2022magicTFI,haug2023quantifying,rajabpour2025stabilizer,hoshino2026stabilizer}, and Ref.~\cite{rajabpour2025stabilizer} obtained the exact values
\begin{equation}
M_2=n-\log\frac{(2n)!}{n!\,n^n},\qquad M_4=\tfrac23M_2.
\label{eq:tfisre}
\end{equation}
At other orders $\alpha>1$ no closed form is known, but, since the state is fermionic Gaussian, its Pauli expectation values are minors of an explicit orthogonal matrix, which bounds $(\alpha-1)M_\alpha$ from both sides at every order (\SM{}~\ref{sub:tfimoment}). At every fixed order the resulting bounds are linear in $n$, with a coefficient smaller than one, whereas at $\alpha_*^{\mathrm{wc}}=\Theta(\log n)$ and $\alpha_*^{\mathrm{av}}=\Theta(\sqrt n)$, respectively, Eqs.~\eqref{eq:wc} and~\eqref{eq:av} give, at every fixed $0<F<1$,
\begin{align}
\Twc_{\mathrm{opt}}(\psi_n,F)&=n-\Theta(\log n),\nonumber\\
\Tav_{\mathrm{opt}}(\psi_n,F)&=F(n-1)-O(1/n).
\label{eq:tficost}
\end{align}
As for Dicke states away from half filling, a fixed order thus gives a linear bound, but the optimal prefactor requires orders that grow with $n$.

\emph{Multi-controlled phase state.}---\label{sec:phase}
Finally, we analyze the state $\ket{\chi_n}=C^{n-1}Z\ket+^{\otimes n}$, obtained by applying a multi-controlled $Z$ gate to $\ket+^{\otimes n}$~\cite{gosset2025toffoli}. Exact preparation requires at least $n$ $T$ gates, as its nullity is $n$. Yet it differs from $\ket+^{\otimes n}$ in a single amplitude, so that no $T$ gate is needed for $F < 1 - 2^{2-n}$. Its magic is thus fragile: an infidelity of order $2^{-n}$ erases it entirely.

At any fixed order, its SREs are exponentially small in $n$ and so are both bounds at every fidelity. Our bounds nevertheless capture its cost: at $F=1-2^{-n}$, both are optimized at $\alpha\simeq\frac{\ln2}8n2^n$, where they give $\frac34n-O(1)$, within a constant factor of the $\sim4n$ $T$ gates of an exact preparation.
At fixed $F$, the cost therefore grows linearly with $n$ up to $n\simeq\log[1/(1-F)]$ and vanishes for $n>\log[4/(1-F)]$, so that its maximum over all sizes $n$, $\Theta(\log[1/(1-F)])$, is set by the fidelity alone (\SM{}~\ref{app:phase}).

\emph{Discussion.}---\label{sec:discussion}
We showed that the SRE $M_\alpha$ lower-bounds the minimal $T$-gate cost needed to approximately prepare a given state for both the worst-case and the average $T$ count. 
Our bounds combine two contributions: one that is proportional to the inherent magic $M_\alpha$  of the state, and a penalty that quantifies the cost reduction due to finite preparation fidelity $F$. 
The practical advantage of our method is that SREs can be often computed analytically and have efficient or practical numerical methods available for classical and quantum computers. %
Much of the work on many-body magic has so far focused on SREs of low order $\alpha$, such as $M_2$. %
However, we find that constant $\alpha$ often gives suboptimal $T$-gate bounds: for example, for the half-filled Dicke state, for example, any fixed $\alpha$ yields a bound that grows at most logarithmically with $n$.
Our work shows that allowing $\alpha$ to grow with $n$ reveals more accurate information about the complexity of the state: with $\alpha \sim n/\log n$, we find that the T-gate count grows at least linearly with $n$, a exponential improvement.

Our bounds come close to the best known preparation protocols, which provide a natural upper bound. At fixed fidelity, lower and upper bounds are both linear in $n$ for $\ket T^{\otimes n}$, the Majumdar--Ghosh ground state ($F>1/2$) and controlled superpositions of stabilizer states (linear in the nullity $\nu$), as they are for the multi-controlled phase state at $F=1-2^{-n}$. For the other states considered, known protocols match our lower bounds up to a factor $O(\log^2n)$ for the critical Ising ground state~\cite{verstraete2009quantum} (\SM{}~\ref{app:tfi}), $O(\log n)$ for half-filled Dicke~\cite{yu2024efficient} (\SM{}~\ref{sec:dickeupper}), and $O(n^{1/4})$ away from half filling~\cite{nagib2025deterministic}, which is conjectured to improve to $O(\log n)$ in Ref.~\cite{yu2024efficient} (\SM{}~\ref{sec:fillupper}).

While we provided bounds explicitly for Cliffords combined with $T$-gates, our approach can be easily extended to more general magic gate sets. In particular, for Cliffords combined with Pauli rotations of arbitrary angles, the same bounds apply, since each raises the nullity by at most one, just as a $T$-gate does. 

We note that our bounds relate to fault-tolerant preparation, and in general do not lower bound classical simulation complexity. For example, the Majumdar--Ghosh state $\ket{\Psi_+}$ has stabilizer rank two, so Clifford circuits and Pauli measurements acting on it can be simulated efficiently~\cite{bravyi2019simulation}, and the critical Ising ground state is fermionic Gaussian~\cite{lieb1961two,pfeuty1970one} and hence efficiently simulable~\cite{terhal2002classical}; yet their preparation needs an extensive number of $T$-gates at fixed fidelity ($F>1/2$ for $\ket{\Psi_+}$).
A large $T$ count thus does not by itself imply classical hardness.

For general interacting states, remaining questions are how to estimate the optimal order $\alpha$ and what governs the gap between the worst-case and average $T$-gate bounds, visible in Fig.~\ref{fig:fidelity}. 
Natural next steps are to compute SREs at growing orders for other interacting many-body states and to find preparation protocols whose $T$ counts match the resulting bounds.

\begin{acknowledgments}
\emph{Acknowledgments.}---
We thank Zhenhuan Liu for discussions.
We thank ECT* (Trento) for support at the Workshop ``Many-Body Quantum Magic 2026'' during which this work
was initiated and developed.
ChatGPT 6 Astra and Claude Opus 5.5 were used to assist with manuscript drafting and restructuring, analytical development, and numerical implementation.
The authors verified all proofs in detail and take full responsibility for the content of the manuscript.
\end{acknowledgments}

\bibliography{references}
\clearpage
\onecolumngrid
\appendix

\let\addcontentsline\oldaddcontentsline

\setcounter{secnumdepth}{3}
\setcounter{figure}{0}
\renewcommand{\thetable}{S\arabic{table}}
\renewcommand{\thefigure}{S\arabic{figure}}

\renewcommand*{\theHfigure}{S\arabic{figure}}
\renewcommand*{\theHtable}{S\arabic{table}}

\setcounter{tocdepth}{2}

\renewcommand{\thesection}{\Alph{section}}
\renewcommand{\thesubsection}{\arabic{subsection}}
\setcounter{table}{0}\renewcommand{\thetable}{S\arabic{table}}

\clearpage
\begin{center}

\textbf{\large Supplemental Material}
\end{center}

In the Supplemental Material, we provide further proofs underlying our main results, as well as additional findings.

\tableofcontents

\section{Adaptive protocols and unravelling}\label{app:protocol}
\subsection{Adaptive protocols}
The general state preparation protocol considered here starts from a stabilizer state and uses the following operations: Clifford gates, stabilizer ancillas, Pauli measurements, classical randomness, feed-forward, discarding qubits and $T$-gates. It halts with probability one, and its complete record $z$ contains all measurement outcomes and classical random choices. A run has probability $p_z$, uses $t_z$ applications of $T$, and outputs the quantum state $\rho_z$. We consider $\bar\rho=\sum_zp_z\rho_z$ the average output state across runs and we define the minimal $T$ counts to prepare state $\psi$ with fidelity at least $F$, respectively in the most $T$-gate consuming run and on average across the runs, as
\begin{align}
\Twc(\psi,F)&=\inf_{\mathcal A:\,\bra\psi\bar\rho\ket\psi\ge F}\sup_{z:p_z>0}t_z,\nonumber\\
\Tav(\psi,F)&=\inf_{\mathcal A:\,\bra\psi\bar\rho\ket\psi\ge F}\sum_zp_zt_z.
\label{eq:costs}
\end{align}

\emph{Postselection.}---
Our bounds also apply to protocols with postselection, which declare some runs failed, provided the failed runs are treated consistently. If the failed runs are considered both in the $T$ count and in the fidelity $\mathcal F(\psi,\bar\rho)$, with $\bar\rho=\sum_zp_z\rho_z$ the average over all runs, nothing is effectively discarded: the protocol is of the type considered above, and all bounds apply unchanged. If the failed runs are instead excluded from both, let $A$ be the set of accepted records, $p_{\mathrm{acc}}=\sum_{z\in A}p_z>0$ the acceptance probability, and $p_z^{\mathrm{acc}}=p_z/p_{\mathrm{acc}}$ the run probability conditioned on acceptance, for $z\in A$. The fidelity is then the one conditioned on success, $\mathcal F(\psi,\bar\rho_{\mathrm{acc}})$ with $\bar\rho_{\mathrm{acc}}=\sum_{z\in A}p_z^{\mathrm{acc}}\rho_z$, and the worst-case and average $T$ counts are $\max_{z\in A}t_z$ and $\sum_{z\in A}p_z^{\mathrm{acc}}t_z$. The bounds apply in this case as well. Their proofs use only a probability distribution over runs whose outputs, refined into pure conditional outputs as in Eq.~\eqref{eq:unraveling}, have nullity at most their $T$ counts. The accepted runs with probabilities $p_z^{\mathrm{acc}}$ form such a distribution, because a Pauli measurement does not increase the nullity. Replacing $p_z$ and $\bar\rho$ by $p_z^{\mathrm{acc}}$ and $\bar\rho_{\mathrm{acc}}$ in the proofs of Eqs.~\eqref{eq:wc} and~\eqref{eq:av} shows that, if $\mathcal F(\psi,\bar\rho_{\mathrm{acc}})\ge F$, the most expensive accepted run uses at least $\Twc_{\mathrm{opt}}(\psi,F)$ $T$-gates, and the average $T$ count of the accepted runs is at least $\Tav_{\mathrm{opt}}(\psi,F)$.

\emph{Nullity under the allowed operations.}---
Let $\Pn=\{I,X,Y,Z\}^{\otimes n}$ be the set of Pauli strings and $r_P=\bra\psi P\ket\psi$ the Pauli expectation values of an $n$-qubit pure state $\ket\psi$. 
By Eq.~\eqref{eq:moments}, its Pauli moment of order $\alpha$ is
$2^{-n}\sum_{P\in\Pn}|r_P|^{2\alpha}=2^{-(\alpha-1)M_\alpha(\psi)}$.
A signed Pauli string $\pm P$ stabilizes $\ket\psi$ if $\pm P\ket\psi=\ket\psi$. Such operators form a commuting group $\Stab(\psi)$, and the stabilizer nullity~\cite{beverland2020lower}, a measure of magic, is defined as
\begin{equation}
\nu(\psi)=n-\log|\Stab(\psi)|.
\label{eq:nullity}
\end{equation}
Since $|r_P|=1$ exactly when $P$ or $-P$ belongs to $\Stab(\psi)$, only these $2^{n-\nu(\psi)}$ terms survive in the Pauli moment as $\alpha\to\infty$, so that $(\alpha-1)M_\alpha(\psi)\to\nu(\psi)$.
Under the protocol operations, the nullity changes as follows~\cite{beverland2020lower}: Clifford gates $C$ preserve it, $\nu(C\ket\psi)=\nu(\psi)$. Appending a stabilizer ancilla $\ket s$ preserves it, $\nu(\ket\psi\otimes\ket s)=\nu(\psi)$. A Pauli measurement of $Q\in\Pn$, which leaves the state $\ket{\psi_\lambda}$, does not increase it: $\nu(\psi_\lambda)\le\nu(\psi)$. A Pauli rotation $e^{i\vartheta Q}$ with $Q\in\Pn$ increases it by at most one, $\nu(e^{i\vartheta Q}\ket\psi)\le\nu(\psi)+1$.
Since $T=e^{i\pi/8}e^{-i\pi Z/8}$ is such a rotation (up to a global phase), a run that starts from a stabilizer state and uses $t$ $T$-gates outputs a state with $\nu(\psi) \le t$ (\SM{}~\ref{app:unravel} treats discarded qubits). The same holds for non-Clifford Pauli rotations of arbitrary angle, so our bounds also apply to their count.

\subsection{Pure state unraveling}\label{app:unravel}
The nullity is defined for pure states, while a protocol that discards qubits produces mixed outputs. Every protocol can, however, be refined so that each run outputs a pure state, without changing anything else: following the principle of implicit measurement~\cite{nielsen2010quantum}, replace each discard of a register $D$ by a measurement of $D$ in the computational basis, and record the outcome $g$ without ever using it. Discarding leaves the retained register in  $\rho_R  = \Tr_D\sigma=\sum_g(I_R\otimes\bra g)\,\sigma\,(I_R\otimes\ket g)$
for every joint state $\sigma$ of the retained register $R$ and the discarded register $D$. Obtaining $g$ upon measurement of $D$, instead, leaves the full register in $p_g^{-1}\Pi_g \sigma \Pi_g= p_g^{-1}(I_R\otimes\bra g)\,\sigma\,(I_R\otimes\ket g) \otimes \ket g \bra g \eqcolon \rho_R^{(g)} \otimes \ket g \bra g$, with $p_g$ the probability of outcome $g$ and $\Pi_g = I_R\otimes\ket g \bra g$. Averaging over outcomes gives $\sum_g p_g\rho_R^{(g)} = \rho_R$, thus a measurement whose outcome is ignored acts on the retained qubits exactly as discarding does. Since $g$ is never used, all later operations act on $R$ in the same way for every $g$, and they act linearly on its state, so averaging over $g$ commutes with them. Each original run thus only splits into runs labeled by the added outcomes, with the same operations and the same $T$ count, so the averaged output $\bar\rho=\sum_zp_z\rho_z$ and the distribution of $T$ counts are unchanged, where the record $z$ of the refined protocol now also contains the added outcomes.

In the refined protocol, every step of a run maps pure states to pure states (gates, pure ancillas, and measurement projections; classical randomness and feed-forward only select which step is applied), so each run, labeled by its record $z$, outputs a pure state $\ket{\phi_z}$. By the nullity rules above, the Pauli measurements do not increase the nullity, each $T$ gate raises it by at most one, and the measured qubits are left in computational basis states, which can be removed without changing the nullity. Hence
\begin{equation}
\bar\rho=\sum_zp_z\proj{\phi_z},\qquad\nu(\phi_z)\le t_z.
\label{eq:unraveling}
\end{equation}
This particular decomposition matters, since an arbitrary pure-state decomposition of $\bar\rho$ need not satisfy the nullity bound. For example, a maximally mixed qubit, which is free to prepare, is an equal mixture of $\ket T$ and its orthogonal state, both of nullity one.

\section{Derivation of the preparation bounds}\label{app:bounds}
In this section we derive the worst-case bound, Eq.~\eqref{eq:wc}, and the average bound, Eq.~\eqref{eq:av}, discuss the optimal orders and give some remarks. Table~\ref{tab:fidelity} then collects the resulting bounds for all states studied here, with their explicit fidelity dependence.

\subsection{Overlap with a stabilizer code}\label{lem:code}\label{lem:overlap}
Let $\ket\phi$ have nullity $\nu(\phi)\le t$, and let $\mathcal S=\Stab(\phi)$, a group of $2^{n-\nu(\phi)}$ signed Pauli strings, for which $|r_P|$ denotes $|\bra\psi P\ket\psi|$. Define the group average $\Pi_{\mathcal S}=|\mathcal S|^{-1}\sum_{P\in\mathcal S}P$. Multiplying by an element of $\mathcal S$ permutes the terms of this sum, so $h\Pi_{\mathcal S}=\Pi_{\mathcal S}$ for every $h\in\mathcal S$. Hence $\Pi_{\mathcal S}^2=\Pi_{\mathcal S}=\Pi_{\mathcal S}^\dagger$, a projector, and the range of $\Pi_{\mathcal S}$ consists exactly of the vectors stabilized by every element of $\mathcal S$, so $\Pi_{\mathcal S}$ is the projector onto their common $+1$ eigenspace, a stabilizer code that contains $\ket\phi$ \cite{nielsen2010quantum}. The code has dimension $2^{\nu(\phi)}$: $\Tr(\Pi_{\mathcal S})=2^{\nu(\phi)-n}\Tr(I)=2^{\nu(\phi)}$, since only $P=I$ contributes to the trace. Thus
\begin{align}
|\braket\psi\phi|^2
&\le\bra\psi\Pi_{\mathcal S}\ket\psi
\le2^{\nu(\phi)-n}\sum_{P\in\mathcal S}|r_P|\nonumber \\ &\le\left(2^{\nu(\phi)-n}\sum_{P\in\mathcal S}|r_P|^{2\alpha}\right)^{1/(2\alpha)}
\le\left(2^{\nu(\phi)-n}\sum_{P\in\Pn}|r_P|^{2\alpha}\right)^{1/(2\alpha)}.
\label{eq:projectorbound}
\end{align}
The first step holds because $\proj\phi\le\Pi_{\mathcal S}$, the third is given by Jensen's inequality for the convex function $x\mapsto x^{2\alpha}$, and the last holds by including all Pauli strings. Substituting Eq.~\eqref{eq:moments}, the right-hand side equals $2^{[\nu(\phi)-(\alpha-1)M_\alpha(\psi)]/(2\alpha)}$; since $\nu(\phi)\le t$, this proves Eq.~\eqref{eq:overlap}.

At $t=0$ this recovers the known SRE bound on stabilizer fidelity~\cite{haug2023stabilizer},
\begin{equation}
\Fstab(\psi):=\max_{s\text{ stabilizer}}|\braket s\psi|^2
\le2^{-(\alpha-1)M_\alpha/(2\alpha)}.
\label{eq:Fstab_def}
\end{equation}

\subsection{Worst-case and average costs}\label{sec:wcav}Using the unraveling in Eq.~\eqref{eq:unraveling}, the fidelity requirement the output state must satisfy is $F\le\sum_zp_z|\braket\psi{\phi_z}|^2$. At least one run $z_*$ with $p_{z_*}>0$ must have fidelity at least $F$. Eq.~\eqref{eq:overlap} for this run gives $t_{z_*}\ge (\alpha-1)M_\alpha + 2\alpha \log F= \Twc_\alpha(\psi,F)$ for every $\alpha>1$. Thus the maximal $T$ count satisfies $\max_zt_z\ge t_{z_*}\ge\Twc_\alpha(\psi,F)$. Since this holds for every protocol that reaches fidelity $F$, it also holds for the infimum over such protocols, which is the cost $\Twc(\psi,F)$; this proves Eq.~\eqref{eq:wc}.

For the average bound, fix an order $\alpha$ and write $K=(\alpha-1)M_\alpha>0$ and $b_\alpha=2^{-K/(2\alpha)}$. The convex function $f(t) = b_\alpha2^{t/(2\alpha)}$ lies below the chord joining $(0,b_\alpha)$ and $(K,1)$ for $0\le t\le K$. Using Eq.~\eqref{eq:overlap}, the fidelity of a run with $t_z$ $T$-gates is at most $f(t_z)$, thus it is also upper bounded by the chord:
\begin{equation}
|\braket\psi{\phi_z}|^2\le b_\alpha+(1-b_\alpha)t_z/K.
\end{equation}
For $t_z>K$, this upper bound exceeds one and is trivially true. 
Averaging over runs $z$ and rearranging yields $\sum_zp_zt_z\ge K(F-b_\alpha)/(1-b_\alpha)=\Tav_\alpha(\psi,F)$. Since this holds for every protocol that reaches fidelity $F$, it also holds for the cost $\Tav(\psi,F)$, which proves Eq.~\eqref{eq:av} for every $\alpha>1$. If $K=0$, which happens exactly for stabilizer targets, the expression is undefined because $b_\alpha=1$; we set the bound to zero, the true cost of such targets, which also agrees with the limit $K\to0$, where the expression tends to $-2\alpha(1-F)/\ln2\le0$, a nonpositive value, which gives no non-trivial bound for the cost.

A few consistency remarks about both bounds in the limiting cases are due. If the target is a stabilizer state, then $K=0$ at every order, so $\Twc_\alpha=2\alpha\log F\le0$, and $\Tav_\alpha=0$ by definition. More generally, if some stabilizer state reaches fidelity $F$, Eq.~\eqref{eq:overlap} at $t=0$ gives $F\le b_\alpha$ for every $\alpha$, so $\Twc_\alpha\le K+2\alpha\log b_\alpha=0$ and $\Tav_\alpha\le0$ in Eq.~\eqref{eq:av}: even in this case, the bounds correctly collapse to $0$ or a negative value for preparations that need no $T$ gate. At $F=1$ both bounds equal $(\alpha-1)M_\alpha$, which increases toward $\nu$ as $\alpha\to\infty$, so both recover the exact-preparation bound $\nu(\psi)$~\cite{beverland2020lower}. For a nonstabilizer target and $0<F<1$, both bounds are continuous in $\alpha$ and negative at both ends: as $\alpha \to1^+$, they tend to $2\log F$ and $-2(1-F)/\ln2$, respectively, while as $\alpha\to\infty$, they tend to $-\infty$. Hence, whenever a bound is positive at some order, its maximum is attained at a finite order, which defines $\alpha_*^{\mathrm{wc}}$ or $\alpha_*^{\mathrm{av}}$. Both optimal orders depend on $F$ and diverge as $F\to1$. Finally, since $(F-b_\alpha)/(1-b_\alpha)\le F$ for $0\le b<1$, every order satisfies $\Tav_\alpha\le FK\le F\nu$, so that $\Tav_{\mathrm{opt}}(\psi,F)\le F\nu$.

\subsection{Limit set by nullity and stabilizer fidelity}
Both bounds have upper limits that do not depend on $\alpha$.
Let $\ket\psi$ be a nonstabilizer target and $F\ge\Fstab(\psi)$.
We use $(\alpha-1)M_\alpha\le\nu(\psi)$ at every order, and Eq.~\eqref{eq:overlap} at $t=0$ which gives $(\alpha-1)M_\alpha\le -2\alpha\log(\Fstab)$. 
A minimum lies below any weighted average of its arguments: with the weights $1-\log F/\log\Fstab$ and $\log F/\log\Fstab$, both in $[0,1]$, we have $(\alpha-1)M_\alpha(\psi)\le\Bigl(1-\frac{\log F}{\log\Fstab}\Bigr)\nu(\psi)-2\alpha\log F$. 
Thus, for every $\alpha>1$,
\begin{equation}
\Twc_\alpha(\psi,F)\le\nu(\psi)\Bigl(1-\frac{\log F}{\log\Fstab}\Bigr).
\label{eq:ceiling}
\end{equation}
The right-hand side is linear in $\log F$: as the fidelity decreases, it falls from the exact-preparation bound $\nu$ at $F=1$ to zero at $F=\Fstab$.

The average bound has the same kind of limit. Eq.~\eqref{eq:Fstab_def} gives $b_\alpha\ge\Fstab(\psi)$, and $(F-b)/(1-b)$ decreases with $b$, so with $(\alpha-1)M_\alpha\le\nu(\psi)$ every order satisfies, for $F\ge\Fstab(\psi)$,
\begin{equation}
\Tav_\alpha(\psi,F)\le\nu(\psi)\,\frac{F-\Fstab(\psi)}{1-\Fstab(\psi)},
\label{eq:ceilingav}
\end{equation}
which is linear in $F$ and also falls from $\nu$ at $F=1$ to zero at $F=\Fstab$.

\subsection{Bounds valid for all fidelities}\label{lem:uniform}
To obtain the results in Table~\ref{tab:overview}, $F$ is fixed first and the order is then optimized as a function of $n$. The resulting asymptotic statements hold for every fixed $F$, but the hidden error terms, and the system sizes beyond which they are small, may depend on $F$ in a way that the proofs do not control. Such statements therefore say nothing when the fidelity varies with $n$, or when it approaches the stabilizer fidelity. For Table~\ref{tab:fidelity}, we instead choose for each state one order as a function of $n$ alone (only exception worst case of $\ket T^{\otimes n}$, where the exact optimum of Eq.~\eqref{eq:Texactopt} is used instead, since it is found analytically) and estimate the SRE only there. The fidelity then enters through explicit formulas whose constants do not depend on $F$, so that each bound holds for an arbitrary, potentially $n$-dependent, choice of $0<F\le1$.
The order used is, however, in general not optimal, although for most states it scales with $n$ like the optimal order. For the states considered here, this costs only subleading terms (except in the worst-case rows of the Dicke states away from half filling and of the critical Ising chain, where this claim requires $\log(1/F)=o(n/\log n)$, that is, roughly, fidelities that do not vanish exponentially with $n$).

To obtain these bounds, fix an order $\alpha>1$ that does not depend on $F$, so that $(\alpha-1)M_\alpha(\psi)$ and $b_\alpha$ do not depend on $F$ either. Let $k>0$ and $\beta<1$ satisfy $(\alpha-1)M_\alpha(\psi)\ge k$ and $b_\alpha\le\beta$; since $b_\alpha=2^{-(\alpha-1)M_\alpha(\psi)/(2\alpha)}$, one can always take $\beta=2^{-k/(2\alpha)}$. Then, for every $0<F\le1$,
\begin{equation}
\Twc(\psi,F)\ge k-2\alpha\log\frac1F,\qquad \Tav(\psi,F)\ge k\,\frac{F-\beta}{1-\beta}.
\label{eq:uniform}
\end{equation}
The worst-case bound follows directly from Eq.~\eqref{eq:wc}. For the average, Eq.~\eqref{eq:av} gives $\Tav(\psi,F)\ge(\alpha-1)M_\alpha(\psi)\, \frac{F-b_\alpha}{1-b_\alpha}$. If $F<\beta$, the right-hand side of Eq.~\eqref{eq:uniform} is negative and the bound is trivial. Otherwise $F\ge\beta\ge b_\alpha$, and since $(F-b)/(1-b)$ is nonnegative and nonincreasing in $b$ for $b\le F$, $\Tav(\psi,F)\ge k\,\frac{F-b_\alpha}{1-b_\alpha}\ge k\,\frac{F-\beta}{1-\beta}$.

Table~\ref{tab:fidelity} collects the bounds that \SM{}s.~\ref{app:product}--\ref{app:tfi} derive with explicit dependence on $F$, mostly by applying Eq.~\eqref{eq:uniform} to estimates made there at orders $\alpha$ that depend on $n$ alone. Each lower bound holds for all $0<F\le1$, with constants and size thresholds independent of $F$; a negative value gives no constraint. We use as shorthand notation $x=\log(F)$ and other symbols described in the caption.

\begin{table*}[t]
\footnotesize
\setlength{\tabcolsep}{2.6pt}
\begin{ruledtabular}
\begin{tabular}{llccc}
State & Cost &  Order used & Lower bound, all $0<F\le1$ & Upper bound, $0<F<1$\\
\hline
$\ket T^{\otimes n}$ & wc  & $\alpha_*^{\mathrm{wc}}$ & $n+n\log(1+\frac{2x}n)+2x\log\frac{n+2x}{-x}$ & $n-\lfloor\frac{\ln F}{\ln p}\rfloor$\\
 & av  & $\sqrt{n/2}$ & $Fn-3n\,2^{-\sqrt{n/2}}$ & $n\frac{F-p^n}{1-p^n}$\\
Dicke, half filling ($\eta$-pairing) & wc & $\alpha_1$ & $n-2+\frac{2nx}{\log(\pi n/8)}-O(\sqrt n\log n)$ & $O(\log n\log\frac2{1-F}\,[n+\log n\log\frac n{1-F}])$\cite{yu2024efficient}\\
 & av & $\alpha_1$ & $Fn-O(F\sqrt n\log n+(1-F)\sqrt n)$ & $O(\log n\log\frac2{1-F}\,[n+\log n\log\frac n{1-F}])$\cite{yu2024efficient}\\
Dicke, filling $\kappa\neq\frac12$ ($\eta$-pairing) & wc & $C_\kappa\ln n$ & $n-1+2C_\kappa x\ln n-17/n$ & $O(n^{1/4}[n+\log n\log\frac n{1-F}])$\cite{nagib2025deterministic}\\
 & av & $\sqrt n$ & $F(n-1)-21ne^{-c_\kappa \sqrt n}$ & $O(n^{1/4}[n+\log n\log\frac n{1-F}])$\cite{nagib2025deterministic}\\
Majumdar--Ghosh & wc & $n/2-1$ & $(1+x)(n-2)-3$ & $O(n+\log\frac1{1-F})$\\
 & av & $n/2-1$ & $(2F-1)(n-2)-3$ & $4(2F-1)n$\\
Controlled stabilizers superposition & wc & $\nu/2$ & $(1+x)\nu-2$ & $2\nu+O(\log\frac1{1-F})$\\
 & av & $\nu/2$ & $(2F-1)\nu-2$ & $(2F-1)[2\nu+O(\log\frac \nu{1-F})]$\\
Critical Ising & wc & $6\ln n$ & $n-1+12x\ln n-3/n$ & $O(n\log n\log\frac n{1-F})$\cite{verstraete2009quantum}\\
 & av & $\sqrt n+2\log5$ & $F(n-1)-5n\,2^{-\sqrt n/2}$ & $O(n\log n\log\frac n{1-F})$\cite{verstraete2009quantum}\\
Multi-controlled phase & wc & $n2^{n-3}\ln2$ & $n-1+n2^{n-2}x\ln2$ & $4(n-2)$\\
& av & $n2^{n-3}\ln2$ & $n-1-\frac{n2^n(1-F)}{4-2^{3-n}}$ & $4(n-2)$\\
\end{tabular}
\end{ruledtabular}
\caption{
Bounds with explicit fidelity dependence. Each lower bound holds for every $0<F\le1$, possibly $n$-dependent, with constants and size thresholds independent of $F$: those of the Dicke states for sufficiently large $n$, all others for every $n\ge6$ ($\nu\ge4$ for controlled superpositions), at least.
Negative entries are to be read as zero. 
For $\ket T^{\otimes n}$ the worst-case lower bound assumes $2^{-n/4}<F<1$, since for smaller $F$ no order gives a positive bound.
The third column gives the order at which the lower bound is evaluated, which is independent of $F$ by construction, except for the worst case of $\ket T^{\otimes n}$ where we use the optimal, fidelity-dependent order.
For the average bound of the critical Ising state, the listed order is used for $n\ge60$, and $\alpha=4$ for smaller $n$.
The fourth column gives the lower bounds evaluated at that order, which may be smaller than the optimized bound, but only by subleading terms (except in two worst-case rows at very small $F$, SM~\ref{lem:uniform}).
The last column gives upper bounds from explicit protocols; since a worst-case cost also bounds the average cost, the two rows of a state often share the same entry.
Notation: $x=\log(F)$, $p=\cos^2(\pi/8)$, $\nu$ the nullity, $s_n=\log[2^{n-1}/\binom n{n/2}]=\frac12\log(\pi n/8)+O(1/n)$, $\alpha_1=(1-C\log n/\sqrt n)(n-2)/(2s_n)$ with an absolute constant $C$, and $C_\kappa, c_\kappa$ the constants of Sec.~\ref{prop:fill}, with $\kappa$ replaced by $1-\kappa$ for $\kappa>\frac12$. The proofs are in \SM{}s.~\ref{app:product}--\ref{app:tfi}.
With $F$ fixed, or $F=1-2^{-n}$ for the phase state, and $n\to\infty$, each lower bound reduces to the corresponding entry of Table~\ref{tab:overview}.}
\label{tab:fidelity}
\end{table*}

\section{Product states}\label{app:product}
In this section we analyze product states of the form $\ket\psi=\bigotimes_i\ket{a_i}$, and the $\ket T ^{\otimes n}$ state as a prime example. We show the maximum fidelity at fixed nullity obeys
\begin{equation}
\max_{\nu(\phi)\le t}|\braket\psi\phi|^2=\prod_{i=1}^{n-t}p_{(i)},
\label{eq:productprofile}
\end{equation}
where $p_i$ are the best single-qubit stabilizer fidelities of $\ket{a_i}$, sorted as $p_{(1)}\ge\cdots\ge p_{(n)}$.

For $\ket T=T\ket+$, all $p_i=p=\cos^2(\pi/8)$, and Eq.~\eqref{eq:productprofile} yields the exact costs of Eq.~\eqref{eq:Tcost}, as we show in the next sections. At fixed fidelity these are $n-O(1)$ and $Fn-o(1)$, respectively. We also derive the SRE bounds in \SM{}~\ref{app:T_SREbounds}, which reproduce these costs to leading order.

\begin{figure}
    \centering
    \includegraphics[width=0.49\textwidth]{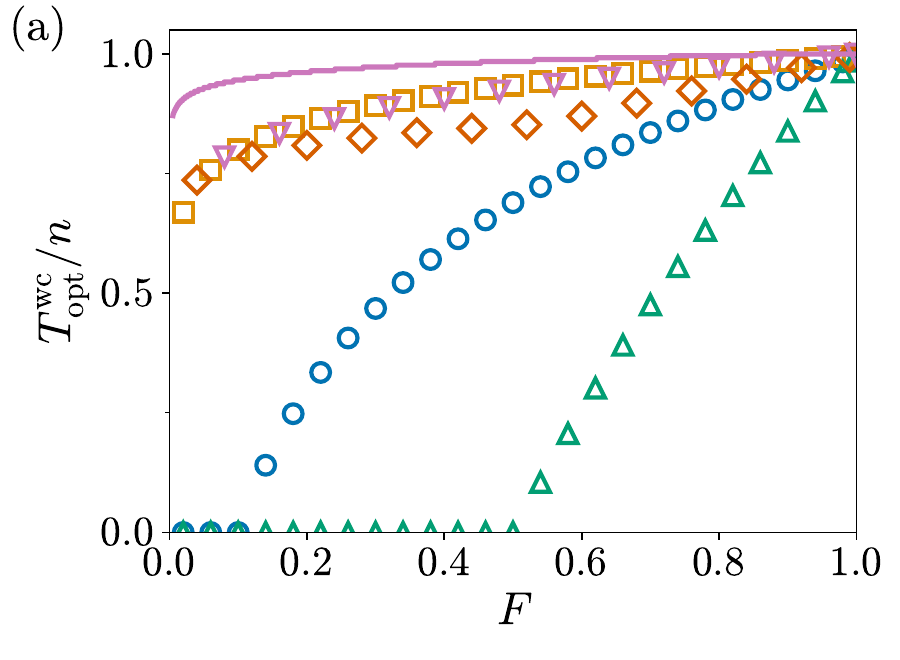}\hfill
    \includegraphics[width=0.49\textwidth]{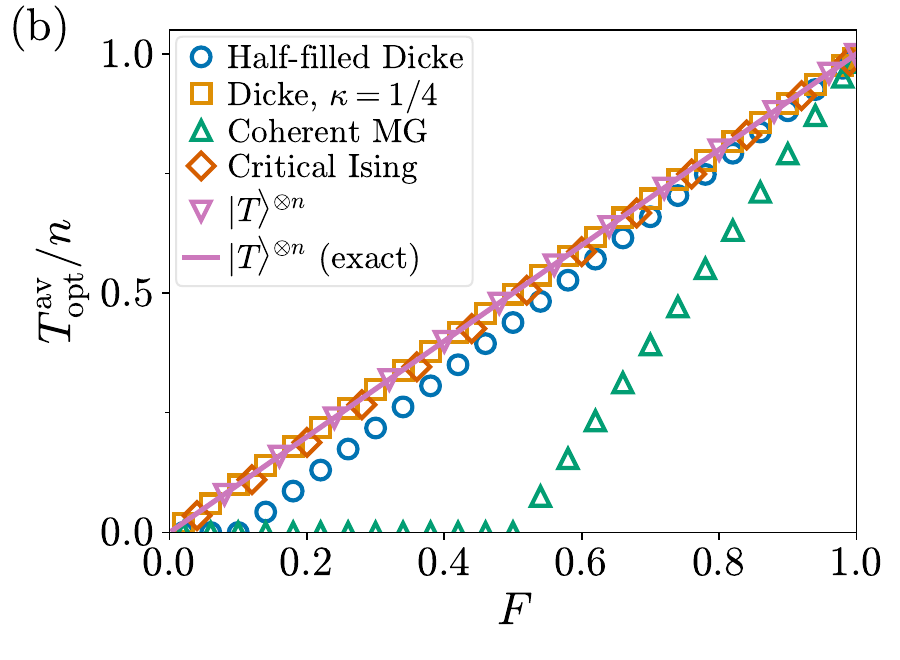}
    \caption{Fidelity dependence of the optimized bounds for $n=256$: worst case $\Twc_{\mathrm{opt}}/n$ (a) and average $\Tav_{\mathrm{opt}}/n$ (b), maximized over $\alpha$ and clipped at zero. Markers: lower bounds on the $T$-gate costs. Solid line: exact costs of $\ket T^{\otimes n}$, Eq.~\eqref{eq:Tcost}. For the critical Ising chain, the markers are lower bounds on the optimized bounds (\SM{}~\ref{app:numerics}).}
    
    \label{fig:fidelity}
\end{figure}

\subsection{Best fidelity at fixed nullity}\label{prop:product}
For a pure single-qubit state $\ket a$ with Bloch vector $\vec r = (r_X, r_Y, r_Z)$, the largest fidelity with a single-qubit stabilizer state is $p(a)=(1+\|\vec r\|_\infty)/2$~\cite{rubboli2024mixed}, where $\|\vec r\|_\infty$ is the largest absolute value of the components of $\vec r$. Since $\|\vec r\|_2=1$, we have $\|\vec r\|_\infty\ge1/\sqrt3$ and $p(a)\ge(1+1/\sqrt3)/2>1/\sqrt2$.

Let $\ket\psi=\bigotimes_{i=1}^n\ket{a_i}$ and let $p_{(1)}\ge\dots\ge p_{(n)}$ be the numbers $p_i=p(a_i)$ in decreasing order. For every integer $0\le t\le n$, $\max_{\nu(\phi)\le t}|\braket\psi\phi|^2=\prod_{i=1}^{n-t}p_{(i)}$, where an empty product equals one.

Showing that there exists a state $\ket \phi$ that reaches such fidelity is straightforward: take a product state with the same single-qubit factors $\ket {a_i}$ and replace the $n-t$ factors with the largest $p_i$ by their best single-qubit stabilizer approximations. The resulting product state has $n-t$ stabilizer factors, hence nullity at most $t$, and fidelity $\prod_{i=1}^{n-t}p_{(i)}$ with $\ket\psi$.

To complete the proof of Eq.~\eqref{eq:productprofile}, it remains to show that no state of nullity at most $t$ has a larger fidelity with $\ket\psi$. By Sec.~\ref{lem:code}, $|\braket\psi\phi|^2\le\bra\psi\Pi_{\mathcal S}\ket\psi$ with $\mathcal S=\Stab(\phi)$, which has $k=n-\nu(\phi)\ge n-t$ independent generators. Since $Q_k:=\prod_{i=1}^kp_{(i)}$ does not increase with $k$, it suffices to show that $\bra\psi\Pi_{\mathcal S}\ket\psi\le Q_k$ for every group $\mathcal S$ of commuting signed Pauli strings with $k$ independent generators and $-I\notin\mathcal S$, with $\Pi_{\mathcal S}$ defined as in Sec.~\ref{lem:code}.

We proceed by induction on $n$. For $n=1$, either $k=0$ and $\Pi_\mathcal S=I$ and $\bra\psi\Pi_{\mathcal S}\ket\psi\le Q_k$ trivially, or $k=1$ and $\bra\psi\Pi_\mathcal S\ket\psi=\frac12(1\pm r_P)\le p_1$ for some Pauli $P$. For $n>1$, write $\ket\psi=\ket{\psi'}\otimes\ket{a_n}$. Restricting each element of $\mathcal S$ to the last qubit, up to phases, defines a group homomorphism into the single-qubit Pauli group modulo phases; its image has $2^s$ elements, with $s\in\{0,1,2\}$. The kernel $K$ of this homomorphism consists of the elements of $\mathcal S$ that act as the identity on the last qubit; it has $k-s$ independent generators, and we write $\Pi_K=\Pi_0\otimes I$, where $\Pi_0$ is the projector of $K$ restricted to the first $n-1$ qubits. 

If $s=0$, then $\mathcal S=K$ and the induction hypothesis gives $\bra\psi\Pi_{\mathcal S}\ket\psi = \bra{\psi'}\Pi_0\ket{\psi'}\le Q_k$.
If $s=1$, choose $g=Q'\otimes A\in\mathcal S\setminus K$ with a single-qubit Pauli $A\ne I$. Then $\Pi_\mathcal S=\frac12(I+g)(\Pi_0\otimes I)$. Since $Q'$ commutes with $\Pi_0$, $|\bra{\psi'}Q'\Pi_0\ket{\psi'}|=|\bra{\psi'}\Pi_0Q'\Pi_0\ket{\psi'}|\le\bra{\psi'}\Pi_0\ket{\psi'}$. Therefore $\bra\psi\Pi_\mathcal S\ket\psi\le\frac12(1+|\bra{a_n}A\ket{a_n}|)\bra{\psi'}\Pi_0\ket{\psi'}\le p_n\,Q'_{k-1}\le Q_k$, where $Q'_{k-1}$ is the product of the $k-1$ largest numbers $p_i$ among the first $n-1$ qubits.

If $s=2$, choose $g_1=A'\otimes X$ and $g_2=B'\otimes Z$ in $\mathcal S$. Since $g_1$ and $g_2$ commute while $X$ and $Z$ anticommute, $A'$ and $B'$ anticommute. Together with the Hermitian operator $C'=-iA'B'$, they act on the range of $\Pi_0$ as a triple of pairwise anticommuting Hermitian operators that square to the identity. Expanding $\Pi_\mathcal S=\frac14(I+g_1)(I+g_2)(\Pi_0\otimes I)$ gives
$
\bra\psi\Pi_\mathcal S \ket\psi=\frac{\bra{\psi'}\Pi_0\ket{\psi'}}4\bigl[1+\bar xx_n+\bar yy_n+\bar zz_n\bigr],
$ where $(x_n,y_n,z_n)$ is the Bloch vector of $\ket{a_n}$ and $(\bar x,\bar y,\bar z)$ are the expectation values of $A'$, $C'$, $B'$ in the normalized state $\Pi_0\ket{\psi'}/\|\Pi_0\ket{\psi'}\|$, up to signs. For pairwise anticommuting Hermitian involutions the vector of expectation values has Euclidean norm at most one, thus $\bra\psi\Pi_\mathcal S \ket\psi \le\frac12\bra{\psi'}\Pi_0\ket{\psi'}\le\frac12Q_{k-2}<Q_{k-2}\,p_{(k-1)}p_{(k)}=Q_k$, the last inequality following from $p_i>1/\sqrt2$ for every $i$. This completes the proof of Eq.~\eqref{eq:productprofile}.

\subsection{Exact costs of $\ket T^{\otimes n}$} The state $\ket T=T\ket+$ has Bloch vector $(1/\sqrt2,1/\sqrt2,0)$, so $p=(1+1/\sqrt2)/2=\cos^2(\pi/8)$, attained by the stabilizer state $\ket+$. 
If $F\le p^n$, the state $\ket+^{\otimes n}$ alone suffices to approximate $\ket T ^{\otimes n}$ and thus both $\Tav$ and $\Twc$ are zero. Take now $F> p^n$.
By Sec.~\ref{prop:product}, a state of nullity $\nu\le n$ has fidelity at most $p^{n-\nu}$ with $\ket T^{\otimes n}$. 

For the worst case $\Twc$, a run $z$ that reaches fidelity $F$ therefore has a $T$ count $t$ that satisfies $p^{n-t} \ge F$, i.e. $t\ge n-\ln F/\ln p$, and since $t$ is an integer, $t\ge n-\lfloor\ln F/\ln p\rfloor$; with Eq.~\eqref{eq:unraveling} and the proof of Eq.~\eqref{eq:wc}, this bounds $\Twc$ from below. The bound is attained exactly, as shown by the following explicit construction. Prepare $\lfloor\ln F/\ln p\rfloor$ qubits in the state $\ket+$ and the other $n-\lfloor\ln F/\ln p\rfloor$ qubits in the state $\ket T$, each with one $T$ gate: the state reaches fidelity $p^{\lfloor\ln F/\ln p\rfloor}\ge F$ with $\Twc(T^{\otimes n},F)=n-\Bigl\lfloor\frac{\ln F}{\ln p}\Bigr\rfloor$ $T$-gates in every run.

For the average case $\Tav$, the convex function $t\mapsto p^{n-t}$ lies below its chord $p^n+(1-p^n)t/n$ on $0\le t\le n$, and for $t>n$ the chord exceeds one, which bounds every fidelity; averaging over runs gives $F \le p^n + (1-p^n)\Tav/n$, i.e. $\Tav\ge n(F-p^n)/(1-p^n)$. This bound is also attained by an explicit construction: prepare $\ket T^{\otimes n}$ with probability $\lambda=(F-p^n)/(1-p^n)$ and $\ket+^{\otimes n}$ otherwise. The output state reaches average fidelity $\lambda+(1-\lambda)p^n=F$ with average $T$ count $\Tav(T^{\otimes n},F)=n\,\frac{F-p^n}{1-p^n}$. These expressions give Eq.~\eqref{eq:Tcost}.

\subsection{SRE bounds for $\ket T^{\otimes n}$}\label{app:T_SREbounds}
The Pauli spectrum of $\ket T$ is $r_I=1$, $r_X=r_Y=1/\sqrt2$, $r_Z=0$, thus $(\alpha-1)M_\alpha(T)=1-\log(1+2^{1-\alpha})$.
The worst-case bound for $\ket T^{\otimes n}$ can be maximized exactly: by additivity, $\Twc_\alpha(T^{\otimes n}, F) =  n[1-\log(1+2^{1-\alpha})]+2\alpha\log F$, that is concave in $\alpha$, and its derivative vanishes at $2^{1-\alpha}=-2\log F/(n+2\log F)$. By concavity, this stationary point is the global maximum: 
$\alpha_*^{\mathrm{wc}}=\log[-(n+2\log F)/\log F] = \Theta(\log n)$ at fixed $F$, which exceeds one for $F>2^{-n/4}$. In this range, evaluating the bound at the optimal order gives
\begin{equation}
\Twc_{\mathrm{opt}}(T^{\otimes n},F)=n+n\log\Bigl(1+\frac{2\log F}n\Bigr)+2\log F\,\log\frac{n+2\log F}{-\log F},\qquad 2^{-n/4}<F<1.
\label{eq:Texactopt}
\end{equation}
For $F\le2^{-n/4}$ the derivative is negative for all $\alpha>1$ and no order gives a positive bound. Notice that the exact cost is zero as well for $F \le p^n$.

At fixed fidelity, Eq.~\eqref{eq:Texactopt} reads
$\Twc_{\mathrm{opt}}(T^{\otimes n},F)=n-\Theta(\log n)$, against the exact cost $ \Twc(T^{\otimes n},F)=n-O(1)$.
At fixed $\alpha$, instead, the bound is $\Twc_\alpha(T^{\otimes n},F) = c_\alpha n+2\alpha\log F$ with $c_\alpha=1-\log(1+2^{1-\alpha})<1$, which accounts for only a fraction $c_\alpha$ of the cost.

Unlike the worst case, the average lower bound has no closed-form maximizer; we therefore locate the optimum asymptotically, at fixed $0<F<1$. Write $K=(\alpha-1)M_\alpha(T^{\otimes n})=n[1-\epsilon(\alpha)]$, with $\epsilon(\alpha)=\log(1+2^{1-\alpha})$, and $b=2^{-K/(2\alpha)}$. Since $\Tav_\alpha=K[F-(1-F)b/(1-b)]$, the loss relative to $Fn$ is
\begin{equation}
Fn-\Tav_\alpha(T^{\otimes n},F)=Fn\,\epsilon(\alpha)+(1-F)\frac{Kb}{1-b},
\end{equation}
a sum of two nonnegative terms. Let $\alpha_0=\sqrt{n/2}$. For large $n$, the proof of Eq.~\eqref{eq:Tavuniform} below shows that the loss at $\alpha_0$ is at most $3n2^{-\alpha_0}$. For $\alpha\le\alpha_0$, the first term is at least $2Fn2^{-\alpha}$. For $\alpha\ge\alpha_0\ge3$, we have $n\ge K\ge n[1-\log(5/4)]>n/2$, so $b\ge2^{-n/(2\alpha)}=2^{-\alpha_0^2/\alpha}$ and the second term is at least $(1-F)(n/2)2^{-\alpha_0^2/\alpha}$.
Hence, for large $n$, the loss exceeds $3n2^{-\alpha_0}$ unless $\alpha \in[\alpha_0-\log\frac3{2F},\alpha_0+2\log\frac6{1-F}]$, and every maximizer of $\Tav_\alpha$ lies in this interval. There, writing $\alpha=\alpha_0+t$, one has $\epsilon(\alpha)=(2/\ln2)2^{-\alpha}[1+o(1)]$ and $b=2^{-\alpha_0+t}[1+o(1)]$ uniformly,
so that the loss equals $n2^{-\alpha_0}[\frac{2F}{\ln2}2^{-t}+(1-F)2^t][1+o(1)]$. The bracket is strictly convex in $t$, with minimum $2\sqrt{2F(1-F)/\ln2}$ at $t=\frac12\log\frac{2F}{(1-F)\ln2}$. Therefore $\alpha_*^{\mathrm{av}}=\sqrt{n/2}+\frac12\log\frac{2F}{(1-F)\ln2}+o(1)$, that is, $\alpha_*^{\mathrm{av}}=\Theta(\sqrt n)$, and, asymptotically and at fixed fidelity
\begin{equation}
\Tav_{\mathrm{opt}}(T^{\otimes n},F)=Fn-n2^{-\sqrt{n/2}+O(1)},
\end{equation}
which differs from the exact average cost of Eq.~\eqref{eq:Tcost}, $Fn-O(np^n)$, by a vanishing amount.

\emph{Average bound valid for all fidelities.}--- The order $\alpha_0 = \sqrt{n/2}$ does not depend on $F$, and it differs from $\alpha_*^{\mathrm{av}}$ only by $O(1)$. Thus, for every $n$ and every $0<F\le1$, evaluating Eq.~\eqref{eq:av} at $\alpha_0$, we have
\begin{equation}
\Tav(T^{\otimes n},F)\ge Fn-3n\,2^{-\sqrt{n/2}}.
\label{eq:Tavuniform}
\end{equation}
If $n\le5$, the right-hand side is not positive. For $n\ge6$, write $K=(\alpha_0-1)M_{\alpha_0}=n(1-\epsilon)$ with $\epsilon=\log(1+2^{1-\alpha_0})\le(2/\ln2)\,2^{-\alpha_0}$, and $b=2^{-K/(2\alpha_0)}=2^{-\alpha_0}2^{\alpha_0\epsilon}$, using $n/(2\alpha_0)=\alpha_0$. The average bound $K(F-b)/(1-b)$ of Eq.~\eqref{eq:av} and the right-hand side of Eq.~\eqref{eq:Tavuniform} are both affine in $F$, so it suffices to compare them at $F=1$ and at $F_*=3\cdot2^{-\alpha_0}<1$, where the right-hand side vanishes. At $F=1$, $K\ge n-(2/\ln2)\,n\,2^{-\alpha_0}>n-3n\,2^{-\alpha_0}$. At $F_*$, the average bound is nonnegative because $b\le F_*$, that is, $\alpha_0\epsilon\le\log3$, which holds since $\alpha_0\epsilon\le(2/\ln2)\,\alpha_02^{-\alpha_0}\le2/(e\ln^22)<\log3$. This proves Eq.~\eqref{eq:Tavuniform}, which is $Fn-o(1)$ uniformly in $F$.

\section{Multi-controlled phase state}\label{app:phase}
This section studies a state whose $T$ count is fragile under small infidelities. The $n$-qubit state $\ket{\chi_n}$ is obtained by applying to $\ket+^{\otimes n}$ a $Z$ gate on the $n$th qubit, controlled by the other $n-1$ qubits~\cite{gosset2025toffoli},
\begin{equation}
\ket{\chi_n}=C^{n-1}Z\ket+^{\otimes n}=\ket+^{\otimes n}-2^{1-n/2}\ket{1^n}.
\label{eq:chi}
\end{equation}
The gate only flips the sign of the amplitude of $\ket{1^n}$, so that $\ket{\chi_n}$ differs from $\ket+^{\otimes n}$ in a single amplitude. The stabilizer state $\ket+^{\otimes n}$ has fidelity $|\braket{+^n}{\chi_n}|^2=(1-2^{1-n})^2$ with $\ket{\chi_n}$, hence $\Twc(\chi_n,F)=\Tav(\chi_n,F)=0$ for $F\le(1-2^{1-n})^2$, and in particular for $F<1-2^{2-n}$. Thus, although exact preparation requires at least $n$ $T$-gates~\cite{beverland2020lower}, since its nullity is $n$ for $n\ge3$, $\ket{\chi_n}$ is free to prepare at any fixed $F<1$ for sufficiently large $n$. At large fidelity $F\ge1-2^{-n}$, we show that orders $\alpha$ of size $n2^n$ give the linear bounds in Table~\ref{tab:overview}.
Together with an exact preparation with $4(n-2)$ $T$-gates, these bounds also give, as $F\to1$,
\begin{equation}
\max_n\Twc(\chi_n,F)=\Theta\Bigl(\log\frac1{1-F}\Bigr),
\label{eq:phasecost}
\end{equation}
and the same scaling for $\Tav$: at fixed $F$, the cost grows linearly with $n$ up to $n\simeq\log[1/(1-F)]$ and vanishes for $n\ge\log[4/(1-F)]$.

\emph{Pauli spectrum.}---
Let $D=2^n$ and $w=1^n$. The amplitudes of $\ket{\chi_n}$ in the computational basis are $D^{-1/2}(1-2\delta_{x,w})$. For $a,b\in\{0,1\}^n$ we consider the operators $X^aZ^b=\prod_iX_i^{a_i}\prod_iZ_i^{b_i}$, which act as $X^aZ^b\ket x=(-1)^{b\cdot x}\ket{x\oplus a}$; all the Pauli strings, including those with factors $Y=iXZ$, are $i^{a\cdot b}X^aZ^b$ and have the same expectation values up to a phase.

For $a=0$, $\bra{\chi_n}Z^b\ket{\chi_n}=\delta_{b,0}$. For $a\ne0$, a calculation shows
\begin{equation}
\bra{\chi_n}X^aZ^b\ket{\chi_n}=\delta_{b,0}-\frac2D\bigl[(-1)^{b\cdot w}+(-1)^{b\cdot(w\oplus a)}\bigr].
\end{equation}
Consequently, the nonzero magnitudes of the Pauli spectrum are $1$ (the identity, $a=b=0$), $1-4/D$ (for the $D-1$ strings with $a\ne0$, $b=0$), and $4/D$ (for the $(D-1)(D/2-1)$ strings with $a\ne0$, $b\ne0$, and $a\cdot b$ even), and
\begin{equation}
2^{-(\alpha-1)M_\alpha(\chi_n)}={}\frac 1D \biggl[1+(D-1)\Bigl(1-\frac4D\Bigr)^{2\alpha}
+(D-1)\Bigl(\frac D2-1\Bigr)\Bigl(\frac4D\Bigr)^{2\alpha}\biggr].
\label{eq:chimoment}
\end{equation}
For $n\ge3$, $1-4/D<1$ and $4/D<1$, so the identity is the only string of unit magnitude and $\nu(\chi_n)=n$.

\emph{Fixed and growing orders.}---
At fixed $\alpha>1$, $(1-4/D)^{2\alpha}=1-8\alpha/D+O(D^{-2})$ and the last term in the bracket is $O(D^{2-2\alpha})$, so that $(\alpha-1)M_\alpha(\chi_n)=8\alpha/(D\ln2)\,[1+o(1)]$.
Neither bound exceeds $(\alpha-1)M_\alpha$, so both are exponentially small at a fixed order and every fidelity; for $F\ge1-2^{-n}$, they lie between $6\alpha/(D\ln2)$ and $8\alpha/(D\ln2)$, up to factors $1+o(1)$, hence $\Theta(2^{-n})$, as listed in Table~\ref{tab:overview}.
Keeping only the second term in the bracket of Eq.~\eqref{eq:chimoment} gives, for every $\alpha>1$, $(\alpha-1)M_\alpha(\chi_n)\le-\log(1-1/D)-2\alpha\log(1-4/D)$, so that a value of order $n$ requires $\alpha=\Omega(nD)$.

\emph{Optimal orders.}--- The three-level spectrum also gives the optimum over $\alpha$, which confirms that the useful orders are of size $nD$. Write $D\,2^{-(\alpha-1)M_\alpha}=1+w_\alpha+v_\alpha$ from Eq.~\eqref{eq:chimoment}, with $w_\alpha=(D-1)(1-4/D)^{2\alpha}$ and $v_\alpha=(D-1)(\frac D2-1)(\frac4D)^{2\alpha}$, and let $L=\ln[1/(1-4/D)]$ and $\theta=\ln(1/F)/L$. 
Since $v_\alpha\ge0$, dropping it can only increase the right-hand side of Eq.~\eqref{eq:wc}. The resulting function of $\alpha$ is concave, with derivative $(2L/\ln2)\,w_\alpha/(1+w_\alpha)+2\log F$. For $F\le1-4/D$, this derivative is negative at every order; no order gives a positive bound there, because $\ket+^{\otimes n}$ already reaches the fidelity $(1-2/D)^2>1-4/D$. For $F>1-4/D$, the derivative vanishes at a finite order, which gives
\begin{equation}
\alpha_*^{\mathrm{wc}} \simeq \frac1{2L}\ln\frac{(D-1)(1-\theta)}\theta,\qquad \Twc_{\mathrm{opt}}(\chi_n,F) \le n-\theta\log(D-1)-h_2(\theta),
\label{eq:phaseopt}
\end{equation}
where $h_2(\theta)=-\theta\log\theta-(1-\theta)\log(1-\theta)$ is the binary entropy, and the inequality is tight up to exponentially small corrections.
Since $1/(2L)=(D/8)[1+O(1/D)]$, if $\theta$ stays bounded away from 0 and 1 as $n$ grows, for example at $F=1-2^{-n}$ as in Table~\ref{tab:overview}, then $\alpha_*^{\mathrm{wc}}=\frac{nD\ln2}8\,[1+O(1/n)]$. At these orders the average lower bound differs from the worst-case one by $O(n/D)$, so that $\alpha_*^{\mathrm{av}}=\alpha_*^{\mathrm{wc}}[1+o(1)]$. Moreover, since $1-b_\alpha\le(\alpha-1)M_\alpha\ln2/(2\alpha)$, Eq.~\eqref{eq:av} gives $\Tav_\alpha\le(\alpha-1)M_\alpha-2\alpha(1-F)/\ln2$, so the same steps bound $\Tav_{\mathrm{opt}}(\chi_n,F)$ by the right-hand side of Eq.~\eqref{eq:phaseopt}, with $\theta$ replaced by $(1-F)/L$.

\subsection{Bounds at exponentially high fidelity}\label{prop:phase}
We now evaluate both bounds at the $F$-independent order $\alpha=nD\ln2/8$, the leading term of $\alpha_*^{\mathrm{wc}}$ at $F=1-1/D$. Take $n\ge4$.
At this order, $(1-4/D)^{2\alpha}\le e^{-8\alpha/D}=1/D$, so that $w_\alpha \le 1-1/D$. Also, since $4/D\le1/4$ and $2\alpha\ge11$, $v_\alpha \le \frac{D^2}2(4/D)^{2\alpha}<1/D$. Hence $2^{-(\alpha-1)M_\alpha}<2/D$, that is, $(\alpha-1)M_\alpha>n-1$. For the worst case, Eq.~\eqref{eq:wc} therefore gives $\Twc\ge n-1+2\alpha\log(F)$.
For the average, $b_\alpha<2^{-(n-1)/(2\alpha)}=e^{-z}$ with $z \coloneqq 4(n-1)/(nD)$. Since $1-e^{-z}\ge z(1-z/2)$ and $z/2\le2/D$, $1-b_\alpha>4(n-1)(1-2/D)/(nD)$, and Eq.~\eqref{eq:av} gives $\Tav\ge(n-1)[1-(1-F)/(1-b_\alpha)]\ge n-1-nD(1-F)/(4-8/D)$, which is trivial when negative.
Hence, for all $0<F\le1$:
\begin{equation}
\Twc(\chi_n,F)\ge n-1+\frac{nD\ln2}4\log F,\qquad \Tav(\chi_n,F)\ge n-1-\frac{nD(1-F)}{4-8/D}.
\label{eq:phaseuniform}
\end{equation}
For $F\ge1-1/D$, since $-\log(1-y)\le y/[(1-y)\ln2]$, the worst-case penalty satisfies $2\alpha\log(1/F)\le\frac{2\alpha}{(D-1)\ln2}=\frac n{4(1-1/D)}\le\frac{4n}{15}$, so that $\Twc\ge\frac{11}{15}n-1$. 
In the same regime $F\ge1-1/D$, $D(1-F)\le1$ and $4-8/D\ge7/2$ give the average bound $\Tav\ge\frac57n-1$.
Both bounds of Eq.~\eqref{eq:phaseuniform} equal $n-1-n\theta$ up to $O(n/D)$, e.g. $\frac34n-O(1)$ at $F=1-2^{-n}$ as in Table~\ref{tab:overview}, and thus fall short of Eq.~\eqref{eq:phaseopt} by about $1-h_2(\theta)\le1$.

\emph{Preparation upper bound.}--- An explicit exact preparation shows that $\Twc(\chi_n,F)$ and $\Tav(\chi_n,F)$ are at most $4(n-2)$ for every $F$. Starting from $\ket+^{\otimes n}$, a ladder of $n-2$ temporary logical-AND gates~\cite{gidney2018halving} computes the AND of the first $n-1$ qubits into the last of $n-2$ ancillas: the first gate writes $x_1x_2$ into an ancilla, and each subsequent gate writes the AND of the previous ancilla and the next qubit into a new one. A $CZ$ gate between the last ancilla and the $n$th qubit then applies the phase $(-1)^{x_1x_2\cdots x_n}$ to each $\ket x$. Finally, the ancillas are uncomputed in reverse order. Each logical-AND gate uses four $T$-gates, while its uncomputation uses none. Every run thus uses $4(n-2)$ $T$-gates.

\emph{Cost at fixed fidelity.}--- Combining the bounds of Eq.~\eqref{eq:phaseuniform} with this preparation gives Eq.~\eqref{eq:phasecost}. Fix $15/16\le F<1$. For every $4\le n\le\log[1/(1-F)]$, we have $1-F\le1/D$, so that $\Twc(\chi_n,F)\ge\frac{11}{15}n-1$ and $\Tav(\chi_n,F)\ge\frac57n-1$: the cost grows linearly with $n$, and at $n=\lfloor\log[1/(1-F)]\rfloor$ it is $\Omega(\log[1/(1-F)])$. Conversely, $(1-2/D)^2\ge1-4/D\ge F$ whenever $n\ge\log[4/(1-F)]$, so that only sizes $n<\log[4/(1-F)]$ require $T$-gates, at most $4(n-2)<4\log[1/(1-F)]$ of them. Hence $\max_n\Twc(\chi_n,F)=\Theta(\log[1/(1-F)])$, and the same holds for $\Tav$.

\section{Dicke states at half filling}\label{app:dicke}
This section treats the Dicke state $\ket{D_r^n}$ of Eq.~\eqref{eq:dicke}, the uniform superposition of the $n$-bit strings with Hamming weight $r$. Section~\ref{lem:dickeexp} gives its Pauli expectation values for every $r$; the rest of the section treats half filling, $r=n/2$, and \SM{}~\ref{app:filling} treats $r=\lfloor\kappa n\rfloor$ with fixed $0<\kappa<1/2$.

\subsection{Pauli expectation values}\label{lem:dickeexp}
Pauli expectation values of Dicke states are expressed through Krawtchouk polynomials.
For integer length $\ell\ge0$ and $0\le s,c\le \ell$, the Krawtchouk polynomial $K_s(c;\ell)$ is the coefficient of $z^s$ in $(1-z)^c(1+z)^{\ell-c}$:
\begin{equation}
K_s(c;\ell)=\sum_{k=0}^s(-1)^k\binom ck\binom{\ell-c}{s-k},
\label{eq:kraw}
\end{equation}
with binomial coefficients outside their range set to zero. 
We use two standard properties~\cite{macwilliams1977theory}: (a) reciprocity, $\binom\ell cK_s(c;\ell)=\binom\ell sK_c(s;\ell)$; and (b) $K_s(c;\ell)/\binom\ell s=\mathbb E[(-1)^W]$, where $W$ is the number of elements of a uniformly random $s$-subset of $\{1,\dots,\ell\}$ that lie in a fixed $c$-subset.

Since $\ket {D_r^n}$ is permutation-symmetric, its expectation value of a Pauli string $P$ depends solely on the numbers of specific single-qubit Paulis contained in $P$, rather than on their positions.
Let $P$ be a Pauli string with $a$ factors $X$, $b$ factors $Y$, and $c$ factors $Z$. Then $\bra{D_r^n}P\ket{D_r^n}=0$ unless $a+b=2j$ is even, in which case~\cite{kwan2026magic}
\begin{equation}
\bra{D_r^n}P\ket{D_r^n}=i^b\,\frac{K_j(b;2j)\,K_{r-j}(c;n-2j)}{\binom nr}.
\label{eq:dickeclass}
\end{equation}
Indeed, $P$ maps a string of weight $r$ to a string of weight $r$ exactly when that string has $j$ ones on the $2j$ positions of the factors $X$ and $Y$, which produce a bit-flip; the two Krawtchouk factors count, with their signs, the placements of these $j$ ones and of the remaining $r-j$.
A class of Pauli strings labeled by $(a,b,c) = (2j-b,b,c)$ contains $\binom n{2j}\binom{2j}b\binom{n-2j}c$ strings.

\subsection{Pauli spectrum and nullity}\label{lem:central}
From now on, we set $n$ even. For even $\ell$, we define the central factors $\zeta_\ell(c)\coloneqq K_{\ell/2}(c;\ell)/\binom\ell{\ell/2}$, $0\le c\le\ell$. By reciprocity, $\zeta_\ell(c)=K_c(\ell/2;\ell)/\binom\ell c$, and $K_c(\ell/2;\ell)$ is the coefficient of $z^c$ in $(1-z)^{\ell/2}(1+z)^{\ell/2}=(1-z^2)^{\ell/2}$. Hence $\zeta_\ell(c)=0$ for odd $c$ and $\zeta_\ell(2q)=(-1)^q\binom{\ell/2}q/\binom\ell{2q}$ for $0\le q\le\ell/2$. The magnitudes of the central factors satisfy $|\zeta_\ell(0)|=|\zeta_\ell(\ell)|=1$ and, since $|\zeta_\ell(2q+2)|/|\zeta_\ell(2q)|=(2q+1)/(\ell-2q-1)$ is smaller than one exactly when $q<(\ell-2)/4$, they decrease toward $c=\ell/2$ and increase beyond it, so that $|\zeta_\ell(c)|\le|\zeta_\ell(2)|=1/(\ell-1)$ for $0<c<\ell$ and $\ell\ge4$.

At half filling, $r=n/2$ and $r-j=(n-2j)/2$, so both Krawtchouk factors in Eq.~\eqref{eq:dickeclass} have degree equal to half their length, and the expectation value has magnitude
\begin{equation}
|\bra{D_{n/2}^n}P\ket{D_{n/2}^n}|=p_j\,|\zeta_{2j}(b)|\,|\zeta_{n-2j}(c)|,\qquad p_j\coloneqq\binom{2j}j\binom{n-2j}{n/2-j}\Big/\binom n{n/2}.
\label{eq:halfspectrum}
\end{equation}
The number $p_j$ is the probability that a uniformly random string of weight $n/2$ has exactly $j$ ones on $2j$ fixed positions. It satisfies $p_0=p_{n/2}=1$, $p_j=p_{n/2-j}$, and the ratio of consecutive values is $p_{j+1}/p_j=(2j+1)(n-2j)/[2(j+1)(n-2j-1)]$, 
which is smaller than one exactly when $j<(n-2)/4$. Thus $p_j$ decreases toward $j=n/4$ and increases symmetrically beyond it, and the largest value with $0<j<n/2$ is $p_1=n/[2(n-1)]$.

From Eq.~\eqref{eq:halfspectrum}, a string has unit magnitude only if $p_j=1$ and $|\zeta_{2j}(b)|=|\zeta_{n-2j}(c)|=1$. Since $p_j\le p_1<1$ for $0<j<n/2$ and $|\zeta_\ell(c)|<1$ for $0<c<\ell$, this leaves $j\in\{0,n/2\}$, $b\in\{0,2j\}$ and $c\in\{0,n-2j\}$: only the identity, $X^{\otimes n}$, $Y^{\otimes n}$ and $Z^{\otimes n}$, with $\bra{D_{n/2}^n}X^{\otimes n}\ket{D_{n/2}^n}=\bra{D_{n/2}^n}Y^{\otimes n}\ket{D_{n/2}^n}=1$ and $\bra{D_{n/2}^n}Z^{\otimes n}\ket{D_{n/2}^n}=(-1)^{n/2}$, so that $\nu(D_{n/2}^n)=n-2$~\cite{kwan2026magic}.

All other expectation values are smaller, and Eq.~\eqref{eq:halfspectrum} bounds those of class $j$ by $p_j$. Reparametrizing the index $j$ with $u$ as $j=n(1+u)/4$, the bounds $4^ke^{-1/(6k)}/\sqrt{\pi k}<\binom{2k}k<4^k/\sqrt{\pi k}$ for $k\ge1$, which follow from Stirling's formula with Robbins' remainder~\cite{robbins1955remark}, give, for $0<j<n/2$,
\begin{equation}
p_j<\frac{p_*\,e^{1/(3n)}}{\sqrt{1-u^2}},\qquad p_*\coloneqq\sqrt{\frac8{\pi n}}.
\label{eq:pjbound}
\end{equation}
The bound is sharp near the minimum of $p_j$: for $j=n/4+O(\sqrt n)$, Stirling's formula gives $p_j=p_*[1+O(1/n)]$.

\subsection{Moment identity}\label{sub:momentbound}
For even $\ell$, let $\mathcal D_\ell(\alpha)\coloneqq\sum_{c=0}^\ell\binom\ell c|\zeta_\ell(c)|^{2\alpha}$. Raising Eq.~\eqref{eq:halfspectrum} to the power $2\alpha$ and summing over the classes of Sec.~\ref{lem:dickeexp} gives the exact identity
\begin{equation}
2^{-(\alpha-1)M_\alpha(D_{n/2}^n)}=2^{-n}\sum_P|r_P|^{2\alpha}=2^{-n}\sum_{j=0}^{n/2}\binom n{2j}p_j^{2\alpha}\,\mathcal D_{2j}(\alpha)\,\mathcal D_{n-2j}(\alpha).
\label{eq:halfidentity}
\end{equation}

Next, we show that for every even $\ell$ and every $\alpha\ge2$, $1\le\mathcal D_\ell(\alpha)\le3$.
The term $c=0$ gives the lower bound $\mathcal D_\ell\ge1$. For the upper bound: $\mathcal D_0=1$, $\mathcal D_2=2$, while for $\ell\ge4$, odd $c$ contribute nothing and the endpoints $c\in\{0,\ell\}$ contribute two. For each of the $\ell/2-1$ interior even values $c=2q$, Vandermonde's identity gives $\binom\ell{2q}\ge\binom{\ell/2}q^2$, hence $\binom\ell{2q}\zeta_\ell(2q)^2\le1$ and, since $|\zeta_\ell(2q)|\le1/(\ell-1)$, $\binom\ell{2q}|\zeta_\ell(2q)|^{2\alpha}\le(\ell-1)^{2-2\alpha}\le(\ell-1)^{-2}$. Therefore $\mathcal D_\ell(\alpha)\le2+(\ell/2-1)/(\ell-1)^2<3$. Thus, for $\alpha\ge2$,
\begin{equation}
2^{-n}\sum_{j=0}^{n/2}\binom n{2j}p_j^{2\alpha}\le 2^{-(\alpha-1)M_\alpha(D_{n/2}^n)}\le9\cdot2^{-n}\sum_{j=0}^{n/2}\binom n{2j}p_j^{2\alpha}.
\label{eq:halfidentitybound}
\end{equation}
The weight $2^{-n}\binom n{2j}$ is the probability that a uniformly random Pauli string has $2j$ factors $X$ or $Y$: it concentrates on the bulk $j=n/4+O(\sqrt n)$, where $p_j\simeq p_*$, and is exponentially small in the tails, where $j$ differs from $n/4$ by order $n$ and $p_j$ grows up to one at the four exact stabilizers. The bulk therefore contributes of order $p_*^{2\alpha}=2^{-\alpha\log(\pi n/8)}$ to the moment, and the stabilizers $4\cdot2^{-n}$, while the rest of the tails never dominates: there, $p_j$ is too small to compete with the stabilizers, and the weight too small to compete with the bulk. For $\alpha$ below about $n/\log(\pi n/8)$ the bulk dominates, so that $(\alpha-1)M_\alpha\simeq\alpha\log(\pi n/8)$; above it the stabilizers dominate, and $(\alpha-1)M_\alpha$ saturates at the nullity $n-2$. The following subsections make this precise.

\subsection{Stabilizer fidelity}\label{sub:stabfid}
We now show that the stabilizer fidelity of $\ket{D_{n/2}^n}$ is asymptotically $p_*$: an explicit stabilizer state gives the lower bound, and the moment at a growing order gives a matching upper bound.

\emph{Lower bound.}--- 
The state $\ket E=[\ket+^{\otimes n}+(-1)^{n/2}\ket-^{\otimes n}]/\sqrt2$ is the uniform superposition of all $2^{n-1}$ strings whose weight has the parity of $n/2$, since $\ket+^{\otimes n}\pm\ket-^{\otimes n}=2^{-n/2}\sum_x[1\pm(-1)^{|x|}]\ket x$. It is stabilized by $X_iX_{i+1}$ for $1\le i<n$ and by $(-1)^{n/2}Z^{\otimes n}$, thus it is a stabilizer state. All strings of weight ${n/2}$ lie in its support, hence $\braket E{D_{n/2}^n}=\binom n{n/2}^{1/2}2^{-(n-1)/2}$ and
\begin{equation}
\Fstab(D_{n/2}^n)\ge F_E\coloneqq|\braket E{D_{n/2}^n}|^2=\frac2{2^n}\binom n{n/2}=p_*\,[1+O(1/n)].
\label{eq:parityoverlap}
\end{equation}

For later use, we write $s_n\coloneqq-\log F_E=\log[2^{n-1}/\binom n{n/2}]$; the bounds on $\binom{2k}k$ give $\frac12\log(\pi n/8)<s_n<\frac12\log(\pi n/8)+\frac{\log e}{3n}$.

\emph{Upper bound.}--- By Sec.~\ref{lem:overlap} with $t=0$, $\Fstab\le2^{-(\alpha-1)M_\alpha/(2\alpha)}$ for every $\alpha>1$, and hence $\Fstab\le\bigl[9\cdot2^{-n}\sum_{j=0}^{n/2}\binom n{2j}p_j^{2\alpha}\bigr]^{1/(2\alpha)}$ for $\alpha\ge2$, by Eq.~\eqref{eq:halfidentitybound}. We choose $\alpha_n=n/(\log n)^2$, which is at least $2$ for large $n$. Fix $0<\delta<1/2$. The values $\delta n/2\le j\le(1-\delta)n/2$ have $|u|\le1-2\delta$, so that $1-u^2\ge4\delta(1-\delta)$ and $(1-u^2)^{-\alpha}\le\exp\{\alpha u^2/[4\delta(1-\delta)]\}$. With Eq.~\eqref{eq:pjbound} and Hoeffding's inequality~\cite{hoeffding1963probability}, $2^{-n}\binom n{2j}\le e^{-nu^2/2}$, the contribution of each such $j$ to the sum is therefore at most
\begin{equation}
p_*^{2\alpha}e^{2\alpha/(3n)}\exp\Bigl\{u^2\Bigl[\frac\alpha{4\delta(1-\delta)}-\frac n2\Bigr]\Bigr\}\le p_*^{2\alpha}e^{2\alpha/(3n)},
\label{eq:bulk_bound}
\end{equation}
where the inequality holds for $\alpha\le2\delta(1-\delta)n$, hence for $\alpha_n$ at large $n$. The tails $j<\delta n/2$ and $j>(1-\delta)n/2$ have $p_j\le1$, so they contribute at most their total weight. By the binomial tail bound $2^{-n}\sum_{k\le\gamma n}\binom nk\le2^{-n[1-h_2(\gamma)]}$ for $\gamma\le1/2$, where $h_2$ is the binary entropy, applied at $\gamma=\delta$ to both tails, this weight is at most $2\cdot2^{-n[1-h_2(\delta)]}$, hence at most $p_*^{2\alpha_n}=2^{-\alpha_n\log(\pi n/8)}=2^{-o(n)}$ for large $n$. The range $\delta n/2\le j\le(1-\delta)n/2$ contains at most $n/2+1$ values of $j$, and the tails add at most one more term of the same size, so the sum is at most $(n/2+2)\,p_*^{2\alpha_n}e^{2\alpha_n/(3n)}$, and therefore
\begin{equation}
\Fstab(D_{n/2}^n)\le p_*\bigl[9(n/2+2)\bigr]^{1/(2\alpha_n)}e^{1/(3n)}=p_*\Bigl[1+O\Bigl(\frac{(\log n)^3}n\Bigr)\Bigr].
\end{equation}
Together with Eq.~\eqref{eq:parityoverlap}, this proves
\begin{equation}
\Fstab(D_{n/2}^n)=\sqrt{\frac8{\pi n}}\,\Bigl[1+O\Bigl(\frac{(\log n)^3}n\Bigr)\Bigr].
\label{eq:dickefstab}
\end{equation}

\subsection{SREs at fixed and growing orders}
We now show that $(\alpha-1)M_\alpha(D_{n/2}^n)$ grows logarithmically in $n$ at every fixed order, and linearly at orders proportional to $n/\log n$.

\emph{Fixed orders.}--- Combining Eqs.~\eqref{eq:parityoverlap} and~\eqref{eq:Fstab_def} gives $(\alpha-1)M_\alpha(D_{n/2}^n)\le2\alpha s_n$, with $s_n$ as defined after Eq.~\eqref{eq:parityoverlap}, and the nullity gives $(\alpha-1)M_\alpha\le \nu =  n-2$. Hence
\begin{equation}
(\alpha-1)M_\alpha(D_{n/2}^n)\le\min\{2\alpha s_n,\,n-2\},
\label{eq:halfupper}
\end{equation}
which is $O(\log n)$ at every fixed $\alpha$. Conversely, Ref.~\cite{kwan2026magic} proves $M_2(D_{n/2}^n)=2\log(\pi n/8)-1+o(1)$. Since $(\alpha-1)M_\alpha$ does not decrease with $\alpha$ and $M_\alpha$ does not increase, $(\alpha-1)M_\alpha\ge\min\{\alpha-1,1\}\,M_2$, for all $\alpha>1$.
Hence $(\alpha-1)M_\alpha=\Theta(\log n)$ at every fixed $\alpha>1$, and at fixed $\alpha$ and $F$ both $T$-gate lower bounds, Eqs.~\eqref{eq:wc} and~\eqref{eq:av}, are $\Theta(\log n)$.

\emph{Growing orders.}---
At orders $\alpha_n=cn/\log n$, with $c>0$,
\begin{equation}
\lim_{n\to\infty}\frac{(\alpha_{ n}-1)M_{\alpha_{ n}}(D_{n/2}^n)}{n}=\min\{1,c\}.
\end{equation}
To show this, fix $0<\delta<1/2$.
As in the upper bound of Sec.~\ref{sub:stabfid}, we split the sum $2^{-n}\sum_j\binom n{2j}p_j^{2\alpha_n}$ into the range $\delta n/2\le j\le(1-\delta)n/2$ and the two tails outside it. Since $\alpha_n\le2\delta(1-\delta)n$ for large $n$, the bounds shown there apply: each of the at most $n/2+1$ values of $j$ in the range contributes at most $p_*^{2\alpha_n}e^{2\alpha_n/(3n)}$, and the tails contribute at most $2\cdot2^{-n[1-h_2(\delta)]}$. Thus, the sum is at most $(n/2+1)\,p_*^{2\alpha_n}e^{2\alpha_n/(3n)}+2\cdot2^{-n[1-h_2(\delta)]}$. Since $p_*^{2\alpha_n}=2^{-\alpha_n\log(\pi n/8)}=2^{-cn[1+o(1)]}$, while $n/2+1$ and $e^{2\alpha_n/(3n)}$ are $2^{o(n)}$, this is at most $2^{-n\min\{c,1-h_2(\delta)\}+o(n)}$. With Eq.~\eqref{eq:halfidentitybound}, which applies since $\alpha_n\ge2$ for large $n$, $(\alpha_n-1)M_{\alpha_n}\ge n\min\{c,1-h_2(\delta)\}-o(n)$, so that $\liminf_n(\alpha_n-1)M_{\alpha_n}/n\ge\min\{c,1-h_2(\delta)\}$, and $\delta\downarrow0$ gives $\liminf\ge\min\{1,c\}$.
Conversely, Eq.~\eqref{eq:halfupper} gives $\limsup\le\min\{1,c\}$, since $2\alpha_ns_n=cn[1+o(1)]$.

\subsection{Optimized worst-case bound and its optimal order}
We now determine the optimized worst-case bound and its optimal order. Let $x=\log F$ and $\alpha_0=(n-2)/(2s_n)$. 
The upper bound follows from Eq.~\eqref{eq:halfupper}: $\Twc_\alpha\le\min\{2\alpha s_n,n-2\}+2\alpha x$, which for $-s_n\le x\le0$ is largest at $\alpha=\alpha_0$, so that $\Twc_{\mathrm{opt}}\le(n-2)(1+x/s_n)$.

For the lower bound we first show that, for $2\le\alpha\le\alpha_1=(1-C\log n/\sqrt n)\alpha_0$ with a sufficiently large constant $C$,
\begin{equation}
(\alpha-1)M_\alpha(D_{n/2}^n)\ge\alpha\log(\pi n/8)-O(\log n).
\label{eq:halfuniform}
\end{equation}
By Eq.~\eqref{eq:halfidentitybound}, $2^{-(\alpha-1)M_\alpha}\le9\cdot2^{-n}\sum_j\binom n{2j}p_j^{2\alpha}$. We split the sum according to the values of $u$, defined before Eq.~\eqref{eq:pjbound}, at $|u|=1-\eta$ with $\eta=n^{-1/2}$:

(i) Values with $|u|\le1-\eta$. As in Sec.~\ref{sub:stabfid}, Eq.~\eqref{eq:pjbound} and Hoeffding's inequality bound the contribution of each such $j$ by $p_*^{2\alpha}e^{2\alpha/(3n)}\exp\{-nu^2/2+\alpha\ln[1/(1-u^2)]\}$, and the exponent in the last factor is nonpositive for $\alpha\le\alpha_0$ and large $n$, so this factor is at most one. Indeed, if $1-u^2\ge4/\log n$, this is Eq.~\eqref{eq:bulk_bound} with $4\delta(1-\delta)$ replaced by $4/\log n$: the exponent is at most $u^2(\alpha\log n/4-n/2)\le0$, because $\alpha_0\le2n/\log n$. If instead $1-u^2<4/\log n$, then $u^2>1-4/\log n$, while $1-u^2\ge\eta$ gives $\alpha\ln[1/(1-u^2)]\le\frac12\alpha_0\ln n=\frac{n\ln2}2[1+o(1)]$; since $\ln2<1$, the exponent is negative. Since $2\alpha\log e/(3n)=O(1/\log n)$ for $\alpha\le\alpha_0$ and there are at most $n/2+1$ values of $j$, these values contribute at most $(n/2+1)\,p_*^{2\alpha}2^{O(1/\log n)}$.

(ii) Values with $|u|>1-\eta$, which include the four exact stabilizers, have $p_j\le1$ and, by the binomial tail bound of Sec.~\ref{sub:stabfid} with $\gamma=\eta/2$, total binomial weight at most $2\cdot2^{-n[1-h_2(\eta/2)]}=2^{-n+O(\sqrt n\log n)}$. For $\alpha\le\alpha_1$, $p_*^{2\alpha}=2^{-\alpha\log(\pi n/8)}\ge2^{-(n-2)(1-C\log n/\sqrt n)-O(1)}$, which exceeds this weight once $C$ is large enough.

Combining (i) and (ii), $2^{-(\alpha-1)M_\alpha}\le9(n/2+2)\,p_*^{2\alpha}2^{O(1/\log n)}$; taking logarithms proves Eq.~\eqref{eq:halfuniform}. At $\alpha=\alpha_1$, using $\log(\pi n/8)=2s_n+O(1/n)$, Eq.~\eqref{eq:halfuniform} gives, for every $F\ge F_E$ (see Sec.~\ref{sub:stabfid}),
\begin{equation}
\Twc_{\mathrm{opt}}\ge\alpha_1(2s_n+2x)-O(\log n)=(n-2)\Bigl(1+\frac x{s_n}\Bigr)-O(\sqrt n\log n),
\label{eq:dickeuniform}
\end{equation}
where the error does not depend on $F$ because $0\le1+x/s_n\le1$ for $F_E\le F\le1$. For $F<F_E$, no order gives a positive bound, and the stabilizer state $\ket E$ meets the fidelity requirement.

Since $(n-2)/s_n=2n/\log(\pi n/8)+O(1/\log n)$ and $|x|\le s_n$, the upper bound $(n-2)(1+x/s_n)$ equals $n-2+2nx/\log(\pi n/8)+O(1)$. Together with Eq.~\eqref{eq:dickeuniform}, it determines $\Twc_{\mathrm{opt}}$ up to $O(\sqrt n\log n)$: for sufficiently large even $n$ and every $F\ge F_E$,
\begin{equation}
\Twc_{\mathrm{opt}}(D_{n/2}^n,F)=n-2+\frac{2n\log F}{\log(\pi n/8)}+O(\sqrt n\log n),
\label{eq:dickeopt}
\end{equation}
with constants independent of $F$.
In particular, for every $0<F\le1$, $\Twc(D_{n/2}^n,F)\ge n-2+2nx/\log(\pi n/8)-O(\sqrt n\log n)$, which is the worst-case entry of Table~\ref{tab:fidelity}: for $F\ge F_E$ this follows from Eq.~\eqref{eq:dickeopt}, since $\Twc\ge\Twc_{\mathrm{opt}}$, and for $F<F_E$ the right-hand side is negative. At fixed $0<F<1$, the correction $2n\log F/\log(\pi n/8)$ is of order $n/\log n$, larger than the error, which gives the entry $n-\Theta(n/\log n)$ of Table~\ref{tab:overview} and the first line of Eq.~\eqref{eq:dickecost}.

\emph{Optimal order.}--- We now fix $0<F<1$, so that $x<0$ is a constant. The upper bound $\min\{2\alpha s_n,n-2\}+2\alpha x$ on $\Twc_\alpha$ increases with slope $2(s_n+x)$ for $\alpha<\alpha_0$ and decreases with slope $2x$ for $\alpha>\alpha_0$. For large $n$, $s_n+x\ge|x|$, so this upper bound lies below its maximum $(n-2)(1+x/s_n)$ by at least $2|x|\,|\alpha-\alpha_0|$. At $\alpha=\alpha_*^{\mathrm{wc}}$, it therefore gives, together with Eq.~\eqref{eq:dickeuniform},
\begin{equation}
(n-2)\Bigl(1+\frac x{s_n}\Bigr)-O(\sqrt n\log n)\le\Twc_{\mathrm{opt}}\le(n-2)\Bigl(1+\frac x{s_n}\Bigr)-2|x|\,|\alpha_*^{\mathrm{wc}}-\alpha_0|,
\end{equation}
so that $|\alpha_*^{\mathrm{wc}}-\alpha_0|=O(\sqrt n\log n)/(2|x|)$. With $\alpha_0=n/\log(\pi n/8)+O(1)$, this gives
\begin{equation}
\alpha_*^{\mathrm{wc}}=\frac n{\log(\pi n/8)}+O(\sqrt n\log n).
\end{equation}

\subsection{Optimized average bound and its optimal order}\label{sec:dickeav}
We now determine first the optimal order and then the optimized average bound.

\emph{Optimal order.}--- Write $K_\alpha=(\alpha-1)M_\alpha(D_{n/2}^n)$. Since $(F-b)/(1-b)\le F-(1-F)b$ for $0\le b<1$, Eq.~\eqref{eq:av} satisfies $\Tav_\alpha\le K_\alpha[F-(1-F)b_\alpha]$. For the optimal order, we fix $0<F<1$ and $\epsilon>0$. For $\alpha\le(1-\epsilon)\alpha_0$, Eq.~\eqref{eq:halfupper} gives $\Tav_\alpha\le FK_\alpha\le(1-\epsilon)F(n-2)$. On the other hand, for $\alpha\ge(1+\epsilon)\alpha_0$, $K_\alpha\le n-2$ gives $b_\alpha\ge2^{-(n-2)/(2\alpha)}\ge2^{-s_n/(1+\epsilon)}=n^{-1/(2+2\epsilon)+o(1)}$, so that $\Tav_\alpha\le F(n-2)-(1-F)(n-2)\,n^{-1/(2+2\epsilon)+o(1)}$. At $\alpha=\alpha_1$, instead, Eq.~\eqref{eq:halfuniform} gives $K_{\alpha_1}\ge n-2-O(\sqrt n\log n)$ and $K_{\alpha_1}/(2\alpha_1)\ge s_n-O((\log n)^2/n)$, so that $b_{\alpha_1}\le2^{-s_n+O((\log n)^2/n)}=O(n^{-1/2})$ and $\Tav_{\alpha_1}\ge K_{\alpha_1}(F-b_{\alpha_1})\ge F(n-2)-O(\sqrt n\log n)$. At large $n$, this value is larger than the upper bounds just obtained for $\Tav_{\alpha}$ at both $\alpha\le(1-\epsilon)\alpha_0$ and $\alpha\ge(1+\epsilon)\alpha_0$, since $\epsilon F(n-2)$ and $(1-F)(n-2)\,n^{-1/(2+2\epsilon)}=(1-F)\,n^{(1+2\epsilon)/(2+2\epsilon)+o(1)}$ both grow faster than $\sqrt n\log n$. Hence $(1-\epsilon)\alpha_0<\alpha_*^{\mathrm{av}}<(1+\epsilon)\alpha_0$ for every $\epsilon>0$, that is, $\alpha_*^{\mathrm{av}}=n/\log(\pi n/8)\,[1+o(1)]$. Both optimal orders, $\alpha_*^{\mathrm{wc}}$ and $\alpha_*^{\mathrm{av}}$, are therefore $n/\log(\pi n/8)$ at leading order, whatever the fixed value of $F$; the fidelity can enter only lower-order terms.

\emph{Average bound.}--- With $\Tav_{\mathrm{opt}}\le F\nu=F(n-2)$ (\SM{}~\ref{app:bounds}), the bound evaluated at $\alpha_1$ also gives $\Tav_{\mathrm{opt}}(D_{n/2}^n,F)=F(n-2)-O(\sqrt n\log n)$, which gives the average entry of Table~\ref{tab:overview} and the second line of Eq.~\eqref{eq:dickecost}.
The estimates of $K_{\alpha_1}$ and $b_{\alpha_1}$ above do not depend on $F$, so Eq.~\eqref{eq:uniform}, with $k=n-2-O(\sqrt n\log n)$ and $\beta=O(n^{-1/2})$, gives, for every $0<F\le1$, the average entry of Table~\ref{tab:fidelity}:
\begin{equation}
\Tav(D_{n/2}^n,F)\ge Fn-O\bigl(F\sqrt n\log n+(1-F)\sqrt n\bigr).
\label{eq:dickeavuniform}
\end{equation}

\subsection{Preparation upper bounds}\label{sec:dickeupper}
The measurement-based protocol of Ref.~\cite{yu2024efficient} alternates Hamming-weight measurements with collective rotations $R_y(\theta)^{\otimes n}$, whose angle is set by the last measured Hamming weight, and succeeds after a random number of rounds. Let $\tau_n$ be its expected value; Ref.~\cite{yu2024efficient} also rigorously proves $\tau_n=O(\log n)$ at half filling. To bound the worst case, we truncate an attempt after $\lceil2\tau_n\rceil$ rounds; by Markov's inequality it fails with probability at most $1/2$. After $\lceil\log[2/(1-F)]\rceil$ independent attempts the failure probability is at most $(1-F)/2$, and a final failure outputs a stabilizer state. Every run thus ends after at most $R=\lceil2\tau_n\rceil\lceil\log[2/(1-F)]\rceil=O(\tau_n\log[2/(1-F)])$ rounds, and, with exact gates, the average output has fidelity at least $(1+F)/2$ with $\ket{D_r^n}$, since every successful run outputs $\ket{D_r^n}$. A collective rotation $R_y(\theta)^{\otimes n}$ is Clifford equivalent to $R_z(\theta)^{\otimes n}$, which multiplies $\ket z$ by a phase that depends only on the Hamming weight $|z|$. It is therefore implemented by computing $|z|$ into an ancilla register of $O(\log n)$ qubits, with an adder tree of $O(n)$ Toffoli gates, applying one phase rotation to each of the ancillas, and uncomputing them; the same circuit, with the register measured instead of the phases applied, implements the Hamming-weight measurement. The $O(R\log n)$ phase rotations of a run are synthesized to operator-norm error $O((1-F)/(R\log n))$, with $O(\log[R\log n/(1-F)])$ $T$-gates each~\cite{ross2016optimal}, which keeps the accumulated error below $(1-F)/2$, so that the fidelity is at least $F$. Each round thus costs $O(n)$ $T$-gates for the Toffoli gates and $O(\log n\,\log[R\log n/(1-F)])$ for the phase rotations, so that
\begin{equation}
\Twc(D_r^n,F)\le O\Bigl(R\Bigl[n+\log n\,\log\frac{R\log n}{1-F}\Bigr]\Bigr),\qquad 0<F<1.
\label{eq:dickeupperF}
\end{equation}
At half filling, $R=O(\log n\,\log[2/(1-F)])$, and this is $O(n\log n\log[2/(1-F)])$ when $\log[1/(1-F)]\le n/\log n$. At fixed $F$, the measurement-based protocol thus needs $O(n\log n)$ $T$-gates at half filling, within a factor $O(\log n)$ of the lower bound of Eq.~\eqref{eq:dickeopt}. The same bounds hold for the average costs and, by \SM{}~\ref{app:eta}, for the $\eta$-pairing states.

\section{Dicke states away from half filling}\label{app:filling}
Throughout this section we fix a filling $0<\kappa<1/2$. 
We set $r=\lfloor\kappa n\rfloor$ and $\kappa_n=r/n\le\kappa$, and assume $n$ large enough, so that $r\ge2$ and $\kappa_n\ge\kappa/2$. We write $\rho_n=4\kappa_n(1-\kappa_n)$, which satisfies $\rho_n\le\rho=4\kappa(1-\kappa)<1$. Fillings above $1/2$ reduce to this case: $X^{\otimes n}\ket{D_r^n}=\ket{D_{n-r}^n}$, whose filling $(n-r)/n$ tends to $1-\kappa$, and Pauli gates are Clifford gates, which change neither the SREs nor the costs, so every result below holds verbatim for $\ket{D_{n-r}^n}$.

\subsection{Moment identity}
By Eq.~\eqref{eq:dickeclass}, a Pauli string with $2j$ factors $X$ or $Y$, of which $b$ are factors $Y$, and with $c$ factors $Z$ on the remaining positions, satisfies, for $0\le j\le r$,
\begin{equation}
|\bra{D_r^n}P\ket{D_r^n}|=h_j\,|\zeta_{2j}(b)|\,|\zeta'_{n-2j}(c)|,\qquad h_j\coloneqq\binom{2j}j\binom{n-2j}{r-j}\Big/\binom nr,
\label{eq:fillspectrum}
\end{equation}
while for $j>r$ it vanishes, since no string of weight $r$ has $j$ ones on the $2j$ flipped positions. Here $\zeta_{2j}$ are the central factors of Sec.~\ref{lem:central}, $h_j$ is the probability that a uniformly random string of length $n$ and weight $r$ has exactly $j$ ones on $2j$ fixed positions. The factor $\zeta'_{n-2j}(c)\coloneqq K_{r-j}(c;n-2j)/\binom{n-2j}{r-j}$, defined for $0\le c\le n-2j$, equals $\mathbb E[(-1)^W]$ by property (b) of Sec.~\ref{lem:dickeexp}, where the hypergeometric random variable $W$ is the number of ones on $c$ fixed positions of a uniformly random string of length $n-2j$ and weight $r-j$. Note that $\bra{D_r^n}P\ket{D_r^n}$ has unit magnitude only for $j=0$ ($P$ has no $X$ or $Y$ factors) and $c \in \{0,n\}$, thus only $Z^{\otimes n}$ and $I^{\otimes n}$ stabilize 
$\ket{D_r^n}$ that has nullity $\nu(D_r^n) = n-1$.

Grouping the Pauli strings into the classes of Sec.~\ref{lem:dickeexp} gives 
\begin{align}
2^{-(\alpha-1)M_\alpha(D_r^n)}&=2^{-n}\sum_P|r_P|^{2\alpha}=2^{-n}\sum_{j=0}^r\binom n{2j}h_j^{2\alpha}\,\mathcal D_{2j}(\alpha)\,\mathcal D'_{n-2j}(\alpha), \nonumber\\
\mathcal D'_{n-2j}(\alpha)&\coloneqq\sum_{c=0}^{n-2j}\binom{n-2j}c|\zeta'_{n-2j}(c)|^{2\alpha}. 
\label{eq:fillidentity}
\end{align}
At half filling, $h_j=p_j$, $\zeta'_{n-2j}=\zeta_{n-2j}$ and $\mathcal D'_{n-2j}=\mathcal D_{n-2j}$, so that Eqs.~\eqref{eq:fillspectrum} and~\eqref{eq:fillidentity} reduce to Eqs.~\eqref{eq:halfspectrum} and~\eqref{eq:halfidentity}. The bound $1\le\mathcal D_{2j}(\alpha)\le3$ for $\alpha\ge2$ of Sec.~\ref{sub:momentbound} has no counterpart for $\mathcal D'_{n-2j}$ at fixed $\alpha$: central factors $\zeta_\ell(c)$ vanish at $c=1$, whereas $\zeta'_{n-2j}(1)=(n-2r)/(n-2j)\ge1-2\kappa$, so that the term $c=1$ of $\mathcal D'_{n-2j}(\alpha)$, $(n-2j)[(n-2r)/(n-2j)]^{2\alpha}$, grows linearly with $n$ at every fixed $\alpha$ and is small only if $\alpha$ is at least of order $\log n$, as in Sec.~\ref{prop:fill}. The following two hypergeometric estimates provide the decay that these orders exploit: $|\zeta'_{n-2j}(c)|$ decays exponentially in $\min\{c,n-2j-c\}$ for $j\le r/2$, and $h_j$ decays exponentially in $j$.

A hypergeometric random variable $W$ has the distribution of a sum of independent Bernoulli random variables with success probabilities $\pi_i$~\cite{vatutin1982limit,janson2016large}, so that $|\mathbb E[(-1)^W]|=\prod_i[1-4\pi_i(1-\pi_i)]^{1/2}\le e^{-2\sum_i\pi_i(1-\pi_i)}=e^{-2\operatorname{Var}W}$. Moreover, the number $W$ of ones of a uniformly random string of length $n$ and weight $r$ on $2j$ fixed positions is hypergeometric, and since $j$ exceeds its mean $2j\kappa_n$, Hoeffding's bound for the upper tail, which also holds for sampling without replacement~\cite{hoeffding1963probability}, gives $h_j=\Pr[W=j]\le\Pr[W\ge j]\le e^{-2jD(\frac12\|\kappa_n)}=\rho_n^{\,j}$, with the relative entropy $D(\frac12\|\kappa_n)=-\frac12\ln\rho_n$. Hence, for every hypergeometric random variable $W$ and every $j\ge0$,
\begin{equation}
|\mathbb E[(-1)^W]|\le e^{-2\operatorname{Var}W},\qquad h_j\le\rho_n^{\,j}\le\rho^{\,j}.
\label{eq:hypergeom}
\end{equation}

\subsection{SREs at fixed and logarithmic orders}\label{prop:fill}
\emph{Fixed orders.}--- We show here that at every fixed order, $(\alpha-1)M_\alpha(D_r^n)$ grows linearly with $n$, but with a coefficient smaller than one. Since $(\alpha-1)M_\alpha$ does not decrease with $\alpha$ and $M_\alpha$ does not increase, $(\alpha-1)M_\alpha\ge\min\{\alpha-1,1\}M_2$ for every $\alpha>1$, and Ref.~\cite{kwan2026magic} proves $M_2(D_r^n)=\mu(\kappa)n+2\log n+O(1)$, with a magic density $\mu(\kappa)>0$ for every $0<\kappa<1/2$, so that $(\alpha-1)M_\alpha=\Omega(n)$. The same result and Sec.~\ref{lem:overlap} with $t=0$ at $\alpha=2$ give $\Fstab(D_r^n)\le2^{-M_2/4}=2^{-\Omega(n)}$. However, for an upper bound, with $\lambda_n=\log[1/(1-2\kappa_n)]$, every $\alpha>1$ satisfies
\begin{equation}
(\alpha-1)M_\alpha(D_r^n)\le n-\bigl\lfloor n\,2^{-2\alpha(1+\lambda_n)-1}\bigr\rfloor.
\label{eq:fillslow}
\end{equation}

To show this, let $g=(1-2\kappa_n)/2=2^{-1-\lambda_n}$, so that $n-2r=2gn$. The factors of the term $j=0$ of Eq.~\eqref{eq:fillidentity} are $\zeta'_n(c)=K_r(c;n)/\binom nr$, and the recurrence $(n-c)K_r(c+1;n)=(n-2r)K_r(c;n)-cK_r(c-1;n)$ of Krawtchouk polynomials~\cite{macwilliams1977theory} gives $(n-c)\zeta'_n(c+1)=2gn\,\zeta'_n(c)-c\,\zeta'_n(c-1)$. By induction on $c$, we show that $\zeta'_n(c+1)\ge g\,\zeta'_n(c)>0$ for $0\le c\le g^2n$. This holds at $c=0$ since $\zeta'_n(0)=1$ and $\zeta'_n(1)=2g$. For $1\le c\le g^2n$, the inductive hypothesis $\zeta'_n(c)\ge g\,\zeta'_n(c-1)>0$ and the recurrence give $(n-c)\zeta'_n(c+1)\ge(2gn-c/g)\,\zeta'_n(c)\ge gn\,\zeta'_n(c)$, so that $\zeta'_n(c+1)\ge g\,\zeta'_n(c)$. Hence $\zeta'_n(c)\ge g^c$ for all $c\le g^2n$. Let $m=\lfloor g^{2\alpha}n/2\rfloor=\lfloor n\,2^{-2\alpha(1+\lambda_n)-1}\rfloor$, so that $m\le g^2n$, since $\alpha>1$. All terms of Eq.~\eqref{eq:fillidentity} are nonnegative, and the term $j=0$ is $\mathcal D'_n(\alpha)$, since $h_0=\mathcal D_0=1$. Hence
$2^{n-(\alpha-1)M_\alpha}\ge\mathcal D'_n(\alpha)\ge\binom nm\zeta'_n(m)^{2\alpha}\ge\binom nmg^{2\alpha m}\ge2^m$, where the last step follows from $\binom nm\ge(n/m)^m$ and $m\le g^{2\alpha}n/2$ if $m\ge1$, and is trivial if $m=0$. This is Eq.~\eqref{eq:fillslow}.

Hence, at every fixed $\alpha>1$, $(\alpha-1)M_\alpha(D_r^n)$ and, at every fixed $F$, both bounds of Eqs.~\eqref{eq:wc} and~\eqref{eq:av} are $\Theta(n)$. More precisely, Eq.~\eqref{eq:fillslow} gives $\Twc_\alpha\le(1-\delta_\alpha)n+1$ and $\Tav_\alpha\le F[(1-\delta_\alpha)n+1]$, where $\delta_\alpha=2^{-2\alpha(1+\lambda)-1}>0$ and $\lambda=\log[1/(1-2\kappa)]\ge\lambda_n$. As for $\ket T^{\otimes n}$, a fixed order thus recovers only a fraction of the optimized bounds, which are $n-\Theta(\log n)$ and $F(n-1)-O(1/n)$ (Secs.~\ref{sec:fillwc} and~\ref{sec:fillav}). To come within $O(\log n)$ of $n-1$, the order must grow at least logarithmically with $n$: by Eq.~\eqref{eq:fillslow}, every $\alpha\le\log n/[4(1+\lambda)]$ leaves $n-(\alpha-1)M_\alpha\ge\lfloor\sqrt n/2\rfloor$. As we show next, logarithmic orders suffice.

\emph{Logarithmic orders.}---
Let $C_\kappa=\max\{8/\kappa,\,2/\ln(1/\rho)\}$ and $c_\kappa=\min\{\kappa/2,\,\ln(1/\rho)\}$, so that $c_\kappa C_\kappa\ge2$; since $C_\kappa\ge8/\kappa>16$, $C_\kappa\ln n>2$ for every $n\ge2$, so that the bound $\mathcal D_{2j}(\alpha)\le3$ of Sec.~\ref{sub:momentbound} applies below. We now show that, for every $\alpha\ge C_\kappa\ln n$ and large $n$,
\begin{equation}
2^{n-(\alpha-1)M_\alpha(D_r^n)}\le2+23\,n\,e^{-c_\kappa\alpha},
\label{eq:fillsuppression}
\end{equation}
so that $(\alpha-1)M_\alpha(D_r^n)\ge n-1-O(1/n)$: at such orders, $(\alpha-1)M_\alpha$ is within $O(1/n)$ of the nullity $n-1$.

We bound the three groups of terms of the sum over $j$ in Eq.~\eqref{eq:fillidentity}.

\emph{Term $j=0$.} Here $h_0=\mathcal D_0(\alpha)=1$, and $\mathcal D'_n(\alpha)=\sum_{c=0}^n\binom nc|\zeta'_n(c)|^{2\alpha}$, where $\zeta'_n(c)=\mathbb E[(-1)^{W_c}]$ and $W_c$ is hypergeometric with $\operatorname{Var}W_c=\kappa_n(1-\kappa_n)\,c(n-c)/(n-1)$. The values $c\in\{0,n\}$ contribute $2$. For the interior values $1\le c\le n-1$, $c(n-c)/(n-1)\ge\frac12\min\{c,n-c\}$ and $\kappa_n(1-\kappa_n)\ge\kappa/4$, so Eq.~\eqref{eq:hypergeom} (left) gives $|\zeta'_n(c)|^{2\alpha}\le e^{-(\alpha\kappa/2)\min\{c,n-c\}}$. Each value $k=\min\{c,n-c\}$ occurs for at most two values of $c$, and $\binom nc\le n^k$, so these values contribute at most $2\sum_{k\ge1}q^k=2q/(1-q)\le4q$, with $q=ne^{-\alpha\kappa/2}\le n^{-3}\le1/2$ because $\alpha\kappa/2\ge4\ln n$. Hence the term $j=0$, which equals $\mathcal D'_n(\alpha)$, is at most $2+4ne^{-\alpha\kappa/2}$.

\emph{Terms with $1\le j\le r/2$.} Here $\zeta'_{n-2j}(c)=\mathbb E[(-1)^W]$, with $W$ as defined after Eq.~\eqref{eq:fillspectrum}: the number of ones on $c$ fixed positions of a uniformly random string of length $\ell=n-2j$ and weight $s=r-j$. The ratio $s/\ell=(r-j)/(n-2j)$ decreases with $j$ because $2r<n$, so that $\kappa_n/2\le s/\ell\le\kappa_n<1/2$ and $(s/\ell)(1-s/\ell)\ge\kappa_n/4\ge\kappa/8$. The variance of $W$ is $(s/\ell)(1-s/\ell)\,c(\ell-c)/(\ell-1)\ge(\kappa/16)\min\{c,\ell-c\}$, and the argument used for $j=0$, now with $q=ne^{-\alpha\kappa/4}\le n^{-1}$, gives $\mathcal D'_{n-2j}(\alpha)\le2+4/n\le3$. With $\mathcal D_{2j}(\alpha)\le3$ and Eq.~\eqref{eq:hypergeom} (right), these terms contribute at most $9\sum_{j\ge1}\binom n{2j}\rho^{2\alpha j}\le9[(1+\rho^\alpha)^n-1]\le9(e^{n\rho^\alpha}-1)\le18n\rho^\alpha$, because $\alpha\ge2\ln n/\ln(1/\rho)$ implies $\rho^\alpha\le n^{-2}$, so that $n\rho^\alpha\le1$, and $e^y-1\le2y$ for $0\le y\le1$.

\emph{Terms with $j>r/2$.} Using $\mathcal D'_{n-2j}(\alpha)\le2^n$, $\binom n{2j}\le2^n$, $\mathcal D_{2j}(\alpha)\le3$, and $h_j\le\rho^{r/2}$, each of these at most $n$ terms is bounded by $3\cdot4^n\rho^{\alpha r}\le3\cdot4^nn^{-2(r-1)}\rho^\alpha$, and their sum is at most $n\rho^\alpha$ for large $n$, since $r\ge\kappa n/2$.

Altogether, since $e^{-\alpha\kappa/2}$ and $\rho^\alpha$ are at most $e^{-c_\kappa\alpha}$, $2^{n-(\alpha-1)M_\alpha}\le2+(4+18+1)\,ne^{-c_\kappa\alpha}$. This is Eq.~\eqref{eq:fillsuppression}, and $c_\kappa C_\kappa\ge2$ gives $ne^{-c_\kappa\alpha}\le1/n$, so that $(\alpha-1)M_\alpha=n-\log[2+O(1/n)]=n-1-O(1/n)$, which is the claim.

\subsection{Optimized worst-case bound and its optimal order}\label{sec:fillwc}
We first show that, at fixed $0<F<1$, the optimal order of the worst-case bound grows logarithmically $\alpha_*^{\mathrm{wc}}=\Theta(\log n)$. Evaluating the bound at $\alpha_n=C_\kappa\ln n$, an order with this scaling that does not depend on $F$, then gives bounds valid for every $0<F\le1$. We write $x=\log F\le0$.

\emph{Optimal order.}--- By Eq.~\eqref{eq:fillsuppression} and $c_\kappa C_\kappa\ge2$, $2^{n-(\alpha_n-1)M_{\alpha_n}}\le2+23/n$, so that $(\alpha_n-1)M_{\alpha_n}\ge n-1-\log(1+\frac{23}{2n})>n-1-\frac{17}n$ and, for every $F$, $\Twc_{\alpha_n}>n-1+2\alpha_nx-17/n$. Since $(\alpha-1)M_\alpha\le\nu=n-1$, orders $\alpha>\alpha_n$ give $\Twc_\alpha\le n-1+2\alpha x$, which is smaller than $\Twc_{\alpha_n}$ once $\alpha-\alpha_n>17/(2n|x|)$, so that $\alpha_*^{\mathrm{wc}}\le\alpha_n+O(1/n)$. Conversely, orders $\alpha\le\log n/[4(1+\lambda)]$ are not optimal: by Eq.~\eqref{eq:fillslow}, they give $\Twc_\alpha\le(\alpha-1)M_\alpha\le n-\lfloor\sqrt n/2\rfloor$, which for large $n$ is smaller than $\Twc_{\alpha_n}=n-O(\log n)$. Thus, the optimal order must be in an interval whose endpoints scale logarithmically and $\alpha_*^{\mathrm{wc}}=\Theta(\log n)$.

\emph{Worst-case bound.}---
Now we establish the bound and its scaling, valid for all fidelities $0<F\le1$ and once $n$ exceeds a threshold that does not depend on $F$. The value of $\Twc_{\alpha_n}$ above gives the lower bound in
\begin{equation}
n-1+2C_\kappa x\ln n-\frac{17}n\le\Twc_{\mathrm{opt}}(D_r^n,F)\le n-1-\min\Bigl\{1,\frac{-x}{\lambda_n}\Bigr\}\log n,
\label{eq:fillwcall}
\end{equation}
with $\lambda_n=\log[1/(1-2\kappa_n)]$ as in Sec.~\ref{prop:fill}. The left-hand side also gives the worst-case entry of Table~\ref{tab:fidelity}. For the upper bound of Eq.~\eqref{eq:fillwcall}, the identity, $Z^{\otimes n}$, and the $2n$ strings $Z_i$ and $Z^{\otimes n}Z_i$, whose expectation values have magnitude $1-2\kappa_n=2^{-\lambda_n}$, give, at every order,
\begin{equation}
2^{n-(\alpha-1)M_\alpha(D_r^n)}\ge2+2n\,2^{-2\alpha\lambda_n},
\label{eq:fillZ}
\end{equation}
so that $\Twc_\alpha\le n-1-\log(1+n2^{-2\alpha\lambda_n})+2\alpha x$. If $2\alpha\lambda_n\le\log n$, this is at most $n-1-\log n+2\alpha(\lambda_n+x)\le n-1-\min\{1,-x/\lambda_n\}\log n$. If $2\alpha\lambda_n>\log n$, it is at most $n-1+2\alpha x\le n-1+(x/\lambda_n)\log n$, which is again at most the right-hand side of Eq.~\eqref{eq:fillwcall}.

At fixed $0<F<1$, $x<0$ is a constant and $\lambda_n\to\lambda$, so both sides of Eq.~\eqref{eq:fillwcall} are $n-\Theta(\log n)$. Hence $\Twc_{\mathrm{opt}}(D_r^n,F)=n-\Theta(\log n)$, which gives the worst-case entries of Table~\ref{tab:overview} and Eq.~\eqref{eq:fillcost}.

\subsection{Optimized average bound and its optimal order}\label{sec:fillav}
As for the worst case, we first show that, at fixed $0<F<1$, the optimal order of the average bound is $\alpha_*^{\mathrm{av}}=\Theta(\sqrt n)$; evaluating the bound at $\alpha=\sqrt n$ then gives bounds valid for every $0<F\le1$. 

\emph{Optimal order.}--- We write $K_\alpha=(\alpha-1)M_\alpha(D_r^n)$. Since $K_\alpha\le\nu=n-1$, the difference between $\Tav_\alpha$ and $F\nu=F(n-1)$, which bounds every $\Tav_\alpha$ (\SM{}~\ref{app:bounds}),
\begin{equation}
F(n-1)-\Tav_\alpha=F(n-1-K_\alpha)+(1-F)\frac{K_\alpha b_\alpha}{1-b_\alpha},
\label{eq:fillshortfall}
\end{equation}
is a sum of two nonnegative terms, and the maximizers of $\Tav_\alpha$ are the minimizers of this difference.

At $\alpha=\sqrt n$, which exceeds $C_\kappa\ln n$ for large $n$, Eq.~\eqref{eq:fillsuppression} gives $n-1-K_\alpha\le\frac{23}{2\ln2}\,ne^{-c_\kappa\sqrt n}<17ne^{-c_\kappa\sqrt n}$, which is smaller than one for large $n$. Hence $K_\alpha>n-2$, so that $b_\alpha\le2^{1-\sqrt n/2}\le\frac12$, and the second term is at most $2nb_\alpha\le4ne^{-(\ln2)\sqrt n/2}\le4ne^{-c_\kappa\sqrt n}$, since $c_\kappa\le\kappa/2<(\ln2)/2$. Thus, for every $F$, the difference~\eqref{eq:fillshortfall} at $\alpha=\sqrt n$ is at most $\xi \coloneqq 21ne^{-c_\kappa\sqrt n}$. For $\alpha\le c_1\sqrt n$, with $c_1=c_\kappa/[4\ln\frac1{1-2\kappa}]$, Eq.~\eqref{eq:fillZ} and $1-2\kappa_n\ge1-2\kappa$ give $n-1-K_\alpha\ge\log[1+n(1-2\kappa)^{2\alpha}] \ge \min \{1,n(1-2\kappa)^{2\alpha}\} = \min \{1,ne^{-\alpha c_\kappa/(2 c_1)}\}$, so that the first term of Eq.~\eqref{eq:fillshortfall} is at least $F\min\{1,ne^{-c_\kappa\sqrt n/2}\}$, which is greater than $\xi$ for large $n$. For $\alpha\ge c_2\sqrt n$, with $c_2=(\ln2)/c_\kappa$, monotonicity of $K_\alpha$ and Sec.~\ref{prop:fill} give $K_\alpha\ge(n-1)/2$ for large $n$, while $K_\alpha\le n-1$ gives $b_\alpha\ge2^{-(n-1)/(2\alpha)}\ge 2^{-\sqrt n /(2c_2)}\ge e^{-c_\kappa\sqrt n/2}$, so that the second term of Eq.~\eqref{eq:fillshortfall} is at least $(1-F)\frac{n-1}2e^{-c_\kappa\sqrt n/2}$. This lower bound also exceeds $\xi$ for large $n$, so every maximizer satisfies $c_1\sqrt n<\alpha_*^{\mathrm{av}}<c_2\sqrt n$, that is $\alpha_*^{\mathrm{av}}=\Theta(\sqrt n)$.

\emph{Average bound.}---
The following bounds hold for every $0<F\le1$, once $n$ exceeds a threshold that does not depend on $F$. Since the estimate at $\alpha=\sqrt n$ holds for every $F$ and $\Tav_{\mathrm{opt}}\ge\Tav_{\sqrt n}$,
\begin{equation}
F(n-1)\ge\Tav_{\mathrm{opt}}(D_r^n,F)\ge F(n-1)-21n\,e^{-c_\kappa\sqrt n},
\label{eq:fillavall}
\end{equation}
which gives the average entry of Table~\ref{tab:fidelity}.

Likewise, at fixed $0<F<1$, Eq.~\eqref{eq:fillavall} reads $\Tav_{\mathrm{opt}}(D_r^n,F)=F(n-1)-O(ne^{-c_\kappa\sqrt n})$, in particular $F(n-1)-O(1/n)$, which gives the average entries of Table~\ref{tab:overview} and the second line of Eq.~\eqref{eq:fillcost}.

\subsection{Preparation upper bounds}\label{sec:fillupper}
Amplitude amplification applied to a product state provides an upper bound $O(n^{5/4})$ at fixed $F$, for every $1\le r\le n-1$. Indeed, the state $\ket{\phi_p}=(\sqrt{1-p}\,\ket0+\sqrt p\,\ket1)^{\otimes n}$ has fidelity $f(p)=\binom nrp^r(1-p)^{n-r}$ with $\ket{D_r^n}$; as $p$ grows from $0$ to $r/n$, $f(p)$ increases from zero to its maximum $f^*\coloneqq f(r/n)$. The protocol of Ref.~\cite{nagib2025deterministic} prepares $\ket{D_r^n}$ by amplitude amplification~\cite{brassard2002quantum} of $\ket{\phi_p}$, with unit fidelity if all its gates are exact. With $A=R_y(\beta)^{\otimes n}$ and $\beta=2\arcsin\sqrt p$, so that $\ket{\phi_p}=A\ket0^{\otimes n}$, each round applies $Q=-AS_0A^\dagger S_r$, where $S_r=I-2\Pi_r$ flips the sign of the strings of weight $r$, with $\Pi_r$ the projector onto them, and $S_0=I-2\proj0^{\otimes n}$, so that $-AS_0A^\dagger=2\proj{\phi_p}-I$ is the reflection about $\ket{\phi_p}$. After $m$ rounds, the algorithm returns $Q^m\ket{\phi_p}$. Since the product of the two reflections is a rotation by $2\theta$ toward $\ket{D_r^n}$, where $\sin^2\theta=f(p)$, this state has fidelity $\sin^2[(2m+1)\theta]$ with $\ket{D_r^n}$~\cite{brassard2002quantum}. The fidelity is therefore exactly one when $(2m+1)\theta=\pi/2$, that is, when $f(p)=\sin^2[\pi/(4m+2)]$. Since $f$ takes every value between zero and $f^*$ on $0<p\le r/n$, such a $p$ exists whenever $\sin^2[\pi/(4m+2)]\le f^*$, and the protocol of Ref.~\cite{nagib2025deterministic} uses the smallest such number of rounds, $m=\lceil\pi/(4\arcsin\sqrt{f^*})-1/2\rceil$.

The number of rounds $m$ is $O(n^{1/4})$, uniformly in $r$. Robbins' form of Stirling's formula~\cite{robbins1955remark}, $\ln m!=(m+\frac12)\ln m-m+\frac12\ln(2\pi)+\rho_m$ with $\frac1{12m+1}<\rho_m<\frac1{12m}$, gives $f^*>\sqrt{2/(\pi n)}\,e^{-1/6}>0.67/\sqrt n$, so that $m<\pi/(4\sqrt{f^*})+1/2<0.96\,n^{1/4}+1/2$.

Each part of a round is built from the constructions of Sec.~\ref{sec:dickeupper} and \SM{}~\ref{app:phase}. The collective rotations $A$ and $A^\dagger=R_y(-\beta)^{\otimes n}$ are implemented as in Sec.~\ref{sec:dickeupper}, each with an adder tree of $O(n)$ Toffoli gates and $L=\lfloor\log n\rfloor+1$ phase rotations. The reflection $S_r$ computes the Hamming weight $|z|$ into an $L$-qubit register with the same adder tree, applies $X$ gates to the digits at which the binary expansion of $r$ has a zero and then a multi-controlled $Z$ gate on the register, which flips the sign exactly when $|z|=r$, and finally undoes the $X$ gates and uncomputes the register; it uses $O(n)$ $T$-gates and no phase rotation. The reflection $S_0$ is Clifford equivalent to a multi-controlled $Z$ gate, which uses $4(n-2)$ $T$-gates with the ladder of temporary logical-AND gates of \SM{}~\ref{app:phase}.
Every round therefore uses $O(n)$ $T$-gates and $O(\log n)$ phase rotations, as does a round of the measurement-based protocol of Sec.~\ref{sec:dickeupper}. The phase rotations have generic angles, fixed by $\beta$, which Clifford and $T$ gates can only approximate, so the output is not exactly $\ket{D_r^n}$. As in Sec.~\ref{sec:dickeupper}, each of the $O(m\log n)$ phase rotations of a run is synthesized to operator-norm error $O((1-F)/(m\log n))$ with $O(\log[n/(1-F)])$ $T$-gates~\cite{ross2016optimal}. Since the protocol with exact rotations reaches fidelity one, this keeps the fidelity with $\ket{D_r^n}$ at least $F$, and the accounting of Sec.~\ref{sec:dickeupper} gives Eq.~\eqref{eq:dickeupperF} with $R=m$. Hence, for every $0<F<1$ and uniformly in $r$,
\begin{equation}
\Twc(D_r^n,F)\le O\Bigl(n^{1/4}\Bigl[n+\log n\,\log\frac n{1-F}\Bigr]\Bigr),
\label{eq:fillupperF}
\end{equation}
which is $O(n^{5/4})$ at fixed $F$, and more generally whenever $\log[1/(1-F)]\le n/\log n$.

Since $\Tav\le\Twc$, the same bound holds for the average cost. At fixed $F$, Eq.~\eqref{eq:fillupperF} exceeds the lower bounds of Secs.~\ref{sec:fillwc} and~\ref{sec:fillav} by a factor $O(n^{1/4})$; the measurement-based protocol of Ref.~\cite{yu2024efficient} would reduce this factor to $O(\log n)$ if, as argued but not proved there, it needs $O(\log n)$ rounds for every filling $r$.

\section{\texorpdfstring{$\eta$}{eta}-pairing states}\label{app:eta}
We show that the $\eta$-pairing states of the Hubbard model are Clifford equivalent to Dicke states with stabilizer ancillas, as also noted in Ref.~\cite{kwan2026magic}, and hence have the same SREs and the same preparation costs.

The Hubbard model on a bipartite lattice of $n$ sites has the Hamiltonian $H=-t\sum_{\langle jk\rangle,\sigma}(c^\dagger_{j\sigma}c_{k\sigma}+\mathrm{h.c.})+U\sum_jn_{j\uparrow}n_{j\downarrow}-\mu\sum_{j,\sigma}n_{j\sigma}$, with nearest-neighbor bonds $\langle jk\rangle$ and $n_{j\sigma}=c^\dagger_{j\sigma}c_{j\sigma}$. For $\eta^\dagger=\sum_{j=1}^n\epsilon_jc^\dagger_{j\uparrow}c^\dagger_{j\downarrow}$, with signs $\epsilon_j=\pm1$ that alternate between the two sublattices, $[H,\eta^\dagger]=(U-2\mu)\eta^\dagger$, so that the $\eta$-pairing states $\ket{\eta_r}\propto(\eta^\dagger)^r\ket{\mathrm{vac}}$, $r=0,\dots,n$, are exact eigenstates of $H$ with energy $r(U-2\mu)$~\cite{yang1989eta}. Each pair created by $\eta^\dagger$ is a spin singlet on a single site, delocalized over the lattice. Hence $\ket{\eta_r}$, a coherent superposition of configurations with $r$ on-site singlets, has total spin zero; since lattice translations map $\eta^\dagger$ to $\pm\eta^\dagger$, it is also a translation eigenstate.
At finite pair density it has off-diagonal long-range order, a hallmark of superconductivity: pair correlations remain finite at arbitrarily large distances in the thermodynamic limit~\cite{yang1989eta}. Its entanglement entropy grows only logarithmically with the subsystem size~\cite{vafek2017entanglement}.

We now show the Clifford equivalence. We order the $2n$ fermionic modes as $1{\uparrow},1{\downarrow},\allowbreak2{\uparrow},\dots,n{\downarrow}$ and encode them into $2n$ qubits by the Jordan--Wigner transformation $c^\dagger_k=(\prod_{l<k}Z_l)\,\sigma^+_k$~\cite{jordan1928paulische}, where $\sigma^+=\ket1\!\bra0$. We group the qubits into two $n$-qubit registers, holding the spin-up and the spin-down modes, whose qubits alternate in the Jordan--Wigner order. The strings of $c^\dagger_{j\uparrow}$ and $c^\dagger_{j\downarrow}$ coincide except for the factor $Z_{j\uparrow}$, which $\sigma^+_{j\uparrow}$ absorbs ($\sigma^+Z=\sigma^+$), so that $c^\dagger_{j\uparrow}c^\dagger_{j\downarrow}=\sigma^+_{j\uparrow}\sigma^+_{j\downarrow}$ and thus $(\eta^\dagger)^r\ket{\mathrm{vac}}=r!\sum_{|S|=r}(\prod_{j\in S}\epsilon_j)\ket{1_S}_\uparrow\ket{1_S}_\downarrow$, where $S$ runs over the sets of $r$ sites and $\ket{1_S}$ has ones exactly on the sites in $S$. On the input $\ket{D_r^n}_\uparrow\ket0^{\otimes n}_\downarrow$, $Z$ gates on the spin-up qubits of the sites with $\epsilon_j=-1$ insert these signs, and a CNOT gate on each site then copies the occupation of its spin-up qubit onto its spin-down qubit. Hence, for every choice of signs,
\begin{equation}
\ket{\eta_r}=C\bigl(\ket{D_r^n}_\uparrow\otimes\ket0^{\otimes n}_\downarrow\bigr),\qquad C=\prod_{j=1}^n\mathrm{CNOT}_{j\uparrow\to j\downarrow}\prod_{j:\,\epsilon_j=-1}Z_{j\uparrow},
\label{eq:etaclifford}
\end{equation}
with $\ket{D_r^n}$ of Eq.~\eqref{eq:dicke}: an $\eta$-pairing state on $n$ sites is encoded in $2n$ qubits.

Since SREs are invariant under Clifford unitaries, additive, and zero for stabilizer states~\cite{leone2022stabilizer}, Eq.~\eqref{eq:etaclifford} gives $M_\alpha(\eta_r)=M_\alpha(D_r^n)$ for every $\alpha$. The two states also have the same worst-case and average costs at every fidelity, since both maps between them consist of free operations of \SM{}~\ref{app:protocol}: appending the ancillas and applying $C$ prepares $\ket{\eta_r}$ from $\ket{D_r^n}$, and applying $C$, which is its own inverse, and discarding the ancillas prepares $\ket{D_r^n}$ from $\ket{\eta_r}$ without lowering the fidelity. Hence all results of \SM{}~\ref{app:dicke} and \SM{}~\ref{app:filling} for Dicke states apply verbatim to $\eta$-pairing states, with $n$ the number of sites and $r$ the number of pairs.

\section{Superpositions of two stabilizer states}\label{app:cats}
We consider superpositions of two stabilizer states. Let $\ket s$ and $\ket t$ be stabilizer states of $n$ qubits. We call a Pauli string $P$ a common stabilizer of $\ket s$ and $\ket t$ if $|\bra sP\ket s|=|\bra tP\ket t|=1$, that is, if $P$ or $-P$ lies in $\Stab(s)$ and $P$ or $-P$ lies in $\Stab(t)$. Modulo phases, the common stabilizers form a group with $2^{n-q}$ elements, 
which defines the integer $q\in\{0,\dots,n\}$: the number of independent stabilizer directions of $\ket s$ that $\ket t$ does not share. Section~\ref{lem:normalform} brings such a pair to a normal form and
Sec.~\ref{lem:common} derives bounds for every state whose Pauli moment has a specific form, Sec.~\ref{lem:controlled} shows that every superposition $\ket s+\ket t$ of two orthogonal stabilizer states, including controlled superpositions, has this form, and Sec.~\ref{sec:mg} shows the same for the Majumdar--Ghosh state, a superposition of two non-orthogonal stabilizer states.

\subsection{Normal form}\label{lem:normalform}
We now show that $\ket s + \ket t$ can be mapped by a Clifford unitary to a normal form, in particular there are a Clifford unitary $W$, a phase $\theta$, and a bit string $\beta\in\{0,1\}^{n-q}$ such that
\begin{equation}
W\ket s=\ket0^{\otimes(n-q)}\ket0^{\otimes q},\qquad W\ket t=e^{i\theta}\ket\beta\ket+^{\otimes q}.
\label{eq:normalform}
\end{equation}
To prove it, recall that every stabilizer state is the image of $\ket0^{\otimes n}$ under a Clifford unitary~\cite{aaronson2004improved}, so there is a Clifford unitary $U$ with $U\ket s=\ket0^{\otimes n}$. By the CH form of Ref.~\cite{bravyi2019simulation}, $U\ket t=e^{i\theta}U_CU_H\ket x$ for a phase $\theta$, a bit string $x\in\{0,1\}^n$, a Clifford unitary $U_C$ with $U_C\ket0^{\otimes n}=\ket0^{\otimes n}$, and a product $U_H$ of Hadamard gates on $k$ of the qubits. We label the qubits so that these $k$ ones come last and write $x=(\beta,y)$, with $\beta\in\{0,1\}^{n-k}$ and $y\in\{0,1\}^k$. Since $U_C^\dagger$ also fixes $\ket0^{\otimes n}$ and $H\ket{y_j}=Z^{y_j}\ket+$, the unitary $U_C^\dagger U$ maps $\ket s$ to $\ket0^{\otimes n}$ and $\ket t$ to $e^{i\theta}\ket\beta\otimes Z^y\ket+^{\otimes k}$. The Pauli gate $Z^y$ on the last $k$ qubits fixes $\ket0^{\otimes n}$ and maps $Z^y\ket+^{\otimes k}$ to $\ket+^{\otimes k}$, so $W=Z^yU_C^\dagger U$ gives Eq.~\eqref{eq:normalform} with $k$ in place of $q$. It remains to show that $k=q$. Since $W$ maps each Pauli string $P$ to a signed Pauli string $WPW^\dagger$, it maps the common stabilizers of $\ket s$ and $\ket t$ one to one onto those of $W\ket s$ and $W\ket t$, which therefore also number $2^{n-q}$. The Pauli strings with expectation value $\pm1$ in $\ket0^{\otimes n}$ are the $Z$-type strings $Z^b$, $b\in\{0,1\}^n$, and $Z^b$ has expectation value $\pm1$ in $\ket\beta\ket+^{\otimes k}$ if and only if $b$ vanishes on the last $k$ qubits. Hence $W\ket s$ and $W\ket t$ have $2^{n-k}$ common stabilizers, and $k=q$.

Moreover, the bit string $\beta$ is zero if and only if $\bra sP\ket s=\bra tP\ket t$ for every common stabilizer $P$; in that case $|\braket st|=2^{-q/2}$, and otherwise $\braket st=0$.
Indeed, by the argument above, the common stabilizers of $W\ket s$ and $W\ket t$ are generated by $Z_1,\dots,Z_{n-q}$. The product $\prod_{i\in A}Z_i$ of a subset $A$ of them has eigenvalue $+1$ on $W\ket s$ and $(-1)^{\sum_{i\in A}\beta_i}$ on $W\ket t$, so the two eigenvalues agree for all such products if and only if $\beta=0$. The condition is the same for $\ket s$ and $\ket t$, since the expectation value of $WPW^\dagger$ in $W\ket s$ equals that of $P$ in $\ket s$, and likewise for $\ket t$. Finally, $\braket st=\bra sW^\dagger W\ket t=e^{i\theta}\delta_{\beta,0}\braket0+^q=e^{i\theta}\delta_{\beta,0}2^{-q/2}$.

\subsection{Bounds in terms of the nullity}\label{lem:common}
Both families treated in the next two subsections have Pauli spectra with the same structure: besides the stabilizers, about $2^{\nu+1}$ expectation values close to $1/2$ and the others of order $2^{-\nu/2}$, with $\nu$ the nullity. We therefore derive the results once, for every state whose moment has this form, and then apply them to the specific families.

Let $\ket\psi$ have nullity $\nu\ge4$, and suppose that, for every $\alpha\ge1$, $2^{-(\alpha-1)M_\alpha(\psi)}=2^{-\nu}(1+w_\alpha+v_\alpha)$, where $1$ is the contribution of $\Stab(\psi)$ and
\begin{equation}
\bigl(1-2^{1-\nu}\bigr)2^{\nu+1-2\alpha}\le w_\alpha\le e^{\alpha2^{1-\nu/2}}\,2^{\nu+1-2\alpha},\qquad 0\le v_\alpha\le2^{(\nu-1)(2-\alpha)}.
\label{eq:commonmoment}
\end{equation}
We first compare fixed and growing orders, then derive explicit bounds at the order $\alpha=\nu/2$, and finally show that this order is optimal up to $O(1)$.

At fixed order, the SREs stay bounded. For a family of such states with $\nu\to\infty$ and every fixed $\alpha>1$, Eq.~\eqref{eq:commonmoment} gives $2^{-\nu}w_\alpha\to2^{1-2\alpha}$, while $2^{-\nu}\to0$ and $2^{-\nu}v_\alpha\le2^{(\nu-1)(1-\alpha)-1}\to0$, so that $(\alpha-1)M_\alpha\to2\alpha-1$, and both bounds, Eqs.~\eqref{eq:wc} and~\eqref{eq:av}, remain $O(1)$.
Orders growing with $\nu$ behave differently. At $\alpha=c\nu$, for every fixed $c>0$, Eq.~\eqref{eq:commonmoment} gives $2^{-\nu}w_\alpha=2^{1-2c\nu}[1+o(1)]$, since $e^{\alpha2^{1-\nu/2}}\to1$, while $2^{-\nu}v_\alpha\le2^{(\nu-1)(1-c\nu)-1}$ is negligible against both $2^{-\nu}$ and $2^{1-2c\nu}$, so that $(\alpha-1)M_\alpha/\nu\to\min\{1,2c\}$. $(\alpha-1)M_\alpha$ thus becomes extensive and reaches the nullity for $c\ge1/2$.

The smallest of these orders, $\alpha=\nu/2$, also has the mildest fidelity penalty, $2\alpha\log F=\nu\log F$. At this order we obtain bounds valid for every $\nu\ge4$ and every $0<F\le1$:
\begin{equation}
\Twc(\psi,F)\ge(1+\log F)\,\nu-3,\qquad\Tav(\psi,F)\ge(2F-1)\,\nu-3,
\label{eq:commonbounds}
\end{equation}
and the constant $3$ improves to $2$ if $w_{\nu/2}\le2$. Indeed, at $\alpha=\nu/2$, $\nu2^{-\nu/2}\le1$ for $\nu\ge4$ gives $w_\alpha\le2e$, and $v_\alpha\le2^{(\nu-1)(2-\nu/2)}\le1$, so that $1+w_\alpha+v_\alpha\le2+2e<8$, that is, $(\alpha-1)M_\alpha>\nu-3$. If $w_{\nu/2}\le2$, the same estimate gives $(\alpha-1)M_\alpha\ge\nu-2$. Writing $c$ for the constant, $3$ or $2$, Eq.~\eqref{eq:uniform} at $\alpha=\nu/2$, with $k=\nu-c$ and $\beta=2^{-k/(2\alpha)}=2^{-1+c/\nu}$, gives the worst-case bound and $\Tav(\psi,F)\ge(\nu-c)(F-\beta)/(1-\beta)$. This right-hand side is linear in $F$ and equals $\nu-c$ at $F=1$, like $(2F-1)\nu-c$. Since $\beta\le(1+c/\nu)/2$ by convexity of $2^y$ on $0\le y\le1$, its slope $(\nu-c)/(1-\beta)$ is at most $2\nu$, the slope of $(2F-1)\nu-c$, so it lies above this line for $F\le1$, which gives the average bound.

We now show that the order used $\nu/2$ is optimal up to $O(1)$: at every fixed $1/2<F<1$, every maximizer of the worst-case bound and every maximizer of the average bound satisfy, respectively,
\begin{equation}
\alpha_*^{\mathrm{wc}}=\frac12\Bigl[\nu+1-\log\frac{-\log F}{1+\log F}\Bigr]+o(1),\qquad
\alpha_*^{\mathrm{av}}=\frac12\Bigl[\nu+1-\log\frac{2(1-F)\ln2}{2F-1}\Bigr]+o(1)
\label{eq:commonorders}
\end{equation}
as $\nu\to\infty$. Both optimal orders are thus $\nu/2+O(1)$ and depend on $F$ only through their $O(1)$ terms, which diverge as $F\to1$ and as $F\to1/2$. At the same fixed $F$, the optimized bounds are
\begin{equation}
\Twc_{\mathrm{opt}}=(1+\log F)\nu+\log F-h_2(-\log F)+o(1),\qquad
\Tav_{\mathrm{opt}}=(2F-1)\nu-2(1-F)\ln2-A\,h_2\Bigl(\frac{2F-1}{A}\Bigr)+o(1),
\label{eq:commonopt}
\end{equation}
with $A=2F-1+2(1-F)\ln2$ and $h_2$ the binary entropy $h_2(x)=-x\log x-(1-x)\log(1-x)$.

To show this, fix $1/2<F<1$, let $x=\log F$, so that $-1<x<0$, write $\alpha=\nu/2+y$, and let $I_Y=[\nu/2-Y,\nu/2+Y]$, with a constant $Y>0$ chosen below, separately for each bound. From now on, $o(1)$ denotes a term bounded by a quantity that depends only on $\nu$ and $Y$, not on $\alpha$, and tends to zero as $\nu\to\infty$; an expansion with such a term holds uniformly for $\alpha\in I_Y$. For $\alpha\in I_Y$, Eq.~\eqref{eq:commonmoment} gives $w_\alpha=2^{1-2y}[1+o(1)]$ and $v_\alpha=o(1)$, so that $(\alpha-1)M_\alpha=\nu-\varepsilon(y)+o(1)$, with $\varepsilon(y)=\log\bigl(1+2^{1-2y}\bigr)$.

\emph{Worst case.}--- For $\alpha\in I_Y$, the expansion of $(\alpha-1)M_\alpha$ gives $\Twc_\alpha=(1+x)\nu+f_{\mathrm{wc}}(y)+o(1)$, with $f_{\mathrm{wc}}(y)=-\varepsilon(y)+2xy$. This function is uniquely maximized at $y_{\mathrm{wc}}\coloneqq\bigl[1-\log\bigl(-x/(1+x)\bigr)\bigr]/2$, where $f_{\mathrm{wc}}(y_{\mathrm{wc}})=x-h_2(-x)$.

To show that every maximizer of the worst-case bound lies in $I_Y$, we use two bounds valid at every order: the lower bound on $w_\alpha$ in Eq.~\eqref{eq:commonmoment} gives $(\alpha-1)M_\alpha\le2\alpha-1-\log(1-2^{1-\nu})=2\alpha-1+o(1)$, and the nullity gives $(\alpha-1)M_\alpha\le\nu$. For $\alpha\le\nu/2-Y$, the first gives $\Twc_\alpha\le2\alpha(1+x)-1+o(1)\le(1+x)\nu-2(1+x)Y-1+o(1)$, and for $\alpha\ge\nu/2+Y$, the second gives $\Twc_\alpha\le\nu+2\alpha x\le(1+x)\nu+2xY$. Now choose $Y>|y_{\mathrm{wc}}|$ such that $2(1+x)Y+1$ and $-2xY$ exceed $1-f_{\mathrm{wc}}(y_{\mathrm{wc}})$, possible because both grow linearly with $Y$. For large $\nu$, every order outside $I_Y$ then gives a smaller worst-case bound than $\alpha=\nu/2+y_{\mathrm{wc}}$, which lies in $I_Y$. The worst-case bound attains its maximum, and every maximizer lies in $I_Y$, that is, $\alpha_*^{\mathrm{wc}}=\nu/2+O(1)$.

To obtain the $O(1)$ term of $\alpha_*^{\mathrm{wc}}$ in Eq.~\eqref{eq:commonorders}, let $\nu/2+y_\nu$ be a maximizer of the worst-case bound. Since the expansion $\Twc_\alpha=(1+x)\nu+f_{\mathrm{wc}}(y)+o(1)$ is uniform on $I_Y$, $f_{\mathrm{wc}}(y_\nu)\ge f_{\mathrm{wc}}(y_{\mathrm{wc}})-o(1)$, and since $f_{\mathrm{wc}}$ is continuous and has the unique maximizer $y_{\mathrm{wc}}$ on the compact interval $[-Y,Y]$, for every $\delta>0$ it stays below $f_{\mathrm{wc}}(y_{\mathrm{wc}})$ by a positive amount where $|y-y_{\mathrm{wc}}|\ge\delta$. Hence $|y_\nu-y_{\mathrm{wc}}|<\delta$ for large $\nu$, and, since $\delta>0$ is arbitrary, $y_\nu=y_{\mathrm{wc}}+o(1)$. Since every maximizer lies in $I_Y$, where this expansion holds uniformly, $\Twc_{\mathrm{opt}}$ equals the maximum of $(1+x)\nu+f_{\mathrm{wc}}(y)+o(1)$ over $I_Y$, that is, $(1+x)\nu+f_{\mathrm{wc}}(y_{\mathrm{wc}})+o(1)$, the first formula of Eq.~\eqref{eq:commonopt}.

\emph{Average.}--- The average bound is $\Tav_\alpha=(\alpha-1)M_\alpha\,(F-b_\alpha)/(1-b_\alpha)$ with $b_\alpha=2^{-(\alpha-1)M_\alpha/(2\alpha)}$. For $\alpha\in I_Y$, the expansion of $(\alpha-1)M_\alpha$ gives $b_\alpha=\bigl[1+(2y+\varepsilon(y))\ln2/\nu+o(1/\nu)\bigr]/2$, and hence $\Tav_\alpha=(2F-1)\nu+f_{\mathrm{av}}(y)+o(1)$, with $f_{\mathrm{av}}(y)=-A\,\varepsilon(y)-4(1-F)\,y\ln2$ and $A$ as in Eq.~\eqref{eq:commonopt}. This function is uniquely maximized at $y_{\mathrm{av}}\coloneqq\bigl[1-\log\bigl(2(1-F)\ln2/(2F-1)\bigr)\bigr]/2$, where $f_{\mathrm{av}}(y_{\mathrm{av}})=-2(1-F)\ln2-A\,h_2\bigl((2F-1)/A\bigr)$.

Outside $I_Y$, we use the same two bounds as for the worst case. For $\alpha\le\nu/2-Y$, $(\alpha-1)M_\alpha\le2\alpha-1+o(1)$ gives $b_\alpha>1/2$, and hence $\Tav_\alpha<(2F-1)(\nu-2Y-1+o(1))$. For $\alpha\ge\nu/2+Y$, $(\alpha-1)M_\alpha\le\nu$ gives $b_\alpha\ge2^{-\nu/(\nu+2Y)}$, and hence $\Tav_\alpha\le(2F-1)\nu-4(1-F)Y\ln2+O(Y^2/\nu)$. Now choose $Y>|y_{\mathrm{av}}|$ such that $(2F-1)(2Y+1)$ and $4(1-F)Y\ln2$ exceed $1-f_{\mathrm{av}}(y_{\mathrm{av}})$, which is again possible. For large $\nu$, every order outside $I_Y$ then gives a smaller average bound than $\alpha=\nu/2+y_{\mathrm{av}}$, which lies in $I_Y$. The average bound attains its maximum, and every maximizer lies in $I_Y$, that is, $\alpha_*^{\mathrm{av}}=\nu/2+O(1)$. The argument used for the worst case, with $\Tav_\alpha=(2F-1)\nu+f_{\mathrm{av}}(y)+o(1)$ and $f_{\mathrm{av}}$ in place of $\Twc_\alpha=(1+x)\nu+f_{\mathrm{wc}}(y)+o(1)$ and $f_{\mathrm{wc}}$, then gives $\alpha_*^{\mathrm{av}}$ in Eq.~\eqref{eq:commonorders} and $\Tav_{\mathrm{opt}}=(2F-1)\nu+f_{\mathrm{av}}(y_{\mathrm{av}})+o(1)$, the second formula of Eq.~\eqref{eq:commonopt}.

\subsection{Orthogonal stabilizer states and controlled superpositions}\label{lem:controlled}
We now consider superpositions $(\ket s+\ket t)/\sqrt2$ of two orthogonal stabilizer states $\ket s$ and $\ket t$ of $n$ qubits; controlled superpositions, defined below, are the main example. By Sec.~\ref{lem:normalform}, $\braket st=e^{i\theta}\delta_{\beta,0}2^{-q/2}$, so $\beta\neq0$ for orthogonal $\ket s$ and $\ket t$. Choose a qubit $k\le n-q$ with $\beta_k=1$. Applying $W$ and then CNOT gates controlled by qubit $k$ and targeting every other qubit $j\le n-q$ with $\beta_j=1$ leaves the first term of Eq.~\eqref{eq:normalform} unchanged and maps $\ket\beta$ to the bit string with a single one at position $k$. After reordering the qubits, $(\ket s+\ket t)/\sqrt2$ is therefore mapped by a Clifford unitary to $\ket{\Gamma_{q,\theta}}\otimes\ket{0^{\otimes(n-q-1)}}$, with $\theta$ the phase of Eq.~\eqref{eq:normalform}, qubit $k$ as the ancilla qubit $A$, and
\begin{equation}
\ket{\Gamma_{q,\theta}}=\frac{\ket0_A\ket{0^{\otimes q}}+e^{i\theta}\ket1_A\ket{+^{\otimes q}}}{\sqrt2}.
\label{eq:gamma}
\end{equation}
A controlled superposition $\ket{\psi_{s,t}}=(\ket0_A\ket s+\ket1_A\ket t)/\sqrt2$, with arbitrary stabilizer states $\ket s$ and $\ket t$ of $n$ qubits, is of this kind: its two terms are orthogonal stabilizer states of $n+1$ qubits, whose common stabilizers are those of $\ket s$ and $\ket t$ multiplied by $I$ or $Z$ on $A$, so they have the same $q$ as $\ket s$ and $\ket t$. Hence a Clifford unitary maps $\ket{\psi_{s,t}}$ to $\ket{\Gamma_{q,\theta}}\otimes\ket{0^{\otimes(n-q)}}$, for some phase $\theta$. Conversely, $\ket{\Gamma_{q,\theta}}$ is itself the controlled superposition of $\ket{0^{\otimes q}}$ and $e^{i\theta}\ket{+^{\otimes q}}$. Superpositions of two orthogonal stabilizer states and controlled superpositions thus form the same family, and the results below, obtained for $\ket{\Gamma_{q,\theta}}$, apply to both.

\emph{Pauli moment.}--- We now compute the Pauli spectrum of $\ket{\Gamma_{q,\theta}}$, which gives its moment and its nullity. Let $q\ge1$, and let $P_A\otimes Q$ be a Pauli string with $P_A$ acting on the ancilla qubit and $Q$ on the other $q$ qubits. Since $I$ and $Z$ are diagonal, $\bra0X\ket1=1$ and $\bra0Y\ket1=-i$, the expectation values of $I\otimes Q$ and $Z\otimes Q$ in $\ket{\Gamma_{q,\theta}}$ are $\frac12\bigl[\bra{0^{\otimes q}}Q\ket{0^{\otimes q}}\pm\bra{+^{\otimes q}}Q\ket{+^{\otimes q}}\bigr]$, and those of $X\otimes Q$ and $Y\otimes Q$ are the real and imaginary parts of $e^{i\theta}\bra{0^{\otimes q}}Q\ket{+^{\otimes q}}$. Moreover, $\bra{0^{\otimes q}}Q\ket{0^{\otimes q}}=1$ if $Q$ contains only factors $I$ and $Z$ and vanishes otherwise, and $\bra{+^{\otimes q}}Q\ket{+^{\otimes q}}=1$ if $Q$ contains only factors $I$ and $X$ and vanishes otherwise. 
Hence, for $P_A\in\{I,Z\}$, the expectation value is one for $I\otimes I$, zero for $Z\otimes I$, of magnitude $1/2$ for the $2(2^q-1)$ nonidentity strings $Q$ that consist only of $I$ and $Z$ or only of $I$ and $X$, and zero otherwise. Together with the two choices of $P_A$, this gives $4(2^q-1)$ entries of magnitude $1/2$. Finally, $\bra0P\ket+=2^{-1/2}$ for $P\in\{I,X,Z\}$ and $\bra0Y\ket+=-i\,2^{-1/2}$, so that $\bra{0^{\otimes q}}Q\ket{+^{\otimes q}}=2^{-q/2}(-i)^{y(Q)}$, where $y(Q)$ is the number of factors $Y$ in $Q$. The pair of expectation values for $P_A=X,Y$ therefore has magnitudes $2^{-q/2}|\cos\theta|$ and $2^{-q/2}|\sin\theta|$, in some order depending on $y(Q)$, for each of the $4^q$ choices of $Q$. Summing $|r_P|^{2\alpha}$ over all strings and dividing by $2^{q+1}$ gives the moment identity
\begin{equation}
2^{-(\alpha-1)M_\alpha(\Gamma_{q,\theta})}=2^{-(q+1)}\bigl[1+4(2^q-1)2^{-2\alpha}+2^{q(2-\alpha)}c_\alpha(\theta)\bigr],
\label{eq:gammamoment}
\end{equation}
with $c_\alpha(\theta)=|\cos\theta|^{2\alpha}+|\sin\theta|^{2\alpha}$. Every nonidentity magnitude is at most $2^{-1/2}$, for every $\theta$, so the nullity of $\ket {\Gamma_{q,\theta}}$ is maximal, $\nu(\Gamma_{q,\theta})=q+1$.

\emph{Lower bounds.}--- Equation~\eqref{eq:gammamoment} has the form of Sec.~\ref{lem:common}, with $\nu=q+1$, $w_\alpha=4(2^q-1)2^{-2\alpha}=(1-2^{1-\nu})2^{\nu+1-2\alpha}$ and $v_\alpha=2^{q(2-\alpha)}c_\alpha(\theta)$. Indeed, $w_\alpha$ equals the lower bound in Eq.~\eqref{eq:commonmoment} and $v_\alpha\le2^{(\nu-1)(2-\alpha)}$, since $c_\alpha(\theta)\le1$ for $\alpha\ge1$. Section~\ref{lem:common} then gives $(\alpha-1)M_\alpha(\Gamma_{q,\theta})\to2\alpha-1$ at fixed $\alpha$, and $(\alpha-1)M_\alpha(\Gamma_{q,\theta})/\nu\to\min\{1,2c\}$ at $\alpha=c\nu$, as $\nu\to\infty$. Since $w_{\nu/2}=2(1-2^{1-\nu})<2$, Eq.~\eqref{eq:commonbounds} holds with the constant $2$ for $q\ge3$, so that $\nu\ge4$: for every $\theta$ and every $0<F\le1$,
\begin{equation}
\Twc(\Gamma_{q,\theta},F)\ge(1+\log F)\,(q+1)-2,\qquad\Tav(\Gamma_{q,\theta},F)\ge(2F-1)\,(q+1)-2.
\label{eq:gammacost}
\end{equation}
At fixed $1/2<F<1$, Eqs.~\eqref{eq:commonorders} and~\eqref{eq:commonopt} give the optimal orders and the optimized bounds. Conversely, both costs vanish for $F\le1/2$, since each term of Eq.~\eqref{eq:gamma} is a stabilizer state whose fidelity with $\ket{\Gamma_{q,\theta}}$ is $1/2$.

\emph{Upper bounds.}--- The bounds of Eq.~\eqref{eq:gammacost} are tight up to a constant factor. A controlled Hadamard gate equals $(I\otimes R)\,\mathrm{CZ}\,(I\otimes R^\dagger)$ with $R=e^{-i\pi Y/8}$, which is Clifford equivalent to a $T$ gate, so $q$ controlled Hadamard gates map $(\ket0+e^{i\theta}\ket1)\ket{0^{\otimes q}}/\sqrt2$ to $\ket{\Gamma_{q,\theta}}$ with $2q$ $T$ gates. The input qubit $(\ket0+e^{i\theta}\ket1)/\sqrt2$ needs one single-qubit rotation. Synthesizing it with $O(\log[1/(1-F)])$ $T$ gates, so that the preparation has fidelity at least $F$~\cite{ross2016optimal}, gives the worst-case cost $2q+O(\log[1/(1-F)])$. For the average cost, synthesize the rotation to error $\epsilon=\frac12\min\{1-F,1/q\}$, so that the preparation uses $2q+O(\log\frac q{1-F})$ $T$ gates and has fidelity $f_1\ge1-\epsilon$. Running it with probability $\lambda=(F-\frac12)/(f_1-\frac12)\le(2F-1)\,q/(q-1)$, and otherwise outputting the stabilizer state $\ket0_A\ket{0^{\otimes q}}$, whose fidelity is $1/2$, gives average fidelity $F$ and average cost $(2F-1)[2q+O(\log\frac q{1-F})]$.

\subsection{Majumdar--Ghosh state}\label{sec:mg}
The Majumdar--Ghosh chain of $n$ spins, with even $n$ and periodic boundaries, has the Hamiltonian $H_{\mathrm{MG}}=J\sum_{j=1}^n\bigl(\bm\sigma_j\cdot\bm\sigma_{j+1}+\tfrac12\bm\sigma_j\cdot\bm\sigma_{j+2}\bigr)$, with $J>0$. Its two dimer coverings, $\ket{D_0}=\bigotimes_{k=1}^{n/2}\ket{d}_{2k-1,2k}$ and $\ket{D_1}=\pm\bigotimes_{k=1}^{n/2}\ket{d}_{2k,2k+1}$, with the singlet $\ket d=(\ket{01}-\ket{10})/\sqrt2$, are exact ground states~\cite{majumdar1969next}. The sign of $\ket{D_1}$ is chosen so that $\braket{D_0}{D_1}>0$, and our target is their coherent superposition $\ket{\Psi_+}\propto\ket{D_0}+\ket{D_1}$. As tensor products of singlets, both coverings are stabilizer states, so the normal form of Sec.~\ref{lem:normalform} applies, and we only need their common stabilizers. We show below that $q=n-2$, $\beta=0$ and $\theta=0$, so that, for some Clifford unitary $W$,
\begin{equation}
W\ket{\Psi_+}=\ket{00}\otimes\ket\eta,\qquad\ket\eta=\frac{\ket0^{\otimes\nu}+\ket+^{\otimes\nu}}{\sqrt{2(1+2^{-\nu/2})}},\qquad \nu=n-2.
\label{eq:mgactive}
\end{equation}

\emph{Common stabilizers.}--- For $P,Q\in\{I,X,Y,Z\}$, the expectation value of $P\otimes Q$ in the singlet is $1$ for $P=Q=I$, $-1$ for $P=Q\ne I$, and zero otherwise. Hence $\Stab(D_0)$ consists of the $2^n$ operators obtained by choosing, for each pair of $\ket{D_0}$, one of $I\otimes I$, $-X\otimes X$, $-Y\otimes Y$, $-Z\otimes Z$ and taking their product, and similarly for $\ket{D_1}$. A common stabilizer of $\ket{D_0}$ and $\ket{D_1}$ acts with the same single-qubit Pauli operator on the two sites of every pair of both coverings, and therefore on all sites of the chain. The common stabilizers are thus $I$, $X^{\otimes n}$, $Y^{\otimes n}$, and $Z^{\otimes n}$, so that $q=n-2$.

Each of $X^{\otimes n}$, $Y^{\otimes n}$ and $Z^{\otimes n}$ is the product of $P\otimes P$ over the $n/2$ pairs of either covering, so it acts on both coverings with the same eigenvalue $(-1)^{n/2}$. Hence $\beta=0$, $\braket{D_0}{D_1}>0$ gives $\theta=0$ and Sec.~\ref{lem:normalform} gives $\braket{D_0}{D_1}=e^{i\theta}2^{-q/2}=e^{i\theta}2^{1-n/2}$, which proves Eq.~\eqref{eq:mgactive}.

\emph{Moment identity.}--- Let $u=2^{-\nu/2}$. For a Pauli string $Q$ on $\nu$ qubits, $\bra\eta Q\ket\eta=\bigl[\bra{0^{\otimes\nu}}Q\ket{0^{\otimes\nu}}+\bra{+^{\otimes\nu}}Q\ket{+^{\otimes\nu}}+2\,\mathrm{Re}\,\bra{0^{\otimes\nu}}Q\ket{+^{\otimes\nu}}\bigr]/[2(1+u)]$, with $\bra{0^{\otimes\nu}}Q\ket{+^{\otimes\nu}}=2^{-\nu/2}(-i)^{y(Q)}$ as in Sec.~\ref{lem:controlled}. The real part is $\pm u$ if the number $y(Q)$ of factors $Y$ is even and zero otherwise. For the $2^\nu-1$ nonidentity strings made only of $I$ and $Z$, the first term is one, the second vanishes and the real part is $u$, which gives $a\coloneqq(1+2u)/[2(1+u)]$; the same value arises, with the first two terms exchanged, for the $2^\nu-1$ nonidentity strings made only of $I$ and $X$. For all other strings, the first two terms vanish, and the expectation value has magnitude $b\coloneqq u/(1+u)$ if $y(Q)$ is even and vanishes otherwise. The number of strings with an even number of factors $Y$ is $(4^\nu+2^\nu)/2$; subtracting the identity and the $2(2^\nu-1)$ strings counted above gives $g_\nu\coloneqq2^{2\nu-1}-3\cdot2^{\nu-1}+1$ strings of magnitude $b$. Since $a<1$ and $b<1$, the identity is the only Pauli string whose expectation value has magnitude one, so the nullity of $\ket \eta$ is maximal: $\nu(\eta)=\nu$.
Since the SREs are unchanged by Clifford unitaries and by appending stabilizer ancillas,
\begin{equation}
2^{-(\alpha-1)M_\alpha(\Psi_+)}=2^{-(\alpha-1)M_\alpha(\eta)}=2^{-\nu}\bigl[1+2(2^\nu-1)a^{2\alpha}+g_\nu b^{2\alpha}\bigr].
\label{eq:mgmoment}
\end{equation}

\emph{Lower bounds.}--- Since $\nu(\Psi_+)=\nu(\eta)=\nu$, Eq.~\eqref{eq:mgmoment} has the form of Sec.~\ref{lem:common}, with $w_\alpha=2(2^\nu-1)a^{2\alpha}=(1-2^{-\nu})(2a)^{2\alpha}2^{\nu+1-2\alpha}$ and $v_\alpha=g_\nu b^{2\alpha}$. Indeed, $1\le2a=1+u/(1+u)\le e^u$ gives both bounds on $w_\alpha$ in Eq.~\eqref{eq:commonmoment}, and $v_\alpha<2^{2\nu-1}u^{2\alpha}=2^{2\nu-1-\nu\alpha}\le2^{(\nu-1)(2-\alpha)}$ for $\alpha\ge1$. Section~\ref{lem:common} then gives $(\alpha-1)M_\alpha(\Psi_+)\to2\alpha-1$ at fixed $\alpha$, and $(\alpha-1)M_\alpha(\Psi_+)/n\to\min\{1,2c\}$ at $\alpha=c\nu$. For even $n\ge6$, so that $\nu\ge4$, Eq.~\eqref{eq:commonbounds} gives, for every $0<F\le1$,
\begin{equation}
\Twc(\Psi_+,F)\ge(1+\log F)(n-2)-3,\qquad \Tav(\Psi_+,F)\ge(2F-1)(n-2)-3.
\label{eq:mgfinite}
\end{equation}
At fixed $1/2<F<1$, Eqs.~\eqref{eq:commonorders} and~\eqref{eq:commonopt} give the optimal orders and the optimized bounds, and hence Eq.~\eqref{eq:mgcost}. Conversely, both costs vanish for $F\le(1+u)/2$, since either dimer covering has fidelity $|\braket{D_0}{\Psi_+}|^2=(1+u)/2$.

\emph{Upper bounds.}--- The bounds of Eq.~\eqref{eq:mgfinite} are tight up to a constant factor. The state $\ket{\Gamma_{\nu,0}}$ takes $2\nu$ $T$ gates (Sec.~\ref{lem:controlled}), and measuring its ancilla qubit in the $X$ basis gives the outcome $+$ with probability $p=(1+2^{-\nu/2})/2$, leaving the state $\ket\eta$ of Eq.~\eqref{eq:mgactive}; appending $\ket{00}$ and applying $W^\dagger$ then gives $\ket{\Psi_+}$. 
For the worst case, exact amplitude amplification~\cite{brassard2002quantum}, makes this preparation deterministic with $O(\nu)$ $T$ gates and two single-qubit rotations. Synthesizing these rotations with $O(\log[1/(1-F)])$ $T$ gates~\cite{ross2016optimal} gives fidelity at least $F$ in every run, so that $\Twc(\Psi_+,F)=O(n+\log[1/(1-F)])$.
For the average, repeating the preparation and the measurement until the outcome is $+$ prepares $\ket{\Psi_+}$ exactly, with $2\nu/p$ $T$ gates on average. The stabilizer dimer covering $\ket {D_0}$ also has fidelity $p$ with $\ket{\Psi_+}$, so running this protocol with probability $(F-p)/(1-p)$, and otherwise outputting $\ket{D_0}$, gives average fidelity $F$ and, for $F\ge p$,
\begin{equation}
\Tav(\Psi_+,F)\le\frac{2(n-2)}{p}\,\frac{F-p}{1-p}\le4(2F-1)\,n.
\end{equation}
With Eq.~\eqref{eq:mgfinite}, the average cost is thus $\Theta((2F-1)n)$, with constants between one and four.

\section{Critical transverse-field Ising chain}\label{app:tfi}
This section treats the unique ground state $\ket{\psi_n}$ of the periodic critical Ising chain with Hamiltonian $H_{\mathrm{TFI}}=-\sum_{j=1}^n(Z_jZ_{j+1}+X_j)$ with $Z_{n+1}=Z_1$, for even $n$. The bounds of Eqs.~\eqref{eq:wc} and~\eqref{eq:av} require $(\alpha-1)M_\alpha(\psi_n)$ at the order used. For $\alpha>1$, closed forms of $M_\alpha(\psi_n)$ are known only at $\alpha=2$ and $\alpha=4$~\cite{rajabpour2025stabilizer,khasseh2026fugacity}; at other orders, no closed form or efficient exact evaluation is known to our knowledge, and exact values require exponentially large sums. We therefore bound $(\alpha-1)M_\alpha(\psi_n)$ from above and below at every other order through the minors of a single explicit matrix, as Eq.~\eqref{eq:tfimoment} below shows (Sec.~\ref{sub:tfimoment}). These estimates fix the scaling of both optimal orders, $\alpha_*^{\mathrm{wc}}=\Theta(\log n)$ and $\alpha_*^{\mathrm{av}}=\Theta(\sqrt n)$, and of the optimized bounds, $n-\Theta(\log n)$ and $F(n-1)-O(n2^{-\sqrt n/2})$.

Under the Jordan--Wigner transformation, $\ket{\psi_n}$ is a fermionic Gaussian state~\cite{lieb1961two,pfeuty1970one}. Its Pauli expectation values $r_P$ are therefore minors of the real $n\times n$ matrix $G_{jk}=i\bra{\psi_n}a_jb_k\ket{\psi_n}$, where $a_j,b_j$ are the Majorana operators $a_j = (\prod_{
k<j} X_k)Z_j$ and $b_j = (\prod_{
k<j} X_k)Y_j$: each Pauli string corresponds to a pair of subsets $I,J\subseteq\{1,\dots,n\}$, with $|r_P|=|\det G[I,J]|$ if $|I|=|J|$ and $r_P=0$ otherwise, where $G[I,J]$ is the submatrix of $G$ with rows in $I$ and columns in $J$~\cite{oliviero2022magicTFI,rajabpour2025stabilizer}. 

The ground state lies in the sector of even parity $\prod_jX_j$, in which the Jordan--Wigner fermions obey antiperiodic boundary conditions, with momenta $q_r=\pi(2r+1)/n$, $r=0,\dots,n-1$~\cite{lieb1961two,pfeuty1970one,mbeng2024quantum}. Translation invariance makes $G$ diagonal in the corresponding plane waves, and at the critical point its eigenvalue on the mode of momentum $q$ is the phase $-ie^{iq/2}$, in a suitable convention~\cite{lieb1961two,pfeuty1970one,rajabpour2025stabilizer}. Summing the modes gives, up to signs and transposition, which leave the magnitudes of all minors unchanged,
\begin{equation}
G_{jk}=-\frac in\sum_{r=0}^{n-1}e^{iq_r(k-j+1/2)}=\frac1{n\sin[\pi(k-j+\frac12)/n]},
\label{eq:tfiG}
\end{equation}
as listed in Ref.~\cite{rajabpour2025stabilizer} for the Hamiltonian $-\frac12\sum_j(X_jX_{j+1}+Z_j)$, which a Hadamard gate on every qubit maps to $\frac12H_{\mathrm{TFI}}$. Since its eigenvalues have unit modulus, the real matrix $G$ is orthogonal.
The entries $G_{jj}$ and $G_{j+1,j}$, which correspond to the strings $X_j$ and $Z_jZ_{j+1}$, have the largest magnitude, $g\coloneqq1/[n\sin(\pi/2n)]$.

Reference~\cite{rajabpour2025stabilizer} mapped the sums $\sum_P|r_P|^{2\alpha}=\sum_{I,J}|\det G[I,J]|^{2\alpha}$ to Shannon--R\'enyi entropies of the ground state of the critical XX chain of $2n$ sites and, using exact results for the latter~\cite{stephan2009shannon,stephan2011phase,stephan2014shannon}, obtained $\sum_P|r_P|^4=\Phi(n)$ and $\sum_P|r_P|^8=2^{-n}\Phi(n)^2$, with $\Phi(n)=(2n)!/(n!\,n^n)$. By Eq.~\eqref{eq:moments}, these sums give Eq.~\eqref{eq:tfisre}, that is $M_\alpha$ for orders $\alpha = 2,4$. 

Using Robbins' bounds on Stirling's formula~\cite{robbins1955remark}, $\ln m!=(m+\frac12)\ln m-m+\frac12\ln(2\pi)+\rho_m$ with $\frac1{12m+1}<\rho_m<\frac1{12m}$, we obtain $\log\Phi(n)<(2-\log e)n+\frac12$, with equality up to $O(1/n)$. 

Hence
\begin{equation}
M_2(\psi_n)>(\log e-1)\,n-\tfrac12,
\label{eq:tfiM2}
\end{equation}
with $\log e-1\approx0.44$, and both bounds are already linear at every fixed order: since $(\alpha-1)M_\alpha$ is nondecreasing and $M_\alpha$ nonincreasing in $\alpha$, $(\alpha-1)M_\alpha\ge\min\{\alpha-1,1\}\,M_2$ for every $\alpha>1$, so that $b_\alpha\to0$ and, at fixed $F$, both bounds are $\Theta(n)$, as listed in Table~\ref{tab:overview}, with a coefficient smaller than one, as Eq.~\eqref{eq:tfiKupper} below shows.

\subsection{Pauli moment at every order}\label{sub:tfimoment}
At the other orders $\alpha \ne 2,4$ we bound the sum $\sum_{|I|=|J|}|\det G[I,J]|^{2\alpha} =\sum_P|r_P|^{2\alpha}=2^{n-(\alpha-1)M_\alpha(\psi_n)}$ from both sides through the structure of $G$. Let $s\coloneqq1-g^2$. Since $\sin y\le y$, $g\ge2/\pi$, and hence $s\le1-4/\pi^2<0.6$. We show that, for every even $n\ge4$ and every $\alpha>1$,
\begin{equation}
\max\bigl\{2+4n\,g^{2\alpha},\,(1+g^{2\alpha})^n\bigr\}\le \sum_P|r_P|^{2\alpha} \le(1+z)^{2n}+(1-z)^{2n},\qquad z\coloneqq s^{\alpha/2}.
\label{eq:tfimoment}
\end{equation}

By Eq.~\eqref{eq:tfiG}, each row $j$ of $G$ contains exactly two entries of magnitude $g$, in the columns $k=j$ and $k=j-1$ (modulo $n$), and its other entries are smaller, since $|\sin[\pi(k-j+\frac12)/n]|\ge\sin(3\pi/2n)$ for every other column; each column likewise contains two entries of magnitude $g$. Joining each row to these two columns defines a bipartite graph on the $n$ rows and $n$ columns, which is a single cycle $\mathcal C$ of length $2n$ (row~$1$, column~$1$, row~$2$, column~$2$, \dots, column~$n$, and back to row~$1$).
Moreover, Jacobi's identity for complementary minors gives $\det G[I, J] = \pm \det G \det G^{-1}[J^c, I^c]$ for $|I|=|J|$, where $I^c$ and $J^c$ are the complements of $I$ and $J$. Since $G$ is orthogonal, $G^{-1}=G^T$ and $|\det G|=1$, so that
\begin{equation}
|\det G[I,J]|=|\det G[I^c,J^c]|.
\label{eq:tficomplement}
\end{equation}
In terms of Pauli strings, the pair $I=J=\{1,\dots,n\}$ corresponds to the parity $\prod_jX_j$, and $(I^c,J^c)$ corresponds to the string of $(I,J)$ multiplied by the parity, up to a phase.

\emph{Upper bound.}--- Let $|I|=|J|$, and call a vertex of $\mathcal C$ \emph{marked} if it is a row in $I$ or a column in $J$. Let $d$ be the number of edges of $\mathcal C$ that join a marked and an unmarked vertex, $d_+$ the number of those that join a marked row to an unmarked column, and $d_-=d-d_+$. If $|I|=0$ or $|I|=n$, the minor has magnitude one and $d=0$. Otherwise, Hadamard's inequality gives $|\det G[I,J]|^2\le\prod_{i\in I}\sum_{k\in J}G_{ik}^2$, the product of the squared norms of the rows of $G[I,J]$. Since $G$ is orthogonal, each of its rows has unit norm, so if $r_i\in\{0,1,2\}$ of the two entries of magnitude $g$ in row $i\in I$ lie in columns outside $J$, then $\sum_{k\in J}G_{ik}^2\le1-r_ig^2\le s^{r_i}$. Since $\sum_{i\in I}r_i=d_+$, this gives $|\det G[I,J]|^2\le s^{d_+}$. The same argument applied to $G[I^c,J^c]$, together with Eq.~\eqref{eq:tficomplement}, gives $|\det G[I,J]|^2\le s^{d_-}$, and the geometric mean of the two bounds gives $|\det G[I,J]|^{2\alpha}\le s^{\alpha d/2}=z^d$ in all cases. If $d>0$, removing these $d$ edges splits $\mathcal C$ into $d$ arcs, each entirely marked or entirely unmarked, with marked and unmarked arcs alternating around $\mathcal C$. Hence $d$ is even, and the $d$ edges determine $(I,J)$ up to exchanging marked and unmarked vertices, that is, up to replacing $(I,J)$ by $(I^c,J^c)$. If $d=0$, either all vertices are marked, which gives the parity, or none, which gives the identity. Since $d$ of the $2n$ edges of $\mathcal C$ can be chosen in $\binom{2n}d$ ways, at most $2\binom{2n}d$ pairs $(I,J)$ have a given even $d$, and, by the binomial theorem,
\begin{equation}
\sum_P|r_P|^{2\alpha}=\sum_{|I|=|J|}|\det G[I,J]|^{2\alpha}\le\sum_{d\ \mathrm{even}}2\binom{2n}dz^d=(1+z)^{2n}+(1-z)^{2n}.
\end{equation}
In particular, every minor with $d>0$ has magnitude smaller than one, so the identity and the parity are the only stabilizers and $\nu(\psi_n)=n-1$, as shown with Hadamard's inequality in Ref.~\cite{khasseh2026fugacity}.

\emph{Lower bounds.}--- The first lower bound in Eq.~\eqref{eq:tfimoment} follows by keeping only $4n+2$ strings: the identity and the parity, which are stabilizers, the $2n$ strings $X_j$ and $Z_jZ_{j+1}$, whose expectation values have magnitude $g$, and their products with the parity, which have the same magnitude by Eq.~\eqref{eq:tficomplement}. For $n\ge4$ these strings are distinct, so $\sum_P|r_P|^{2\alpha} \ge 2+4n\,g^{2\alpha}$.

For the second lower bound, we keep the principal minors $I=J$. Ref.~\cite{khasseh2026fugacity} showed that $G$ is a Cauchy matrix up to diagonal factors: with $\omega_j=e^{2\pi ij/n}$, writing the sine in Eq.~\eqref{eq:tfiG} as a difference of exponentials gives $G_{jk}=(2i/n)\,e^{i\pi/2n}\,e^{i\pi j/n}\,e^{i\pi k/n}/(e^{i\pi/n}\omega_k-\omega_j)$, so that $G[I,I]$ is the Cauchy matrix $[1/(e^{i\pi/n}\omega_k-\omega_j)]_{j,k\in I}$, multiplied by $2ie^{i\pi/2n}/n$ and, on both sides, by the diagonal matrix with entries $e^{i\pi j/n}$. The Cauchy determinant~\cite{krattenthaler1999advanced}, with $|\omega_j-\omega_k|=2|\sin[\pi(j-k)/n]|$ and $|e^{i\pi/n}\omega_k-\omega_j|=2|\sin[\pi(k-j+\frac12)/n]|$, then gives
\begin{equation}
|\det G[I,I]|=g^{|I|}\prod_{\substack{j,k\in I\\ j<k}}\frac{\sin^2[\pi(k-j)/n]}{\sin^2[\pi(k-j)/n]-\sin^2(\pi/2n)}\ge g^{|I|},
\end{equation}
where we used $\sin[\pi(m+\frac12)/n]\sin[\pi(m-\frac12)/n]=\sin^2(\pi m/n)-\sin^2(\pi/2n)$ for $m=k-j$, which is positive for $0<m<n$; every factor of the product therefore exceeds one. Summing $g^{2\alpha|I|}$ over all subsets $I$ gives $\sum_P|r_P|^{2\alpha}\ge(1+g^{2\alpha})^n$.

\emph{Fixed and logarithmic orders.}---
Since $\log(1+y)\ge y$ for $0\le y\le1$ and $g\ge2/\pi$, the second lower bound in Eq.~\eqref{eq:tfimoment} gives, for every $\alpha>1$,
\begin{equation}
(\alpha-1)M_\alpha(\psi_n)\le n\bigl[1-\log(1+g^{2\alpha})\bigr]\le n-n\Bigl(\frac2\pi\Bigr)^{2\alpha}.
\label{eq:tfiKupper}
\end{equation}
At a fixed order, therefore, $\Twc_\alpha\le l_\alpha n+2\alpha\log F$ and $\Tav_\alpha\le l_\alpha Fn$, with $l_\alpha\coloneqq1-(2/\pi)^{2\alpha}<1$: a fixed order recovers only a fraction of the optimized bounds obtained below.

To have $(\alpha-1)M_\alpha$ within $O(\log n)$ of the nullity value $n-1$, the order must grow at least logarithmically with $n$: by Eq.~\eqref{eq:tfiKupper}, every $\alpha\le\ln n/[4\ln(\pi/2)]$ leaves $n-(\alpha-1)M_\alpha(\psi_n)\ge\sqrt n$. Conversely, logarithmic orders suffice. Since $(1\pm z)^{2n}\le e^{\pm2nz}$ and $\cosh y\le e^{y^2/2}$, the upper bound in Eq.~\eqref{eq:tfimoment} gives $\sum_P|r_P|^{2\alpha}\le2\cosh(2nz)\le2e^{2n^2s^\alpha}$, that is,
\begin{equation}
(\alpha-1)M_\alpha(\psi_n)\ge n-1-\frac2{\ln2}\,n^2s^\alpha.
\label{eq:tfiKlower}
\end{equation}
With $s^\alpha\le e^{-\sigma\alpha}$, where $\sigma\coloneqq\ln[\pi^2/(\pi^2-4)]>1/2$, this gives, for every $\alpha\ge6\ln n$,
\begin{equation}
(\alpha-1)M_\alpha(\psi_n)\ge n-1-\frac2{\ln2}\,n^{2-6\sigma}\ge n-1-\frac3n,
\label{eq:tfilog}
\end{equation}
so that at such orders $(\alpha-1)M_\alpha$ is within $3/n$ of the nullity $n-1$.

\subsection{Optimized worst-case bound and its optimal order}\label{sec:tfiwc}
We first show that, at fixed $0<F<1$, the optimal order of the worst-case bound grows logarithmically, $\alpha_*^{\mathrm{wc}}=\Theta(\log n)$. Evaluating the bound at $\alpha_n=6\ln n$, an order with this scaling that does not depend on $F$, then gives bounds valid for every $0<F\le1$. We write $x=\log F\le0$.

\emph{Optimal order.}--- By Eq.~\eqref{eq:tfilog}, $\Twc_{\alpha_n}\ge n-1+2\alpha_nx-3/n$ for every $F$. Since $(\alpha-1)M_\alpha\le\nu=n-1$, orders $\alpha>\alpha_n$ give $\Twc_\alpha\le n-1+2\alpha x$, which is smaller than $\Twc_{\alpha_n}$ once $\alpha-\alpha_n>3/(2n|x|)$, so that $\alpha_*^{\mathrm{wc}}\le\alpha_n+3/(2n|x|)$. Conversely, orders $\alpha\le\ln n/[4\ln(\pi/2)]$ are not optimal either: by Eq.~\eqref{eq:tfiKupper}, they give $\Twc_\alpha\le(\alpha-1)M_\alpha\le n-\sqrt n$, which for large $n$ is smaller than $\Twc_{\alpha_n}=n-O(\log n)$. Thus the optimal order lies between $\frac{1}{4\ln(\pi/2)}\ln n$ and $6\ln n+O(1/n)$, and $\alpha_*^{\mathrm{wc}}=\Theta(\log n)$.

\emph{Worst-case bound.}--- We now bound $\Twc_{\mathrm{opt}}$ from both sides, for all fidelities $0<F\le1$ and every even $n\ge4$. The value of $\Twc_{\alpha_n}$ found above gives the lower bound in
\begin{equation}
n-1+12x\ln n-\frac3n\le\Twc_{\mathrm{opt}}(\psi_n,F)\le n-1-\min\Bigl\{1,\frac{-x}{\log(\pi/2)}\Bigr\}\log(2n).
\label{eq:tfiwcall}
\end{equation}
The left-hand side also gives the worst-case entry of Table~\ref{tab:fidelity}. For the upper bound, write $y=2ng^{2\alpha}$ and $\theta=-x/\log(1/g)$, so that $2\alpha x=-\theta\log(2n/y)$. The first lower bound in Eq.~\eqref{eq:tfimoment} gives $\Twc_\alpha\le n-1-\log(1+y)-\theta\log(2n/y)$, and since $\log(1+y)\ge0$ and $\log(2n/y)\ge0$, at every order, $\Twc_\alpha\le n-1-\min\{1,\theta\}\log[2n(1+y)/y]\le n-1-\min\{1,\theta\}\log(2n)$. Then $g\ge2/\pi$ proves the upper bound in Eq.~\eqref{eq:tfiwcall}.

At fixed $0<F<1$, both sides of Eq.~\eqref{eq:tfiwcall} are $n-\Theta(\log n)$. Hence $\Twc_{\mathrm{opt}}(\psi_n,F)=n-\Theta(\log n)$, which gives the worst-case entry of Table~\ref{tab:overview}: the coefficient of the linear term is one, whereas at a fixed order it is at most $l_\alpha<1$, and it equals $\log e-1 \approx0.44$ at order two.

\subsection{Optimized average bound and its optimal order}\label{sec:tfiav}
As for the worst case, we evaluate the average bound at an order that does not depend on $F$, here $\alpha_n=\sqrt n+2\log5$ (and $\alpha=4$ for $n<60$), which gives bounds valid for every $0<F\le1$ and every even $n\ge6$, and we show that, at fixed $0<F<1$, the optimal order of the average bound is $\alpha_*^{\mathrm{av}}=\Theta(\sqrt n)$.

\emph{Average bound.}--- We write $K_\alpha=(\alpha-1)M_\alpha(\psi_n)$. As in Eq.~\eqref{eq:fillshortfall}, since $K_\alpha\le\nu=n-1$, the difference between $\Tav_\alpha$ and $F\nu=F(n-1)$,
\begin{equation}
F(n-1)-\Tav_\alpha=F(n-1-K_\alpha)+(1-F)\frac{K_\alpha b_\alpha}{1-b_\alpha},
\label{eq:tfishortfall}
\end{equation}
is a sum of two nonnegative terms, $FA_\alpha$ and $(1-F)B_\alpha$, with $A_\alpha\coloneqq n-1-K_\alpha$ and $B_\alpha\coloneqq K_\alpha b_\alpha/(1-b_\alpha)$, and the maximizers of $\Tav_\alpha$ are the minimizers of this difference. Since the weights $F$ and $1-F$ add up to one, the difference is at most $\max\{A_\alpha,B_\alpha\}$.

We show that $A_{\alpha_n}$ and $B_{\alpha_n}$ are at most $\xi\coloneqq5n\,2^{-\sqrt n/2}$ for every even $n\ge60$, and that $A_4$ and $B_4$ are at most $\xi$ for even $6\le n\le58$. Let $\tau\coloneqq2\log5$, so that $\alpha_n=\sqrt n+\tau$ and $\xi=n\,2^{-(\sqrt n-\tau)/2}$. By Eq.~\eqref{eq:tfiKlower} and $s\le e^{-\sigma}$, $A_{\alpha_n}\le\delta\coloneqq(2/\ln2)\,n^2e^{-\sigma\alpha_n}$, and $\delta\le\xi$ for every $n$: with $u=\sqrt n$, this inequality reads $\ln\frac2{5\ln2}-\sigma\tau\le(\sigma-\frac{\ln2}2)u-2\ln u$, where the left-hand side is a constant $\approx-2.96$ and the right-hand side is at least its minimum over $u$, $2-2\ln\frac4{2\sigma-\ln2}\approx-2.89$. Hence $A_{\alpha_n}\le\xi$.

The quantity $B_\alpha$ equals $K_\alpha/(2^{K_\alpha/(2\alpha)}-1)$, which decreases with $K_\alpha$. Since $K_{\alpha_n}\ge k\coloneqq n-1-\delta$, and $k>0$ because $\delta\le\xi<n-1$, $B_{\alpha_n}$ is at most $k/(2^{k/(2\alpha_n)}-1)$, and this is at most $\xi$ if and only if $k/(2\alpha_n)\ge\log(1+k/\xi)$. Since $k=(\sqrt n-\tau)\alpha_n+\tau^2-1-\delta$, this condition reads $(\tau^2-1-\delta)/(2\alpha_n)\ge\log[1+(\xi-1-\delta)/n]$, and by $\log(1+y)\le y/\ln2$ it holds if $n\ln2\,(\tau^2-1-\delta)-2\alpha_n(\xi-1-\delta)\ge0$. The left-hand side equals $n\ln2\,(\tau^2-1-\xi)+(\xi-\delta)(n\ln2-2\alpha_n)+2\alpha_n$, which is positive for every even $n\ge60$: there $\tau^2-1-\xi>0$, since $\xi$ decreases for $n\ge34$ and $\tau^2-1-\xi$ is already positive at $n=60$; $\xi\ge\delta$; and $n\ln2\ge2\alpha_n$. Hence $B_{\alpha_n}\le\xi$, and, with $A_{\alpha_n}\le\xi$, the difference~\eqref{eq:tfishortfall} at $\alpha_n$ is at most $\xi$ for every $F$ and every even $n\ge60$.

For even $6\le n\le58$ we use $\alpha=4$ instead. By Eqs.~\eqref{eq:tfisre} and~\eqref{eq:tfiM2}, $K_4=3M_4=2M_2>\gamma n-1$, with $\gamma=2(\log e-1)\approx0.885$, so that $A_4<(1-\gamma)n$ and $B_4<(\gamma n-1)/(2^{(\gamma n-1)/8}-1)<8/\ln2$. Both bounds are at most $\xi$ for $6\le n\le118$, so the difference~\eqref{eq:tfishortfall} at $\alpha=4$ is also at most $\xi$.

Finally, since $\Tav_{\mathrm{opt}}$ is at least $\Tav_{\alpha_n}$ and $\Tav_4$, and at most $F\nu=F(n-1)$ (\SM~\ref{app:bounds}), for every $0<F\le1$ and every even $n\ge6$,
\begin{equation}
F(n-1)\ge\Tav_{\mathrm{opt}}(\psi_n,F)\ge F(n-1)-5n\,2^{-\sqrt n/2},
\label{eq:tfiavall}
\end{equation}
which gives the average entry of Table~\ref{tab:fidelity}. Likewise, at fixed $0<F<1$, Eq.~\eqref{eq:tfiavall} reads $\Tav_{\mathrm{opt}}(\psi_n,F)=F(n-1)-O(n2^{-\sqrt n/2})$, in particular $F(n-1)-O(1/n)$, which gives the average entry of Table~\ref{tab:overview}.

\emph{Optimal order.}--- Fix $0<F<1$. By Eq.~\eqref{eq:tfiavall}, the difference~\eqref{eq:tfishortfall} is at most $\xi$ at every maximizer of $\Tav_\alpha$. For $\alpha\le\sqrt n/4$, the first lower bound in Eq.~\eqref{eq:tfimoment} gives $A_\alpha\ge\log(1+2ng^{2\alpha})\ge\min\{1,n(2/\pi)^{2\alpha}\}\ge\min\{1,ne^{-0.23\sqrt n}\}$, since $\ln(\pi/2)<0.46$, so that $FA_\alpha\ge F\min\{1,ne^{-0.23\sqrt n}\}$, which is greater than $\xi$ for large $n$, since $(\ln2)/2>0.23$. For $\alpha\ge2\sqrt n$, which exceeds $6\ln n$ for large $n$, Eq.~\eqref{eq:tfilog} gives $K_\alpha>n-2$, while $K_\alpha\le n-1$ gives $b_\alpha\ge2^{-(n-1)/(2\alpha)}\ge2^{-\sqrt n/4}$, so that $(1-F)B_\alpha\ge(1-F)(n-2)\,2^{-\sqrt n/4}$. This lower bound also exceeds $\xi$ for large $n$, since $\xi$ decays faster, like $n\,2^{-\sqrt n/2}$. Thus, every maximizer must satisfy $\sqrt n/4<\alpha_*^{\mathrm{av}}<2\sqrt n$, that is, $\alpha_*^{\mathrm{av}}=\Theta(\sqrt n)$.

\subsection{Preparation upper bound}\label{sub:tfiupper}
An explicit circuit shows that our bounds are tight to the exact cost up to a factor $\log^2 n$ at fixed $F$: for $n$ a power of two, the circuit of Ref.~\cite{verstraete2009quantum}
prepares a ground state of the chain with periodic fermions, whose momenta are the integer multiples of $2\pi/n$, with a Bogoliubov transformation and a fermionic Fourier transform; its only non-Clifford gates are $O(n\log n)$ rotations. Two changes make it prepare $\ket{\psi_n}$, whose fermions are antiperiodic: $n$ further single-qubit rotations at the end of the circuit multiply the fermionic mode $j$ by $e^{i\pi j/n}$, which shifts the momenta to the odd multiples of $\pi/n$, and the Bogoliubov gates pair each shifted momentum with its opposite, with angles evaluated at the shifted momenta. Pairing different modes costs only fermionic swaps, which are Clifford gates, so the circuit still has $O(n\log n)$ rotations. Decomposing these into Clifford gates and single-qubit rotations, and synthesizing each rotation to operator-norm error $O((1-F)/(n\log n))$ with $O(\log[n/(1-F)])$ $T$-gates~\cite{ross2016optimal}, keeps the fidelity at least $F$, so that $\Twc(\psi_n,F)\le O(n\log n\log[n/(1-F)])$ for $0<F<1$, that is, $O(n\log^2n)$ at fixed $F$.

\section{Numerical evaluation of the bounds}\label{app:numerics}
Figures~\ref{fig:protocol}(c), \ref{fig:fixedvsopt} and~\ref{fig:fidelity}, and the finite-size values quoted in the text, are obtained by inserting the exact expressions for $(\alpha-1)M_\alpha$ derived in \SM{}s.~\ref{app:product}--\ref{app:cats} into Eqs.~\eqref{eq:wc} and~\eqref{eq:av}. The optimized bounds $\Twc_{\mathrm{opt}}$ and $\Tav_{\mathrm{opt}}$ are then found by maximizing over $\alpha$ numerically, since, except for the worst case of $\ket T^{\otimes n}$, we determine the optimal orders only asymptotically; every evaluated order gives a valid bound.
For the critical Ising chain, $(\alpha-1)M_\alpha$ is known in closed form only at $\alpha=2$ and $4$, so at other orders we insert instead its lower bound given by the upper side of Eq.~\eqref{eq:tfimoment}. For this state, the figures therefore show lower bounds on $\Twc_{\mathrm{opt}}$ and $\Tav_{\mathrm{opt}}$, which are still lower bounds on the $T$ count.
\end{document}